\documentclass[11pt,a4paper]{article}

\usepackage[T1]{fontenc}
\usepackage[utf8]{inputenc}
\usepackage[margin=2.7cm]{geometry}
\usepackage{amsmath,amssymb,amsthm,mathtools,bm}
\usepackage{booktabs,array,multirow}
\usepackage{graphicx}
\graphicspath{{./}{../}}
\usepackage{xcolor}
\usepackage{enumitem}
\usepackage{algorithm}
\usepackage{algpseudocode}
\usepackage[round,authoryear]{natbib}
\usepackage[colorlinks=true,linkcolor=blue!60!black,citecolor=blue!60!black,urlcolor=blue!60!black]{hyperref}
\usepackage[expansion=false]{microtype}
\theoremstyle{plain}
\newtheorem{theorem}{Theorem}[section]
\newtheorem{proposition}[theorem]{Proposition}
\newtheorem{lemma}[theorem]{Lemma}
\newtheorem{corollary}[theorem]{Corollary}
\theoremstyle{definition}
\newtheorem{definition}[theorem]{Definition}
\newtheorem{example}{Example}

\theoremstyle{remark}
\newtheorem{remark}[theorem]{Remark}

\newcommand{\boldone}{\boldsymbol{1}}
\newcommand{\R}{\mathbb{R}}
\newcommand{\N}{\mathbb{N}}
\newcommand{\E}{\mathbb{E}}
\newcommand{\Prob}{\mathbb{P}}
\newcommand{\Q}{\mathbb{Q}}
\newcommand{\calF}{\mathcal{F}}
\newcommand{\calH}{\mathcal{H}}

\newcommand{\calI}{\mathcal{I}}
\newcommand{\calA}{\mathcal{A}}
\newcommand{\calD}{\mathcal{D}}

\newcommand{\Lam}{\Lambda}                 
\newcommand{\bX}{\bm{X}}
\newcommand{\bx}{\bm{x}}
\newcommand{\bmu}{\bm{\mu}}
\newcommand{\blam}{\bm{\lambda}}

\newcommand{\ba}{\bm{a}}
\newcommand{\bc}{\bm{c}}
\newcommand{\be}{\bm{e}}
\newcommand{\bw}{\bm{w}}
\newcommand{\bnu}{\bm{\nu}}
\newcommand{\bzero}{\bm{0}}
\newcommand{\T}{\top}
\newcommand{\hmu}{\widehat{\bmu}}
\newcommand{\hM}{\widehat{M}}
\newcommand{\hSig}{\widehat{\Sigma}}
\newcommand{\barlam}{\bar{\blam}}
\newcommand{\lamstar}{\blam^{*}}

\newcommand{\ellbar}{\bar{\ell}}

\newcommand{\Eavg}{E^{\mathrm{avg}}}
\newcommand{\tauavg}{\tau^{\mathrm{avg}}}
\newcommand{\Emix}{E^{\mathrm{mix}}}
\newcommand{\avg}{\mathrm{avg}}
\newcommand{\mix}{\mathrm{mix}}
\newcommand{\ind}{\mathbf{1}}
\DeclareMathOperator*{\argmax}{arg\,max}

\DeclareMathOperator{\Cov}{Cov}
\DeclareMathOperator{\Var}{Var}
\DeclareMathOperator{\Corr}{Corr}

\DeclareMathOperator{\diag}{diag}
\DeclareMathOperator{\lammin}{\lambda_{\min}}

\newcommand{\eqd}{\overset{d}{=}}
\newcommand{\dd}{\,\mathrm{d}}

\title{Multivariate Betting: Leveraging the Covariance for\\
	Sequential Mean Testing}
\author{Sebastian Arnold \thanks{CWI Amsterdam, The Netherlands. \texttt{sebastian.arnold@cwi.nl}}
	\and Pietro Masini\thanks{ETH Zürich, Switzerland. \texttt{pmasini@student.ethz.ch, ziegelj@ethz.ch} }
	\and Johanna Ziegel\footnotemark[2]}
\date{\today}

\begin{document}
	\maketitle

	\begin{abstract}

		We study sequential tests for the multivariate one-sided mean hypothesis by constructing powerful e-processes based on multivariate betting strategies. While univariate betting has been studied extensively in the literature, its multivariate counterpart has received comparatively little attention. We characterise optimal bets that exploit the dependence structure between coordinates as constrained maximisers of a quadratic functional, and compare their growth rates with those of the standard averaging construction, which averages separately constructed coordinatewise e-processes. We study multivariate betting in detail for bounded and Gaussian random vectors, illustrate our theoretical findings through simulations, and demonstrate our methods in a real-data case study.
	\end{abstract}


	\section{Introduction}\label{sec:intro}

	\subsection{Overview and contributions}

	Let $\bX_1,\bX_2,\dots$ be a sequence of random vectors in $\R^p$, observed one at a time, and adapted to some filtration $\calF=(\calF_t)_{t\ge0}$. For each coordinate $i\in\{1,\dots,p\}$ consider the hypothesis
	\begin{equation*}
		\calH_i:\quad \E[X_{i,t}\mid\calF_{t-1}]\le 0\quad\text{for all } t\ge1,
	\end{equation*}
	and the intersection hypothesis
	\begin{equation}\label{eq:H}
		\calH=\bigcap_{i=1}^p \calH_i:\quad \E[\bX_t\mid\calF_{t-1}]\le\bzero\quad\text{for all } t\ge1 \,.
	\end{equation}

	Nothing is assumed about the dependence between the coordinates: the covariance of $\bX_t$ is unknown and, under $\calH$, unrestricted. We want a test of $\calH$ that is valid at any stopping time and that rejects as quickly as possible when $\calH$ is false, that is, when at least one coordinate has a positive mean.

	The hypothesis \eqref{eq:H} is the sequential, one-sided, multivariate mean problem, and it arises whenever several one-sided claims must hold simultaneously. 

	\begin{example}[Is a model at least as good as all its competitors?]\label{ex:loss}
		Let $L_{0,t},L_{1,t},\dots,L_{p,t}$ be the losses incurred in round $t$ by a candidate model $0$ and by $p$ competitors, for instance the values of a proper scoring rule of $p+1$ forecasters for the same target \citep{GneitingRaftery2007,WaghmareZiegel2026}. Set $X_{i,t}=L_{0,t}-L_{i,t}$. Then $\calH_i$ states that the candidate is, conditionally on the past, at least as good as competitor $i$, and $\calH$ states that it is at least as good as every competitor. Rejecting $\calH$ at a stopping time provides evidence that the candidate is no longer worth considering.
	\end{example}

	\begin{example}[Online A/B testing]\label{ex:ab-testing}
		Consider an online A/B test comparing two website designs, A and B, across several performance metrics, such as duration of stay, click-through rate, and conversion rate. The aim is to determine whether design B performs better than the benchmark A on at least one of these metrics, and should thus be considered as a potential replacement. Here, $\calH_i$ states that, conditionally on the past, design B performs no better than A on measure $i$. As data arrive sequentially, the experimenter continuously monitors the accumulating evidence against $\calH$, stating that B does not outperform A on any criterion.
	\end{example}

	The modern tool for anytime-valid testing is the \emph{e-process} \citep{RamdasGruenwaldVovkShafer2023}: a nonnegative, adapted process $(E_t)_{t\in \N}$ that is dominated by a supermartingale with initial value $1$ under every distribution in the null, so that, by Ville's inequality, for any $\alpha \in (0,1)$, $\Prob(\exists t\geq 1:E_t\ge1/\alpha)\le\alpha$. That is, large values of an e-process provide evidence against the null, and $\psi_t=\ind\{E_t\ge 1/\alpha\}$, $t\in \N$, defines an anytime-valid test with time-uniform type-I error control at level $\alpha$. 
	We refer to \citet{RamdasWang2025} for a comprehensive introduction to the subject.

	By the useful property that e-processes are closed under convex combinations, a standard route to test the intersection hypothesis $\calH$ is to first construct powerful e-processes $(E^{(i)}_t)_{t\in \N}$ for each $\calH_i$ individually and then combine them by taking their arithmetic average, \begin{equation}\label{eq:Eavg}
		\Eavg_t=\frac1p\sum_{i=1}^p E^{(i)}_t\,,\qquad t\in \N\,.
	\end{equation}
	Since $\calH\subseteq\calH_i$ for every $i$, each $(E^{(i)}_t)_{t\in\N}$ is also an e-process under $\calH$, and hence so is $(\Eavg_t)_{t\in\N}$. Averaging is not merely convenient: among symmetric merging functions for e-values, the arithmetic mean is essentially the only admissible one \citep{VovkWang2021}, and the construction \eqref{eq:Eavg} is the standard way of testing an intersection hypothesis; see, e.g., \citet{VovkWang2023,fan2025testing,e-closure,arnold2026sequential}.

	Averaging the processes has two costs. First, a \emph{dilution} cost: if only one coordinate hypothesis is violated, only one coordinate carries evidence, while the other $p-1$ e-processes stay below one in expectation. Consider, for example, the situation in Example~\ref{ex:loss} above where the candidate model is the second best among all models, so that all pairwise comparisons except one are redundant. In this case, the average process exceeds $1/\alpha$ only when the violated coordinate's e-process exceeds $p/\alpha-p+1\approx p/\alpha$, and hence must be about $p$ times larger than the corresponding single-coordinate test. 
	Second, and more fundamentally, there is a \emph{pooling} cost, which affects the rate at which evidence accumulates rather than a constant factor. Averaging amounts to splitting the initial wealth among $p$ separate bettors, each betting on a single coordinate, who never pool their winnings. Hence $\Eavg_t\le\max_i E^{(i)}_t$, and the growth rate of the average equals that of its fastest-growing component. A single bettor who stakes on all coordinates in each round and reinvests the joint wealth can do better: if several coordinates carry evidence, their growth rates can add up, and under negative correlation the gain can be even larger, since the bets on different coordinates hedge each other and thus permit larger stakes at the same risk. We make these statements precise in Section~\ref{sec:toy} and Proposition~\ref{prop:additive}.

	For the sake of exposition, assume that the coordinates are bounded, $\lVert \bX_{t}\rVert_{\infty}\le c$, for $c=1$ without loss of generality; Section~\ref{sec:gauss} treats Gaussian coordinates. 
	\citet{eugenio2026} has recently shown that every e-process for the conditional intersection hypothesis $\calH$ at \eqref{eq:H} is dominated pointwise by an e-process of the form
	\begin{equation}\label{eq:Ejoint}
		E_t=\prod_{s\le t}\bigl(1+\blam_s^\T\bX_s\bigr)\,,\qquad t\in \N\,,
	\end{equation}
	with $\blam_s\in\Lam$ predictable, for  $ \Lam=\{\blam\in\R^p:\ \blam\ge\bzero,\ \sum_{i=1}^p \lambda_i\le1\}$ the polytope of coefficient vectors that keep the factors in~\eqref{eq:Ejoint} nonnegative for every $\bX_s$.
	For sequentially testing $\calH$, nothing is lost, therefore, by restricting attention to test supermartingales of the form \eqref{eq:Ejoint} and the question of finding powerful e-processes for $\calH$ reduces to finding optimal parameters $\blam_s\in\Lam$, which we refer to as \emph{multivariate bets}.  The univariate analogue of this admissibility result was established earlier by \cite{eugenio2025optimal-coin-betting}, and powerful univariate betting strategies have been studied extensively in the literature; see, e.g., \cite{WaudbySmithRamdas2024,OrabonaJun2023,WangWangZiegel2025}, among others. In contrast, the problem of choosing optimal multivariate betting strategies in an online setting has received surprisingly little attention, with the universal-portfolio confidence sequences of \citet{RyuWornell2024} as a notable exception. 
	In particular, it remains unclear how the dependence structure between coordinates should enter the optimal bet, and how much can be gained by exploiting this dependence relative to betting coordinatewise. The following example motivates the terminology of \emph{multivariate betting}.

	\begin{example}[Testing by betting]\label{ex:testing_by_betting}
		In the language of ``testing by betting'' \citep{Shafer2021}, a forecaster claims that $\calH$ holds, while a sceptic tries to discredit this claim by making money against it. Before round $t$, the forecaster offers $p$ tickets: one unit staked on ticket $i$ pays back $1+X_{i,t}$ once the outcome is revealed. Under $\calH$, no ticket is favourable to the sceptic, since $\E[1+X_{i,t}\mid\calF_{t-1}]\le 1.$
		If the sceptic starts with unit wealth and, before round $t$, stakes the fraction $\lambda_{i,t}\ge0$ of her current wealth on ticket $i$, keeping the remainder $1-\sum_{i=1}^p\lambda_{i,t}\ge0$ as cash, then her wealth
		after $t$ rounds is exactly \eqref{eq:Ejoint}.

		The averaging construction \eqref{eq:Eavg}, in contrast, describes a more restricted sceptic who delegates betting to $p$ individual bettors, each receiving an initial capital of $1/p$ and the task of making money on ticket $i$. Each bettor operates independently, observing only the outcomes of her own ticket and reinvesting only her own gains. In particular, the bettors cannot transfer wealth between them or exploit dependence between tickets, for instance that two tickets tend to win or lose together. The question studied in this paper can therefore be phrased as follows: how should the sceptic allocate her wealth across the tickets instead, and how much faster can she get rich by exploiting their dependence?
	\end{example}

	In light of the admissibility results above, we ask how to choose $(\blam_t)_{t\in\N}\subseteq\Lam$ so as to reject the null as quickly as possible when it is violated. By passing from admissibility to optimality, we adopt a criterion that has become standard in the e-value literature, the \emph{expected logarithmic growth rate}, or \emph{e-power}, under the alternative; see \citet{Kelly1956,Breiman1961,Shafer2021,GruenwaldHeideKoolen2024,LarssonRamdasRuf2024} for its origin and development.

	Our contribution in this paper is fourfold. First, we determine and analyse the growth-rate optimal multivariate betting parameter for a general quadratic target functional. The optimal bet is characterised by a quadratic programme whose solution identifies the coordinates worth betting on, and the sign of the correlations decides whether the gain over betting on single coordinates is at most additive or super-additive. Second, we quantify how much faster the corresponding optimal e-process can reject than the averaging construction, through lower bounds on the expected rejection time that split the gain into a dilution term and a covariance term. In a nutshell, the optimal multivariate growth rate always dominates the largest individual growth rate, which in turn dominates the growth rate of the averaging construction. Third, for Gaussian vectors, where the covariance enters the validity of the e-process, we show that the natural plug-in of the sample covariance does not yield an e-process, and we propose an epoch construction that inflates the sample covariance on a geometric grid of refit times by quantiles of a Wishart pivot, thereby restoring a time-uniform type-I error guarantee at slightly increased level $\alpha+\delta$.
	Fourth, we study how much of the multivariate gain persists when the alternative must be learned from data, and compare the two approaches with the method of mixtures, which is competitive but can be sensitive to the choice of the prior. Our simulations show that the proposed plug-in strategy can outperform multivariate mixtures even in moderate dimensions and in the bounded setting, where the latter serves as a natural benchmark due to its logarithmic regret guarantee. Moreover, unlike the method of mixtures, which identifies the growth-optimal bet only implicitly through posterior concentration, our quadratic programme explicitly characterises the role of correlations.

	The paper is organised as follows. Section \ref{subsec:related_work} discusses relevant related literature. Section~\ref{sec:setup} introduces the necessary background and illustrates the role of dependence through a bivariate toy example. In Section~\ref{sec:growth}, we study optimal multivariate bets as constrained maximisers of a quadratic functional. Sections~\ref{sec:bounded} and~\ref{sec:gauss} treat bounded and Gaussian random vectors, respectively. Section~\ref{sec:sim} reports simulations, Section~\ref{sec:casestudy} illustrates multivariate betting through a real-world case study, and Section~\ref{sec:discussion} concludes. The appendix contains all proofs and additional material.

	\subsection{Related work and connections to portfolio theory}\label{subsec:related_work}

	For Gaussian vectors, sequential mean-inference clearly predates
	the recent literature on anytime-valid inference: 
	\citet{JacksonBradley1961} developed sequential $\chi^2$- and $T^2$-tests for multivariate Gaussian means, considering hypotheses specified by Mahalanobis distance. Similarly, \citet{Khan1978} constructed confidence sequences based on Mahalanobis distance and Hotelling's $T^2$ statistic. Both approaches are direction-agnostic, rather than targeting specific directions of departure from the null.
	For the one-sided null against an unrestricted alternative at a fixed sample size, the likelihood-ratio (LR) statistic is the squared Mahalanobis distance from the sample mean to the nonpositive orthant, following a $\bar\chi^2$ distribution at the least favourable null; see \citet{Kudo1963,Perlman1969, Wolak1988}, or \citet{Wolak1989} for linear models. 
	Our proposed plug-in strategy is based on the same inequality-constrained LR optimisation (Remark~\ref{rem:ripr}), but selects bets predictably, thereby extending the classical fixed-sample approach to anytime-valid inference. 
	For two-sided alternatives, exact anytime-valid procedures already exist: See \citet{WangRamdas2023} for the univariate $t$-test, and \citet{PerezOrtizLardyHeideGruenwald2022}, \citet{LindonHamTingleyBojinov2022} and \citet{Lindon2026} for linear models and the multivariate mean, where the likelihood ratio of a maximal invariant, or equivalently a right-Haar prior on the nuisance parameters, yields a test martingale and sequential $t$-, $F$- and Hotelling-type tests. These constructions rest on the invariance of both hypotheses under the affine group that leaves the covariance unrestricted, and the one-sided alternative $\bmu\notin(-\infty,0]^p$ is not invariant under that group, so they do not apply to \eqref{eq:H} directly. In another line of work, \citet{ChuggWangRamdas2023} and \citet{WhitehouseWuRamdas2025} derive time-uniform confidence spheres and self-normalised concentration bounds for means of random vectors under sub-Gaussian and heavier-tailed assumptions.

	For bounded vectors, our analysis is closely connected to portfolio theory, as already suggested by the betting interpretation. In particular, the quadratic objective of Section~\ref{sec:growth} is exactly the classical mean-variance criterion of \citet{Markowitz1952,Markowitz1959}. Its interpretation as an approximation to expected log utility, and the accuracy of this approximation, have been studied extensively in the economic literature; see, e.g.,  \citet{Hakansson1971,Markowitz1976,Pulley1983,KrollLevyMarkowitz1984,Markowitz2014}. These approximations are particularly accurate when returns are small, a regime relevant to sequential testing since weak signals typically lead to small optimal bets.
	Another connection to portfolio theory concerns the trade-off between diversification gains and estimation risk. \citet{DeMiguelGarlappiUppal2009} and \citet{TuZhou2011} demonstrate that estimated mean-variance portfolios can perform worse out of sample than naive $1/p$ diversification, as the potential gains from optimisation may be outweighed by estimation error. A similar trade-off arises in our setting: the averaging construction~\eqref{eq:Eavg} divides initial wealth equally among coordinatewise bettors, avoiding the need to learn the cross-coordinate dependence structure but incurring a dilution cost. In contrast, joint plug-in betting can exploit dependence at the cost of a higher-dimensional learning problem. Sections~\ref{sec:sim} and~\ref{sec:casestudy} illustrate this trade-off.

	Universal portfolios \citep{Cover1991,CoverOrdentlich1996} achieve logarithmic regret relative to the best constant-rebalanced portfolio in hindsight. \citet{OrabonaJun2023} exploited this connection to construct tight confidence sequences for bounded means, whereas \citet{WaudbySmithSandovalJordan2025} showed that sublinear regret relative to the best constant bet implies asymptotic log-optimality and, under suitable conditions, asymptotically optimal expected rejection times as $\alpha\downarrow 0$.

	The closest construction to ours is that of \citet{RyuWornell2024}, who construct confidence sequences for bounded random vectors using joint bets combined through universal portfolios. Their focus, however, is on two-sided confidence sets rather than on how cross-coordinate dependence affects optimal betting strategies. More recently, \citet{MartinezTaboadaRamdas2026} developed Gaussian-efficient univariate betting strategies for bounded observations, identifying extensions to vector-valued means as an open direction, while \citet{Zhao2026} connected vector-valued betting against convex target sets to Blackwell approachability. Our focus differs from these works in studying joint betting for one-sided intersection hypotheses, and in particular how cross-coordinate dependence determines the potential gains over coordinatewise betting.
	\section{Preliminaries}\label{sec:setup}

	\subsection{Notation and hypotheses}
	We let $[p]=\{1,\ldots, p\}$, $\Delta = \{\bw \in [0,1]^p:\ \sum_{i=1}^p w_i = 1\}$, and $\Lam=\{\blam\in [0,1]^p:\  \sum_{i=1}^p \lambda_i\le1\}$.
	Inequalities between vectors are componentwise, and $\bzero$ and $\boldone$ denote the zero and one vectors, respectively. For symmetric matrices $A,B\in\R^{p\times p}$, we write $A\preceq B$ and $A\prec B$ if $B-A$ is positive semidefinite and positive definite, respectively. For a vector $\bm v\in\R^p$, a matrix $A\in\R^{p\times p}$ and index sets $\mathcal{S},\mathcal{T}\subseteq[p]$, we write $\bm v_{\mathcal{S}}=(v_i)_{i\in\mathcal{S}}$ and $A_{\mathcal{S}\mathcal{T}}=(A_{ij})_{i\in\mathcal{S},\,j\in\mathcal{T}}$ for the corresponding subvector and submatrix.

	We assume that the data sequence $(\bX_t)_{t\in\N}\subseteq \R^p$ is defined on some measurable space $(\Omega,\calF)$, adapted to some filtration $(\calF_t)_{t\in\N}$ with $\calF_t=\sigma(\{\bX_s, s\leq t\})$ unless stated otherwise. We let $\mathfrak{P}$ denote the space of all probability measures on $(\Omega,\calF)$, and call $\mathcal{P}\subseteq\mathfrak{P}$ a \emph{(null) hypothesis}. For example, the hypothesis $\calH$ at \eqref{eq:H} contains all measures $\Prob\in\mathfrak{P}$  such that $\E_\Prob[\bX_t\mid\calF_{t-1}]\le\bzero$ for all $t\in\N$.

	For our power analyses, we fix an \emph{alternative} $\Q\notin\calH$ under which $(\bX_t)_{t\in\N}$ are i.i.d.\ copies of a random vector $\bX$ with finite second moment, and write
	\[
	\bmu=\E_\Q[\bX],\qquad \Sigma=\Cov_\Q(\bX),\qquad M=\E_\Q[\bX\bX^\T]=\Sigma+\bmu\bmu^\T,
	\]
	for the mean, the covariance and the second-moment matrix. The assumption $\Q \notin \calH$ implies that there exists at least one $i\in [p]$ with $\mu_i>0$.

	We stress that the i.i.d.\ assumption under the alternative is made only to analyse the power of our e-processes and is not required for their validity: all e-processes studied in this paper remain valid for the conditional null $\calH$ at~\eqref{eq:H} without any i.i.d.\ assumption.

	All e-processes studied in this paper are actually test supermartingales, and of the form
	\begin{equation}\label{eq:e-process_general_form}
		E_t=\prod_{s\leq t} e_s(\bX_s,\blam_s)\,,\qquad t\in\N\,,
	\end{equation}
	for increments $e_s$ depending on the outcome $\bX_s\in\R^p$, and a predictable betting parameter $\blam_s$ in some set of allowed bets $K\subseteq \R^p$. The process \eqref{eq:e-process_general_form} being a test supermartingale implies that its increments are \emph{conditional e-values} for $\calH$, that is $\E_\Prob[e_t(\bX_t,\blam_t)\mid \calF_{t-1}]\leq 1$, for all $t\in\N$ and $\Prob\in\calH$. 
	Under the alternative $\Q$, the increments are i.i.d.\ under a constant strategy, and we define the \emph{growth rate} of a bet $\blam$ as its expected log increment under $\Q$,
	\begin{equation}\label{eq:def_GRO}
		\ell(\blam):= \E_\Q\big(\log [e(\bX,\blam)]\big)\,,\qquad \blam\in K\subseteq\R^p\,.
	\end{equation}
	Maximising the growth rate corresponds to accumulating evidence as quickly as possible in the long run and, under regularity, minimises the expected stopping time $\tau_\alpha=\inf\{t\in\N: E_t\ge 1/\alpha\}$ as $\alpha\downarrow0$; see, e.g.,~\cite{GruenwaldHeideKoolen2024} for a discussion of the criterion~\eqref{eq:def_GRO}.

	\subsection{The averaging approach}

	In this section, we discuss the averaging approach from the introduction in more detail, and show that it can itself be viewed as a special case of multivariate betting. For the sake of exposition, we again assume bounded coordinates, $\lVert \bX_{t}\rVert_{\infty}\le 1$.

	For each single coordinate $i\in [p]$, consider the componentwise \emph{coin-betting e-processes} 
	\begin{equation*}
		E^{(i)}_t=\prod_{s\le t}\bigl(1+\lambda_{i,s}X_{i,s}\bigr)\,,\qquad t\in\N\,,
	\end{equation*}
	for $ (\lambda_{i,t})_{t\in \N}\subseteq[0,1]$ predictable, and let $(\Eavg_t)_{t\in \N}$ be their arithmetic mean~\eqref{eq:Eavg}.

	Merging the processes is a special case of merging the increments: indeed, with the wealth-proportional predictable weights $\tilde{w}_{i,s}=E^{(i)}_{s-1}\big/\sum_{j=1}^p E^{(j)}_{s-1}$, $s\geq 2$, and $\tilde{w}_{i,1}=p^{-1}$ we have
	\[
	\sum_{i=1}^p \tilde{w}_{i,s}\bigl(1+\lambda_{i,s}X_{i,s}\bigr)= \sum_{i=1}^p \frac{E^{(i)}_{s-1}}{\sum_{j=1}^p E^{(j)}_{s-1}}\bigl(1+\lambda_{i,s}X_{i,s}\bigr)= \frac{\sum_{i=1}^p E^{(i)}_s}{\sum_{j=1}^p E^{(j)}_{s-1}}, \quad s \ge 2,
	\]
	so that the product over $s\le t$ telescopes to $\Eavg_t$, that is $\Eavg_t$ at~\eqref{eq:Eavg} equals
	\begin{equation}\label{eq:incrementmerge}
		\prod_{s\le t}\sum_{i=1}^p \tilde{w}_{i,s}\bigl(1+\lambda_{i,s}X_{i,s}\bigr)= \prod_{s\le t} \left(1+\sum_{i=1}^p \tilde{w}_{i,s}\lambda_{i,s}X_{i,s}\right)\,.
	\end{equation}
	The last equality follows by the normalisation of the predictable weights and shows that the averaging approach is a special instance of multivariate betting for $\blam_{s}= (\tilde{w}_{i,s}\lambda_{i,s})_{i\in[p]}$. The following lemma shows that the class of multivariate bets coincides exactly with the above construction when $\tilde{w}_{i,s}$ in~\eqref{eq:incrementmerge} are allowed to be arbitrary predictable weights on the increments.
	\begin{lemma}%
		\label{prop:factor}
		The set of vectors $\blam\in\R^p$ of the form $\lambda_i=w_i\tilde\lambda_i$ with $\bw\in\Delta$ and $\tilde\lambda_i\in[0,1]$ equals the polytope $ \Lam$. Consequently, the processes~\eqref{eq:incrementmerge} for predictable $\lambda_{i,t}\in[0,1]$ and arbitrary predictable  $\bw_t\in\Delta$ 
		are exactly the multivariate betting processes \eqref{eq:Ejoint}.

	\end{lemma}

	The averaging construction is therefore a joint bet of the form~\eqref{eq:Ejoint}, placing on each coordinate $i$ a stake proportional to the wealth accumulated by that coordinate so far, a ``follow the wealth'' rule with a natural Bayesian interpretation. It is a legitimate path in $\Lam$, but one chosen without any regard to the covariance between the coordinates, and Section~\ref{sec:growth} shows how far it is from growth-optimal even when each $\lambda_{i,t}$ is chosen growth-optimally for its own coordinate.

	\begin{remark}[Predictable bounds and normalised increments]\label{rem:normalised}
		The bound $\lVert \bX_{t}\rVert_{\infty}\leq 1$ used throughout the paper is without loss of generality. For the more general case, where $|X_{i,t}|\leq c_i$, for $c_i>0$, the set of allowed multivariate bets equals $ \Lam_{\bc}=\{\blam\in\R^p:\ \blam\ge\bzero,\ \sum_{i=1}^p c_i\lambda_i\le1\}$. Moreover, the bounds may also be predictable and time-varying; see, e.g., \cite{arnold2026sequential} for predictable bounds of the score differences for the quantile score or the continuous ranked probability score. For $|X_{i,t}|\le c_{i,t}$ with $\calF_{t-1}$-measurable $c_{i,t}>0$, let $Z_{i,t}=X_{i,t}/c_{i,t}\in[-1,1]$. Then, $\E[Z_{i,t}\mid\calF_{t-1}]=\E[X_{i,t}\mid\calF_{t-1}]/c_{i,t}$, and the conditional null $\calH$ at \eqref{eq:H} is thus unchanged by normalising the data with the predictable bounds $c_{i,t}>0$. 
	\end{remark}

	\begin{remark}[One-sided bounds suffice for validity]\label{rem:onesided}
		For a predictable sequence $(\blam_t)_{t\in\N}\subseteq\Lam$ and $\Prob\in\calH$, we have $\E_\Prob[1+\blam_t^\T\bX_t\mid\calF_{t-1}]=1+\blam_t^\T\E_\Prob[\bX_t\mid\calF_{t-1}]\le1$, so $(E_t)_{t\in\N}$ at \eqref{eq:Ejoint} is a test supermartingale for $\calH$ as soon as its factors are nonnegative. Since $\blam_t\ge\bzero$ and $\sum_{i=1}^p\lambda_{i,t}\le1$, this only requires lower bounds $X_{i,t}\ge-1$ and the upper bounds play no role for validity. We nevertheless work under the two-sided bound for the sake of clarity: the power analysis of Section~\ref{sec:bounded} uses that the log-increments $\log(1+\blam^\T\bX_t)$ are bounded in $\blam$ on a slightly restricted set of bets preventing betting all capital at once. With lower bounds only, the log-increments remain bounded below but not above, and all steps go through under moment conditions on $\bX_t$ instead, at the price of a heavier notation.
	\end{remark}

\subsection{The method of mixtures}\label{sec:mixtures}

The averaging construction combines $p$ e-processes with the fixed weights $1/p$. 
The \emph{method of mixtures} \citep{Robbins1970} in contrast averages evidence over the bets themselves:  
For any probability distribution $\pi$ on the set of allowed bets $K$, the mixture
\begin{equation}\label{eq:mixture}
	\Emix_t=\int_K E^{(\blam)}_t\,\pi(\dd\blam)\,,\qquad t\in\N\,,
\end{equation}
is again an e-process for $\calH$, for $E^{(\blam)}_t=\prod_{s\le t}e(\bX_s,\blam)$ the e-process~\eqref{eq:e-process_general_form} under the constant bet $\blam\in K$. 
The choice of a bet is thus replaced by a prior $\pi$ on the bets. 
In the bounded case, where $K=\Lam$, the family of increments $1+\blam^\T\bx$ is closed under convex combinations, and the mixture is then itself a multivariate bet of the form \eqref{eq:Ejoint}:
\begin{equation}\label{eq:mixture_telescope}
	\Emix_t=\prod_{s\le t}\bigl(1+\barlam^{\mix\T}_s\bX_s\bigr)\,,\qquad \barlam^{\mix}_s=\frac{\int_\Lam\blam\,E^{(\blam)}_{s-1}\,\pi(\dd\blam)}{\int_\Lam E^{(\blam)}_{s-1}\,\pi(\dd\blam)}\in\Lam\,,
\end{equation}
with the predictable bet $\barlam^{\mix}_s$ being the posterior mean of $\pi$ given the wealth of each constant bet; see Appendix~\ref{app:up} for more details. 
Like the averaging construction, the method of mixtures is agnostic to the dependence between the coordinates.

\subsection{A bivariate toy example}\label{sec:toy}

Next, we illustrate with an example how the dependence between the coordinates enters the multivariate bet. For simplicity, assume that $(\bX_t)_{t\in \N}$ are i.i.d.\ Gaussian $\mathcal{N}(\bmu,\Sigma)$, such that
\begin{equation}\label{eq:Egauss_toy}
	E_t=\prod_{s\le t}\exp\bigl(\blam_s^\T\bX_s-\frac12\blam_s^\T\Sigma\blam_s\bigr)
\end{equation}
is a test supermartingale under $\calH$ for any predictable sequence of bets $(\blam_t)_{t\in \N}\subseteq \R^p_{\geq 0}$. Under the alternative, that is $\mu_i>0$ for at least one $i$, its growth rate~\eqref{eq:def_GRO} is exactly
\begin{equation}\label{eq:rategauss_toy}
	\ell(\blam)=\E_\Q\bigl[\log\exp(\blam^\T\bX-\tfrac12\blam^\T\Sigma\blam)\bigr]=\blam^\T\bmu-\tfrac12\blam^\T\Sigma\blam\,,\qquad \blam\geq \bzero\, .
\end{equation}
The mean rewards the bet linearly and the covariance penalises it quadratically, and it is the penalty that couples the coordinates. 

\begin{example}[A bivariate toy example]\label{ex:toy}
	For $p=2$, let both coordinates have unit variance and correlation $\rho\in(-1,1)$.
	The unrestricted maximiser of $\ell$ at~\eqref{eq:rategauss_toy} over $\R^2$ equals
	\begin{equation}\label{eq:unconstrained_maximizer_toy_example}
		\Sigma^{-1}\bmu=\frac{1}{1-\rho^2}\begin{pmatrix*}
			\mu_1-\rho\mu_2\\
			\mu_2-\rho\mu_1
		\end{pmatrix*}\,.
	\end{equation}
	Assume first that $\mu_1\ge\mu_2>0$, so that both hypotheses $\calH_i$ are violated but the first coordinate carries the stronger signal. Then,
	the second component of~\eqref{eq:unconstrained_maximizer_toy_example} is positive for $\mu_2>\rho\mu_1$. Otherwise, if $\mu_2\leq\rho\mu_1$, the sign constraint is active, and the optimal bet is given by $(\mu_1,0)$, placing all its stake on the coordinate with the larger violation.
	For negative correlation both components in~\eqref{eq:unconstrained_maximizer_toy_example} are positive, both coordinates are always bet on, and the size of the optimal joint bet grows as $\rho\to -1$. In a round in which coordinate $1$ falls below its mean, coordinate $2$ tends to lie above it, so betting on both cancels part of the return fluctuation: In \eqref{eq:rategauss_toy}, this is the cross term of $\blam^\T\Sigma\blam=\lambda_1^2+\lambda_2^2+2\rho\lambda_1\lambda_2$, which is negative for $\rho<0$. The optimal growth rate is
	\begin{equation*}
		\max_{\blam \geq \bzero}\ell(\blam)=\begin{cases}
			\frac{\mu_1^2+\mu_2^2-2\rho\mu_1\mu_2}{2(1-\rho^2)}&\text{for }\rho<\mu_2/\mu_1\,,\\
			\frac{\mu_1^2}{2}&\text{otherwise}.
		\end{cases}\qquad 
	\end{equation*}
	As we show below, the averaging construction grows at the rate of its fastest-growing component, which in this case is $\mu_1^2/2$. In particular, for $\mu_1=\mu_2$, the joint bet is faster by the factor $2/(1+\rho)$: twice as fast for independent coordinates, equally fast as $\rho\to1$, and unboundedly faster as $\rho\to-1$, where $X_1+X_2=\mu_1+\mu_2$ is deterministic and betting equally on both coordinates is riskless. The same mechanism produces a feature that is surprising at first sight: a coordinate with nonpositive mean can be worth betting on. With $\mu_2\leq0$ and $\rho<0$ such that the second component of~\eqref{eq:unconstrained_maximizer_toy_example} is positive, coordinate $2$ is bet on and raises the rate strictly above $\mu_1^2/2$. The averaging construction in contrast would never bet on this coordinate, since on its own it carries no evidence. 
\end{example}

\begin{remark}\label{rem:hedge}
	In Example~\ref{ex:testing_by_betting}, the joint sceptic, knowing that two tickets tend to pay out in opposite rounds, buys both simultaneously since losses on one are compensated by gains on the other. 
	Betting on both tickets thus provides a hedge, reducing the variance of the combined bet and allowing her wealth to grow faster. 
	Similarly, even a ticket with negative expected return may be worth betting on if it is negatively correlated with a profitable ticket, an effect that an individual bettor in the restricted averaging construction cannot exploit, since there, outcomes of the tickets are observed in isolation.

	In the language of testing by betting, this article thus addresses questions such as: If the forecaster is wrong about both components, should the sceptic bet on both tickets or concentrate on the one with the higher expected return? Or can it ever be beneficial to bet on a ticket with negative expected return? The answers to these questions depend crucially on the dependence structure between the components. In particular, whether a coordinate is worth betting on is a joint property of $\bmu$ and $\Sigma$, rather than a coordinatewise one.

\end{remark}

\section{The growth-optimal bet and the role of the covariance}\label{sec:growth}

\subsection{A quadratic growth functional}\label{sec:quadratic}

For a fixed mean vector $\bmu\in\R^p$, a symmetric positive definite curvature matrix $Q\in\R^{p\times p}$, and a closed convex set $K\subseteq\R^p_{\geq0}$ of admissible bets with $\bzero\in K$, we define 
\begin{equation}\label{eq:surrogate}
	\phi(\blam):=\blam^\T\bmu-\frac12\blam^\T Q\blam,\qquad \phi^*:=\max_{\blam\in K}\phi(\blam),\qquad \barlam:=\argmax_{\blam\in K}\phi(\blam).
\end{equation}
The maximiser $\barlam$ exists and is unique because $\phi$ is strictly concave and coercive, and $K$ is closed and convex. In this paper, two instances are of particular interest: Firstly, the case of bounded vectors (Section~\ref{sec:bounded}), where $Q=M$ is the second-moment matrix, $K=\Lam$, and $\phi$ is a quadratic surrogate of the exact growth rate $\E_\Q\log(1+\blam^\T\bX)$. Secondly, for Gaussian vectors (Section~\ref{sec:gauss}), we have $Q=\Sigma$, $K=\R^p_{\ge0}$, and $\phi$ is the exact growth rate of the Gaussian exponential supermartingale~\eqref{eq:Egauss_toy}.
In the small-signal regime relevant for testing, where the means are of smaller order than the noise, we have $M=\Sigma+\bmu\bmu^\T\approx\Sigma$ and the two instances differ only in the admissible set. 

For $\bc\in\R^p_{\ge0}$, we let
\begin{equation*}
	K_{\bc}:=\Bigl\{\blam\in\R^p:\ \blam\ge\bzero,\ \bc^\T\blam\le1\Bigr\}\,,
\end{equation*}
so that $K_{\boldsymbol{1}}=\Lam$ and $K_{\bzero}=\R^p_{\ge0}$.

When the unconstrained maximiser is admissible, setting the gradient to zero gives
\begin{equation}\label{eq:unconstrained}
	\barlam=Q^{-1}\bmu,\qquad \phi^*=\phi(\barlam)=\frac12\bmu^\T Q^{-1}\bmu \,.
\end{equation}
For $i\in[p]$, we also introduce the componentwise  functional
\begin{equation*}
	\phi_i(\lambda) = \lambda \mu_i - \frac{\lambda^2 Q_{ii}}{2}\,,\qquad \lambda\in\mathrm{Pr}_i(K_{\bc})\,,
\end{equation*}
for the projection $\mathrm{Pr}_i(\bx) = x_i$. It follows directly that
\begin{equation*}
	\argmax_{\lambda\in \mathrm{Pr}_i(K_{\bc})}\phi_i(\lambda)\leq \kappa_i :=\frac{(\mu_i)_+}{Q_{ii}}\,,\qquad 
	\phi_i^*:=\max_{\lambda\in\mathrm{Pr}_i(K_{\bc})}\phi_i(\lambda)\leq \phi_i(\kappa_i)=\frac{(\mu_i)_+^2}{2Q_{ii}}\,.
\end{equation*}
Optimising each $\phi_i$ individually rescales each mean coordinate by the corresponding diagonal entry of $Q$ and ignores the off-diagonal terms, whereas \eqref{eq:unconstrained} uses the full inverse $Q^{-1}$, with the two coinciding when $Q$ is diagonal, that is, when the coordinates are uncorrelated. We will see that the growth rate of the averaging approach is bounded above by the best single-coordinate rate $\max_i\phi_i^*$, which in turn is bounded above by the optimal multivariate rate $\phi^*$. Equality in the latter bound holds if and only if $\barlam$ is supported on a single coordinate. Otherwise, the joint bet achieves a strictly larger growth rate.
\begin{remark}\label{rem:aGRAPA}In the univariate case, \citet{WaudbySmithRamdas2024} suggested the rule
	\begin{equation}\label{eq:aGRAPA}
		\lambda_t=\frac{\hat\mu_{t-1}}{\hat\sigma^2_{t-1}+\hat\mu_{t-1}^2}\lor 0\,,
	\end{equation}
	for sequentially testing $\calH$ with the e-process $E_t=\prod_{s \leq t}(1+\lambda_s X_s)$, which results by replacing the log in the empirical growth rate $\hat{\E}_{t-1}[\log(1+\lambda X)]$ by its second order approximation $\log(1+\lambda x) \approx \lambda x -\tfrac12\lambda^2x^2$, $|\lambda x|\leq 1$. The fractions $\kappa_i$ can thus be interpreted as the componentwise theoretical counterparts of the aGRAPA rule~\eqref{eq:aGRAPA}. 
\end{remark}

\subsection{The constrained optimum and its active set}

The constrained optimum is described by the KKT conditions and partitions the coordinates into those that are bet on and those that are dropped.

\begin{lemma}[KKT characterisation of the optimal bet]\label{prop:kkt}
	Let $K=K_{\bc}$ for some $\bc\in\R^p_{\ge0}$. Define the inactive set $\calI=\{i:\bar\lambda_i>0\}$ and the active set $\calA=\{i:\bar\lambda_i=0\}$. There exists a multiplier $\theta\ge0$ for the stake constraint $\bc^\T\barlam \leq 1$, with $\theta(\bc^\T\barlam-1)=0$, such that
	\[
	\barlam_\calI=(Q_{\calI\calI})^{-1}\bigl(\bmu_\calI-\theta\bc_\calI\bigr)\ge\bzero\,,
	\]
	the dual feasibility condition
	\[
	\bmu_\calA-\theta\bc_\calA-Q_{\calA\calI}(Q_{\calI\calI})^{-1}\bigl(\bmu_\calI-\theta\bc_\calI\bigr)\le\bzero
	\]
	holds, and the optimal rate is
	\[
	\phi^*=\frac12\Bigl(\bmu_\calI^\T(Q_{\calI\calI})^{-1}\bmu_\calI-\theta^2\,\bc_\calI^\T(Q_{\calI\calI})^{-1}\bc_\calI\Bigr)\,.
	\]
	When the stake constraint is slack, in particular always when $\bc=\bzero$, then $\theta=0$ and the rate reduces to $\tfrac12\bmu_\calI^\T(Q_{\calI\calI})^{-1}\bmu_\calI$. When it binds,
	\[
	\theta=\frac{\bc_\calI^\T(Q_{\calI\calI})^{-1}\bmu_\calI-1}{\bc_\calI^\T(Q_{\calI\calI})^{-1}\bc_\calI}\,.
	\]
\end{lemma}

The sets $\calI$ and $\calA$ are defined through the solution, so Lemma~\ref{prop:kkt} is a characterisation of the maximiser $\bar\blam$ rather than a formula for computing it. In practice $\barlam$ is obtained by a quadratic programme.

Two features of the lemma are worth stating in words. First, the rate uses the inverse of the principal block $Q_{\calI\calI}$ on the surviving coordinates, while the dropped coordinates enter only through the dual feasibility condition. 
Second, the dual feasibility condition says when a coordinate is dropped: every $i\in\calA$ satisfies $\mu_i\le\theta c_i+Q_{i\calI}\barlam_\calI$, whereas the retained coordinates satisfy this relation with equality, by the first display of the lemma.
A coordinate is thus set to zero not only when $\mu_i\le0$ and it is ``positively correlated'' with the retained ones, but also when $\mu_i>0$, so that it would be bet on in isolation, while its mean is already explained by the retained coordinates; conversely, a coordinate with $\mu_i=0$, or even $\mu_i<0$, can receive a positive stake when it is ``negatively correlated'' with an informative one.

\begin{figure}[h]
	\centering
	\includegraphics[width=\textwidth]{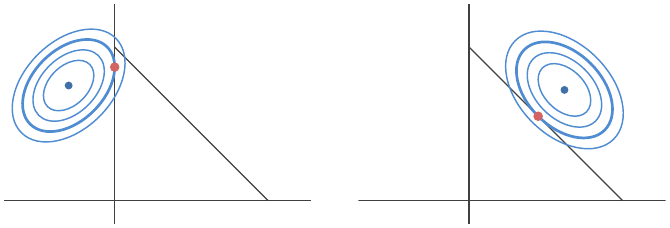}
	\caption{The unconstrained maximiser $\Sigma^{-1}\bmu$ (blue points) and its $Q$-projection onto $\Lambda$ for $Q=\Sigma$ (red points) under negative correlation (left) and positive correlation (right). In the left panel, the projection lies on the $y$-axis, so the optimal multivariate bet places no stake on the $x$-component. In the right panel, the constrained maximiser $\barlam$ lies on the budget face $\blam^\top\boldone=1$, with the optimal bet distributing its stake across both components.}
	\label{fig:projection}
\end{figure}

\begin{remark}[Geometry]\label{rem:geom} For the $Q$-norm, $\|v\|_Q^2=v^\T Qv$, completing the square yields 
	\begin{equation*}\phi(\blam)=\tfrac12\|Q^{-1}\bmu\|_Q^2-\tfrac12\|\blam-Q^{-1}\bmu\|_Q^2 \,.
	\end{equation*}
	The constrained optimum is thus the projection of the unconstrained maximiser $Q^{-1}\bmu$ onto $K$ in the geometry induced by $Q$. 

	Figure~\ref{fig:projection} illustrates the $Q$-projection onto $K=\Lambda$, for $Q=\Sigma=\bigl(\begin{smallmatrix}1&\rho\\\rho&1\end{smallmatrix}\bigr)$, under negative correlation ($\rho<0$, left) and positive correlation ($\rho>0$, right). Maybe surprisingly, the orientation of the ellipses is the opposite of that of the data: for $\rho<0$ the observations scatter along the anti-diagonal, whereas the level sets of the growth rate are stretched along the diagonal. The reason is that the cost of a bet is the variance of its payoff, $\Var(\blam^\T\bX)=\blam^\T\Sigma\blam$, so the change of the growth rate is small in the directions in which the data vary little. That is, for $\rho<0$, a bet can move along the diagonal at little cost. In the limit $\rho\to-1$, the level sets stretch out indefinitely along $(1,1)$, since betting equally on both coordinates becomes riskless.

\end{remark} 

\subsection{The stake constraint}

In this section, we examine the role of the stake constraint $\bc^\top\blam\leq 1$ in more detail. We again set $\bc=\boldone$ without loss of generality; see Remark~\ref{rem:normalised} for the appropriate normalisation under general $\bc\geq\bzero$.

Write $\blam^\circ$ for the maximiser of $\phi$ over the orthant $\R^p_{\geq 0}$, the bet that would be placed without the stake constraint. The stake constraint matters exactly when $\blam^\circ$ is not admissible, and we distinguish three regimes:
In the \emph{Kelly regime}, $\sum_i\lambda^\circ_i\le1$, the stake constraint is slack, $\barlam=\blam^\circ$, and only the sign constraints can be active.
In the \emph{stake-limited regime}, $\sum_i\lambda^\circ_i>1$, the budget binds and the optimum lies on the budget face $\sum_i\lambda_i=1$.
In the \emph{strongly stake-limited regime}, $\max_i\kappa_i\ge1$, already one coordinate alone would risk more than the whole wealth.
For uncorrelated coordinates $\blam^\circ=\bm\kappa$, so the first two regimes are $\sum_i\kappa_i\le1$ and $\sum_i\kappa_i>1$: the Kelly regime is the one in which the single-coordinate Kelly bets can all be placed at the same time. With correlation the sum of the Kelly stakes is only a one-sided proxy.

\begin{lemma}[When the stake constraint binds]\label{lem:binds} 
	Let $Q\succ0$.

	\begin{enumerate}[label=(\roman*),leftmargin=*]
		\item If $\sum_i\lambda^\circ_i\le1$, then $\barlam=\blam^\circ$. If $\sum_i\lambda^\circ_i>1$, then $\sum_i\bar\lambda_i=1$ and $\theta>0$ in Lemma~\ref{prop:kkt}.
		\item If $Q_{ik}\ge0$ for all $i\ne k$, then $\blam^\circ\le\bm\kappa$ and $\sum_i\kappa_i\le1$ implies the Kelly regime. If $Q_{ik}\le0$ for all $i\ne k$, then $\blam^\circ\ge\bm\kappa$ and $\sum_i\kappa_i>1$ implies the stake-limited regime.
		\item If $\kappa_j\ge1$ for a coordinate $j$ with $Q_{jj}\ge Q_{jk}$ for all $k$, then $\sum_i\lambda^\circ_i\ge\kappa_j\ge1$, that is the strongly stake-limited regime implies the stake-limited regime.%
	\end{enumerate}
\end{lemma}

The ``variance condition'' in (iii) cannot be dropped: for $Q=\bigl(\begin{smallmatrix}1&4\\4&100\end{smallmatrix}\bigr)$ and $\bmu=(1.03,5)$ one has $\kappa_1=1.03$ but $\blam^\circ=(0.988,0.011)$ with total stake $0.999$, so the budget is slack. Negative correlations can make the budget bind although $\sum_i\kappa_i\le1$, because the joint bet recruits zero-mean coordinates: in the $p=9$ design of Section~\ref{sec:sim} a single violation with $\kappa=0.64$ gives an orthant optimum with total stake $2.6$. Positive correlations have the opposite effect and can leave the budget constraint slack although $\sum_i\kappa_i>1$.

The following proposition shows that in the strongly stake-limited regime the gain of the joint bet over the best single coordinate is small whatever the covariance.

\begin{proposition}[Gains in the stake-limited regime]\label{prop:stakelimited}
	Let $K=\Lam$, let $\mu_1=\max_i\mu_i>0$, and let $s^*=\max_i\max_{0\le w\le1}(w\mu_i-\tfrac12w^2Q_{ii})$ be the best single-coordinate rate.
	\begin{enumerate}[label=(\roman*),leftmargin=*]
		\item If $\kappa_1\ge1$, then
		\[
		\mu_1\Bigl(1-\frac1{2\kappa_1}\Bigr)\ \le\ s^*\ \le\ \max_{\Lam}\phi\ \le\ \mu_1,
		\qquad\text{hence}\qquad
		\frac{\max_{\Lam}\phi}{s^*}\ \le\ 1+\frac{1}{2\kappa_1-1}.
		\]
		\item The vertex $\be_1$ (all stake on coordinate $1$) is the maximiser of $\phi$ over $\Lam$ if and only if $\kappa_1\ge1$ and $\mu_1-\mu_i\ge Q_{11}- Q_{i1}$ for every $i\ne1$.
	\end{enumerate}
\end{proposition}

In words, part (i) shows that, in the strongly stake-limited regime, the ratio between the optimal multivariate growth rate and the best single-coordinate growth rate is bounded above by a factor that decreases with $\kappa_1$. Importantly, this is precisely the regime in which coordinate $1$ alone already provides strong evidence against the null. Hence, a limited potential gain from multivariate betting is less consequential, since we expect the null to be rejected quickly anyway.
Part (ii) of Proposition~\ref{prop:stakelimited} characterises when all betting capital is placed on the coordinate with the strongest violation of the null. For $Q=\Sigma$ and equal variances $\sigma^2$, the condition in part (ii) becomes $\mu_1-\mu_i\geq (1-\rho_{1i})\sigma^2.$
Thus, all capital is placed on coordinate $1$ if and only if its mean exceeds every other mean by at least $(1-\rho_{1i})\sigma^2$. Positive correlation makes this condition easier to satisfy, whereas negative correlation makes it more stringent.

\subsection{The role of the correlation}\label{sec:correlation}
In this section, we study the role of correlation in more detail, now in the absence of the stake constraint $\bc^\top\blam\leq 1$ considered in the previous section, that is $\bc=\bzero$ and $K=\R^p_{\geq 0}$.

The following proposition shows that the picture of the bivariate toy example from Section~\ref{sec:toy} is general: with nonnegative correlations the gain of multivariate betting over the averaging approach is at most additive, and beating the sum of the single-coordinate rates requires negative correlations.

\begin{proposition}%
	\label{prop:additive}
	Write $\phi_D$ for the functional \eqref{eq:surrogate} with $Q$ replaced by $D=\diag(Q)$.
	\begin{enumerate}[label=(\roman*),leftmargin=*]
		\item If $Q_{ik}\ge0$ for all $i\ne k$, then $\blam^\T Q\blam\ge\blam^\T D\blam$ for every $\blam\in K$, hence
		\[
		\max_{\blam \in K } \phi(\blam) \le\ 
		\max_{\blam \in K } \phi_D(\blam) = \sum_{i:\,\mu_i>0}\frac{\mu_i^2}{2Q_{ii}}\,.
		\]
		\item If $Q_{ik}\le0$ for all $i\ne k$, the inequality in (i) reverses, that is $\max_K\phi\ge\max_K\phi_D$. 

	\end{enumerate}
\end{proposition}

For $Q=\Sigma$ (as in the Gaussian setting), $\phi_D$ is the growth functional of a fictitious problem with the same means and variances but uncorrelated coordinates, so $\max_K\phi_D$ is the rate of the joint bet under independence. Over the orthant that problem decouples and the rate is the sum of the single-coordinate rates $\mu_i^2/(2Q_{ii})$ over all violated components. Proposition~\ref{prop:additive} shows that $\max_K\phi_D$ upper bounds the optimal multivariate growth rate under positive dependence and lower bounds it under negative dependence. 
Recall also that the optimal multivariate growth rate is in all cases at least as large as the best single-coordinate rate, $\max_i(\mu_i)_+^2/(2Q_{ii})$, since the single-coordinate bets are admissible.

\begin{remark}[The two-sided problem]\label{rem:twosided}
	The sign constraint $\blam\ge\bzero$ is what makes the sign of the correlation matter. Consider instead the two-sided hypothesis
	\begin{equation*}
		\tilde{\calH}:\quad \E[X_{i,t}\mid\calF_{t-1}]= 0\quad\text{for all } i\in[p], t\ge1\,.
	\end{equation*}
	For $\tilde{\calH}$, the set of admissible bets becomes the symmetric polytope $\{\blam:\sum_i|\lambda_i|\le1\}$ in the bounded case, and all of $\R^p$ in the Gaussian case. In the testing-by-betting language, a negative betting parameter corresponds to \emph{selling}, rather than \emph{buying}, a bet \citep{shafer2001probability}. Consequently, because selling is allowed under $\tilde{\calH}$, a zero-mean coordinate can serve as a useful hedge for the two-sided hypothesis regardless of whether it is positively or negatively correlated with an informative coordinate, and Proposition~\ref{prop:additive} is therefore specific to the one-sided setting.
	Apart from this distinction, all remaining results extend directly to $\tilde{\calH}$. 
	Finally, note that in some of our main applications, the two-sided hypothesis is arguably less relevant; for example, in forecast comparison, the null hypothesis of exactly equal predictive performance is highly restrictive.
\end{remark}

\begin{remark}\label{rem:plausible}
	When testing several endpoints simultaneously, as in Example~\ref{ex:ab-testing}, their dependence may reflect either trade-offs or common underlying factors. Endpoints are \emph{complementary} (negatively correlated) when improving one comes at the expense of another. For instance, a higher drug dose may relieve the symptoms while increasing adverse side effects; a more aggressive recommendation algorithm may increase click-through rates while reducing time spent per visit; or a discount may increase conversion rates while lowering revenue per order. Conversely, endpoints are \emph{redundant} (positively correlated) when they are driven by a common factor. For example, a drug that slows disease progression may also reduce mortality, while expanded health coverage may improve several health indicators simultaneously; see also the case study in Section~\ref{sec:casestudy}. For the loss differences of Example~\ref{ex:loss}, the default is positive correlation because the differences share the common reference loss $L_0$.

\end{remark}

\section{Bounded vectors}\label{sec:bounded}

Throughout this section, we assume that $\lVert\bX_t\rVert_\infty \leq 1$, and fix an alternative $\Q\notin\calH$ under which $(\bX_t)_{t\ge1}$ is i.i.d.\ and $M=\E_\Q[\bX\bX^\T]\succ0$. We measure the quality of a bet $\blam\in\Lam$ by its expected growth rate
\begin{equation}\label{eq:ell}
	\ell_\Q(\blam):=\E_\Q\bigl[\log(1+\blam^\T\bX)\bigr]\,.
\end{equation}
We let $\ell_\Q^*:=\sup_{\blam\in\Lam}\ell_\Q(\blam)$, write $\lamstar$ for its maximiser. 
Note that $\ell^*_\Q\in[0,\log2]$ is attained, as $\ell_\Q$ is upper semicontinuous on the compact set $\Lam$ with $\ell_\Q(\bzero)=0$, and that $\lamstar$ is unique by strict concavity of $\ell_\Q$, which follows from $M\succ0$.

The exact rate has no closed form. Expanding the logarithm to second order gives
\begin{equation*}
	\bar\ell_\Q(\blam) := \blam^\T\bmu-\tfrac12\blam^\T M\blam=\E_\Q\bigl[\blam^\T\bX-\tfrac12(\blam^\T\bX)^2\bigr]\approx \ell_\Q(\blam)\,,\qquad \blam\in \Lambda\,,
\end{equation*}
the quadratic functional of Section~\ref{sec:growth} with $Q=M$ and $K=\Lam$. We denote its maximiser by $\barlam$, which is unique by assumption. 

\subsection{Lower bounds on stopping times}

The exact rate $\ell^*_\Q$ enters a lower bound on the expected rejection time that holds for every predictable strategy. In the sequel, we fix $\alpha\in(0,1)$, and denote by $\tau^{\mathrm{MV}}_\alpha$ and $\tauavg_\alpha$ the stopping times $\tau_\alpha=\inf\{t\ge1: E_t\ge1/\alpha\}$ with respect to the multivariate and averaging approach, respectively. 

\begin{lemma}[Lower bound on the stopping time for MV betting]\label{thm:lowerMV}
	For any e-process $(E_t)_{t\in\N}$ given at \eqref{eq:Ejoint} with predictable $(\blam_t)_{t\ge1}\subseteq\Lam$, we have
	\[
	\E_\Q[\tau_\alpha]\ \ge\ \frac{\log(1/\alpha)}{\ell^*_\Q}.
	\]
\end{lemma}

The proof rests on the num\'eraire property \citep{LarssonRamdasRuf2024} and is a direct extension of \citet[Theorem~6.2]{WaudbySmithSandovalJordan2025} to multivariate bets. Indeed, for every $\blam\in\Lam$,
\begin{equation}\label{eq:numeraire}
	\E_\Q\Bigl[\frac{1+\blam^\T\bX}{1+\lamstar{}^\T\bX}\Bigr]\le1,
\end{equation}
which follows from the optimality of $\lamstar$. 
Applied conditionally it shows that $E_t/\prod_{s\le t}(1+\lamstar{}^\T\bX_s)$ is a nonnegative $\Q$-supermartingale; optional stopping and Wald's identity finish the argument. We give a self-contained proof in the appendix.

The averaging construction has its own bound, and comparing the two quantifies what is lost by combining the coordinates instead of betting on them jointly. For $\lambda\in [0,1]$, $i\in[p]$, let
\begin{equation*}
	\ell_i(\lambda):=\E_\Q\bigl[\log(1+\lambda X_i)\bigr]\,,\qquad \ell^*_i:=\max_{0\le\lambda\le 1}\ell_i(\lambda)\,,\qquad \ell^*_{\max}:=\max_{i\in [p]}\ell^*_i\,,
\end{equation*}
for the exact growth rate of coordinate $i$ alone, its optimum and the best of these optima. 

\begin{corollary}[Lower bound for avg under one violated component]

	\label{thm:lowerAvg}
	Consider $(\Eavg_t)_{t\in\N}$ at \eqref{eq:Eavg} with $E^{(i)}_t=\prod_{s\le t}(1+\lambda_{i,s}X_{i,s})$ and predictable $(\lambda_{i,t})_{t\in \N}\subseteq[0,1]$. Suppose the strategy bets on a single coordinate $j^*$, that is $\lambda_{i,s}\equiv0$ for every $i\ne j^*$. Then,
	\[
	\E_\Q[\tauavg_\alpha]\ \ge\ \frac{b_\alpha}{\ell^*_{j^*}},\qquad \textrm{for } b_\alpha=\log\Bigl(\frac{p}{\alpha}-p+1\Bigr).
	\]
\end{corollary}

Corollary~\ref{thm:lowerAvg} is relevant, in particular, for the special case of interest in which exactly one hypothesis $\calH_i$ is violated and all individual bets $\lambda_{i,s}$ are learned optimally, so that after observing sufficiently many data points, no bets are placed anymore on hypotheses that are true.

The threshold $b_\alpha$ is the cost of averaging. For small $\alpha$ it equals $\log(1/\alpha)+\log p+O(\alpha)$, so relative to the joint bet of Lemma~\ref{thm:lowerMV} the averaging construction must collect an extra $\log p$ of evidence before it can reject, regardless of the correlation structure. For example, with $p=9$ and $\alpha=0.05$ this gives $b_\alpha=\log172=5.15$ against $\log(1/\alpha)=3.00$, so the average has to collect about seventy percent more evidence, and this extra cost grows with the number of coordinates. Combining the two results, we see that, when only one coordinate is informative,
\begin{equation}\label{eq:decomposition}
	\frac{\E_\Q[\tau^{\avg}_\alpha]}{\E_\Q[\tau^{\mathrm{MV}}_\alpha]}\ \approx\ \underbrace{\frac{b_\alpha}{\log(1/\alpha)}}_{\text{dilution}}\times\underbrace{\frac{\ell^*_\Q}{\ell^*_{j^*}}}_{\text{covariance}} .
\end{equation}
This separates the two ways in which the joint bet can gain: it avoids the dilution (averaging) costs and it improves the growth rate by leveraging covariance structures. Note that~\eqref{eq:decomposition} is approximate since both previous results only give lower bounds on the rejection times. It is justified by the fact that both bounds are close to being attained by the growth-optimal strategies as shown in Section \ref{sec:regret}.

When several coordinates are informative, the reduction to a scalar first-passage problem is no longer exact, since $\Eavg_t$ may cross the threshold as a result of several e-processes growing simultaneously. At the level of growth rates, however, the growth rate of the averaged process is still upper bounded by the largest individual growth rate.

\begin{proposition}[Growth rates of MV betting and the Avg approach]\label{prop:avggrowth}
	Let $(E_t)_{t\in\N}$ at \eqref{eq:Ejoint} for predictable $(\blam_t)_{t\in \N}\subseteq\Lam$, and $(\Eavg_t)_{t\in\N}$ at~\eqref{eq:Eavg} with predictable $(\lambda_{i,t})_{t\in \N}\subseteq[0,1]$ for every $i$. Then, $\Q$-almost surely
	\[
	\limsup_{t\to\infty}\frac1t\log\Eavg_t\ \le\ \ell^*_{\max}\quad\textrm{and}\quad\limsup_{t\to\infty}\frac1t\log E_t\ \le\ \ell^*_{\Q}
	\]

	Moreover $\ell^*_{\max}\le\ell^*_\Q$, with equality if and only if the supremum of $\ell_\Q$ over $\Lam$ is attained at some vector supported on a single coordinate.
\end{proposition}

This is the asymptotic form of the comparison: the averaging construction grows at the best single-coordinate rate, the joint bet at the covariance-aware rate, and the two agree only when the growth-optimal joint bet concentrates on one coordinate. 

\subsection{Portfolio regret and attainment of the lower bounds}\label{sec:regret}

Whether the lower bounds on the stopping times from the previous section are attained depends on the betting strategy. The theoretically optimal bet $\lamstar$ is unavailable in practice.
Having derived the optimal solution of the surrogate $\bar\ell_\Q$ in Section~\ref{sec:quadratic}, a natural approach is to use predictable plug-ins $\hat\bmu_t$ and $\hat M_t$ for choosing our betting strategy.

Two questions arise: How much does it cost to learn the optimal bet from the data, and what is the consequence of learning the maximiser of the surrogate $\ellbar_\Q$ rather than that of the exact target $\ell_\Q$? We next summarise the answers to these questions based on recently established connections between regret and asymptotic log-optimality by \citet{WaudbySmithSandovalJordan2025} and refer to Appendix~\ref{app:regret} for more details.

For a predictable strategy $(\blam_t)_{t\ge1}\subseteq \Lam$ for $(E_t)_{t\geq1}$ at~\eqref{eq:Ejoint}, the relevant quantity is its \emph{regret}
\[
r_t=\sup_{\blam\in\Lam}\sum_{s\le t}\log(1+\blam^\T\bX_s)-\log E_t\,, \quad t\geq 1 \,,
\]
that is, the gap in log-wealth to the best constant bet in hindsight.
Since, by the law of large numbers, the best hindsight log-wealth grows like $t\ell^*_\Q$, a strategy with \emph{sublinear} regret, $r_t/t\to0$, has asymptotically optimal growth rate, $t^{-1}\log E_t\to\ell^*_\Q$, and therefore rejects at time $\tau_\alpha\sim\log(1/\alpha)/\ell_\Q^*$ as $\alpha\downarrow0$: the lower bound of Lemma~\ref{thm:lowerMV}. 
A famous strategy with sublinear regret is Cover's universal portfolio, with regret of order $\log(t)$ for every data sequence \citep{Cover1991,BlumKalai1999}; see Appendix~\ref{app:up}.
Another example is the plug-in that maximises the empirical exact rate $\sum_{s<t}\log(1+\blam^\T\bX_s)$ over $\Lam$. Learning the bet is therefore free in the $\alpha\downarrow0$ limit. At fixed $\alpha$ the regret enters additively next to $\log(1/\alpha)$ in the rejection time; 
see Remark~\ref{rem:learninglimited} below.

However, the two strategies above require either a $p$-dimensional integral or a concave optimisation at every round. We thus implement the plug-in strategy that maximises the quadratic surrogate, $\blam_t=\argmax_{\Lam}\{\blam^\T\hmu_{t-1}-\tfrac12\blam^\T\hM_{t-1}\blam\}$, which amounts to a small quadratic programme with the explicit structure of Lemma~\ref{prop:kkt}. The price is easy to state: the surrogate plug-in tracks $\barlam$, the maximiser of $\ellbar_\Q$, and its wealth grows at the rate $\ell_\Q(\barlam)$ rather than $\ell_\Q^*$,
\begin{equation*}
	\frac1t\log E_t\to\ell_\Q(\barlam)\le\ell_\Q^*,\qquad \frac{r_t}{t}\to\ell^*_\Q-\ell_\Q(\barlam)\geq 0\,,\qquad \textrm{$\Q$-almost surely.}
\end{equation*}
It has sublinear regret if and only if $\blam^*=\barlam$, and otherwise its regret grows linearly and the rejection time converges to $\log(1/\alpha)/\ell_\Q(\barlam)$, for $\alpha\downarrow0$. 
How much it costs is governed by the quality of the second order expansion: 
For any $\blam\in\Lam$ with $\blam^\top\boldone\leq\omega$, for some cap $\omega\in(0,1)$ that prevents betting all the capital at once and hence rules out a vanishing increment $1+\blam^\top\bX_t=0$,
we have
\[
|\ell_\Q(\blam)-\bar\ell_\Q(\blam)|\ \le\ \frac{\E_\Q|\blam^\T\bX|^3}{3(1-\omega)^3}
\ \le\ \frac{\omega}{3(1-\omega)^3}\,\blam^\T M\blam\,.
\]

Since $\barlam^\T M\barlam\le 2\ellbar_\Q(\barlam)$, the bound with $\omega=\sum_i\bar\lambda_i$ shows that the relative error of the surrogate at its maximiser is of the order of the total stake $\sum_i\bar\lambda_i$. The approximation is thus accurate whenever the growth-optimal bet wagers only a small fraction of the wealth in each round, that is, whenever the signal is weak relative to the noise.
This is precisely the regime in which testing is hard and rejection times are long, and hence the regime of primary interest. In the opposite regime of large stakes the approximation is loose, but there the null is rejected within a few rounds by either bet, and a constant factor in the rate matters little. In the simulations of Section~\ref{sec:sim} the two rates differ by about one percent.

\begin{remark}[Effect of the regret at fixed $\alpha$]\label{rem:learninglimited}
	For any predictable strategy,
	\[
	\log E_t=\sup_{\blam\in\Lam}\sum_{s\le t}\log(1+\blam^\T\bX_s)-r_t=t\,\ell_\Q^*+O_p(\sqrt t)-r_t ,
	\]
	where the middle term is the log-wealth of the best bet in hindsight, which by the law of large numbers grows like $t\ell_\Q^*$ up to fluctuations of order $\sqrt t$, and $r_t$ is the regret. The test stops at the first $t$ with $\log E_t\ge\log(1/\alpha)$. Ignoring the fluctuations, the oracle bet $\lamstar$ stops at $\tau^*\approx\log(1/\alpha)/\ell_\Q^*$, while a learning strategy stops at
	\begin{equation*}
		\tau_\alpha\ \approx\ \frac{\log(1/\alpha)+r_{\tau_\alpha}}{\ell_\Q^*}\,.
	\end{equation*}
	At fixed $\alpha$, the regret thus adds directly to the $\log(1/\alpha)$ units of evidence that the test must collect before it may stop.
\end{remark}

\section{Gaussian vectors}\label{sec:gauss}
In this section, we study multivariate betting under the assumption that $(\bX_t)_{t\geq 1}$ are i.i.d.\ multivariate Gaussian with covariance $\Sigma\succ 0$; see Section~\ref{sec:toy}. 
Under this assumption, 
\begin{equation}\label{eq:expfactor}
	E_t=\prod_{s=1}^t\exp\bigl(\blam_s^\T\bX_s-\frac12\blam_s^\T\Sigma\blam_s\bigr)
\end{equation}
is an e-process for $\calH$ at~\eqref{eq:H} for any predictable sequence $(\blam_t)_{t\in\N}\subseteq\R^p_{\geq0}$. 

Under any $\Q\notin\calH$, the expected growth rate~\eqref{eq:def_GRO} is now exactly the quadratic functional of Section~\ref{sec:quadratic} with $Q=\Sigma$ and $K=\R^p_{\ge0}$:
\begin{equation*}
	\ell_{\Q}(\blam):=\E_\Q\Bigl[\log\exp\bigl(\blam^\T\bX-\tfrac12\blam^\T\Sigma\blam\bigr)\Bigr] = \blam^\T\bmu-\tfrac12\blam^\T\Sigma\blam\,,\qquad \blam\in\R^p_{\geq 0}\,.
\end{equation*}
Again, we denote by $\blam^*$ the unique maximiser of $ \ell_{\Q}$ and by $ \ell_{\Q}^*$ its maximal value.

There are two main distinctions from the bounded case of the previous section.
First, every factor in~\eqref{eq:expfactor} is positive, so no bet can lead to ruin and the stake constraint $\blam^\top\boldsymbol{1}\leq 1$ is no longer needed for validity; overly large bets are instead penalised through the quadratic form $\blam^\T\Sigma\blam$ in the growth rate, so the optimal bet over $\R^p_{\ge0}$ is finite.
We refer the reader to \cite{howard2020time} for a general study on self-normalised exponential processes. Secondly, validity does now depend on the true covariance: Whereas, for the bounded case, any strategy $\blam_t\in\Lam$ led to a valid e-process, the process~\eqref{eq:expfactor} now depends on $\Sigma$, which is typically unknown. We discuss the case of known $\Sigma$ only briefly in Lemma~\ref{thm:lowerG}, before turning to our main goal of sequential inference on $\calH$ under the Gaussian assumption when the correlation structure between the components is unknown. To this end, we again propose a multivariate betting strategy based on a quadratic objective with empirical plug-in estimates, now combined with an epoch-Wishart pivot construction. The resulting process is not an e-process, but it retains the desired null non-exceedance guarantee at the slightly inflated level $\alpha+\delta$.

If $\Sigma$ is known, we have access to the exponential supermartingale $(E_t)_{t\in\N}$ in~\eqref{eq:expfactor}, and the problem reduces to choosing a good betting strategy $(\blam_t)_{t\in\N}\subseteq \R^p_{\geq 0}$. The maximal growth rate $ \ell^*$ again enters directly as a lower bound on the expected stopping time. 
\begin{lemma}\label{thm:lowerG}
	For $(E_t)_{t\in\N}$ at~\eqref{eq:expfactor} with predictable $(\blam_t)_{t\in\N}\subseteq \R^p_{\geq 0}$, we have
	\[
	\E_\Q[\tau_\alpha]\ \ge\ \frac{\log(1/\alpha)}{\ell^*_{\Q}}\,.
	\]
\end{lemma}

The proof is the num\'eraire argument of Lemma~\ref{thm:lowerMV}, shorter here because the num\'eraire inequality reduces to the KKT conditions of the quadratic programme (Lemma~\ref{prop:kkt}). 

\begin{remark}[Reverse information projection and the one-sided LR statistic]\label{rem:ripr}
	Under Gaussianity,  $\calH=\calH_\Sigma=\{\mathcal{N}_p(\bm{\theta},\Sigma):\bm{\theta}\le\bzero\}$, and we have, by duality,
	\begin{equation}\label{eq:ripr}
		\ell^*_{\Q}=\max_{\blam\ge\bzero}\Bigl\{\blam^\T\bmu-\tfrac12\blam^\T\Sigma\blam\Bigr\}=\min_{\bm{\theta}\le\bzero}\tfrac12(\bmu-\bm{\theta})^\T\Sigma^{-1}(\bmu-\bm{\theta})=\min_{P\in\calH_\Sigma}\mathrm{KL}(\Q\,\|\,P)\,,
	\end{equation}
	for the minimiser $\bm{\theta}^*$ and the maximiser $\blam^*$ linked by $\blam^*=\Sigma^{-1}(\bmu-\bm{\theta}^*)$ with $\blam^{*\T}\bm{\theta}^*=0$. Thus,
	\begin{equation}\label{eq:riprlr}
		\exp\bigl(\blam^{*\T}\bx-\tfrac12\blam^{*\T}\Sigma\blam^*\bigr)=\frac{\varphi_{\bmu,\Sigma}(\bx)}{\varphi_{\bm{\theta}^*,\Sigma}(\bx)}\,,\qquad \bx\in\R^p\,.
	\end{equation}
	for $\varphi$ the multivariate normal density. That is, the oracle factor is equivalently a likelihood ratio of $\Q$ and its reverse information projection  onto $\calH_\Sigma$ \citep{GruenwaldHeideKoolen2024}. Replacing $\bmu$ by the sample mean $\bar\bX_n$ in \eqref{eq:ripr} gives
	\begin{equation}\label{eq:LR-statistic}
		n\max_{\blam\ge\bzero}\Bigl\{\blam^\T\bar\bX_n-\tfrac12\blam^\T\Sigma\blam\Bigr\}=\frac{n}{2}\min_{\bm{\theta}\le\bzero}(\bar\bX_n-\bm{\theta})^\T\Sigma^{-1}(\bar\bX_n-\bm{\theta})\,,
	\end{equation}
	the log LR statistic for testing $\calH_\Sigma$ against an unrestricted alternative. Ideally, we would like to maximise~\eqref{eq:LR-statistic} in every round. The following construction is guided by this motivation while retaining anytime validity.
\end{remark}

When $\Sigma$ is unknown, a natural idea is to estimate it predictably and to substitute the estimate for $\Sigma$ in the increments of \eqref{eq:expfactor}. With $\blam_t$ and $\hSig_t$ both predictable,
\begin{equation*}
	\E\bigl[\exp(\blam_t^\T\bX_t-\tfrac12\blam_t^\T\hSig_t\blam_t)\,\big|\,\calF_{t-1}\bigr]
	=\exp\bigl(\blam_t^\T\bmu\bigr)\,\exp\bigl(\tfrac12\blam_t^\T(\Sigma-\hSig_t)\blam_t\bigr).
\end{equation*}
At the boundary of the null $\bmu=\bzero$, the increment is thus a conditional e-value if and only if $\blam_t^\T\hSig_t\blam_t\ge\blam_t^\T\Sigma\blam_t$ almost surely, a guarantee that is generally not feasible in practice. For example, for the sample covariance $S_{t-1}$ of $\bX_1,\dots,\bX_{t-1}$ and any fixed $\blam$, the ratio $\blam^\T S_{t-1}\blam/\blam^\T\Sigma\blam$ has the law of $\chi^2_{t-2}/(t-2)$ and falls below one with positive probability at every $t\ge3$.

Our remedy is to inflate the sample covariance to ensure that it dominates $\Sigma$ with high probability: Under the Gaussian assumption, we have
\begin{equation}\label{eq:Wishart_pivot}
	\Sigma^{-1/2}S_{t-1}\Sigma^{-1/2}\eqd W_p(I,t-2)/(t-2)\,,
\end{equation}
with $W_p(A,k)$ denoting the $p$-dimensional Wishart distribution with scale matrix $A\in\R^{p\times p}$ and $k$ degrees of freedom. Hence, $\lammin(\Sigma^{-1/2}S_{t-1}\Sigma^{-1/2})$ is a pivot, its $\epsilon$-quantile $q_\epsilon(t-2,p)$ is computable from the identity Wishart distribution without any knowledge of $\Sigma$, and on the event $\{q_\epsilon\leq \lammin(\Sigma^{-1/2}S_{t-1}\Sigma^{-1/2}) \}$, we have $\Sigma \preceq S_{t-1}/q_\epsilon$. 

In order to obtain a time-uniform domination guarantee with high probability, we propose to refit the penalty on a geometric grid of \emph{epochs} and freeze it in between: For some global error budget $\delta\in(0,1)$, fix $t_1\ge p+2$,
let $t_k=2^{k-1}t_1$ for $k\ge1$, and fix nonnegative budgets $(\epsilon_k)_{k\ge1}$ with $\sum_{k\ge1}\epsilon_k\le\delta$, for instance $\epsilon_k=\delta2^{-k}$. Let
\begin{equation}\label{eq:epoch}
	\hSig_t=\frac{S_{t_k-1}}{q_{\epsilon_k}(t_k-2,p)}\qquad\text{for }t\in[t_k,t_{k+1}),\ k\ge1 .
\end{equation}

The next theorem shows that the resulting plug-in process retains the desired null non-exceedance guarantee at the slightly inflated nominal level $\alpha+\delta$.

\begin{theorem}\label{thm:epoch}
	Let $\Prob$ be such that $(\bX_t)_{t\in\N}$ is i.i.d.\ $\mathcal{N}(\bmu,\Sigma)$ with $\bmu\le\bzero$ and $\Sigma\succ0$. For $\delta\in(0,1)$, let $\hSig_t$ be given by \eqref{eq:epoch} with $t_1\ge p+2$ and $\sum_{k\ge1}\epsilon_k\le\delta$, and let $\blam_t\ge\bzero$ be predictable with $\blam_t=\bzero$ for $t<t_1$. Then,
	\begin{equation*}
		E_t=\prod_{s\le t}\exp(\blam_s^\T\bX_s-\tfrac12\blam_s^\T\hSig_s\blam_s)\,,\qquad t\in\N\,,
	\end{equation*}
	satisfies $\Prob\bigl(\exists t\ge1: E_t\ge1/\alpha\bigr)\le \alpha+\delta$, for any $\alpha\in(0,1).$
\end{theorem}
The proof upper bounds $(E_t)_{t\in\N}$ with the oracle process with the true penalty on the good event that domination holds at every refit. Importantly, only the penalty is frozen over the epochs and the bets $\blam_t$ may be refit at every $t$, because the domination certified at the refit time covers every direction the bet might take.

\begin{remark}[Why epochs]\label{rem:whyepochs}
	Freezing exploits the fact that $\Sigma$ does not change over time. Domination can therefore fail only at the refit times, and the union bound runs over epochs rather than rounds, of which there are of order $\log_2 t$ up to time $t$ rather than $t$. Geometric grids of this kind are the standard device for time-uniform guarantees; see, e.g., the stitching approach of \citet{howard2020time}. Re-estimating the penalty at every round would instead require a budget summable over all rounds, hence quantile levels decreasing polynomially in $t$; quantiles this deep in the tail cannot be simulated and have to be bounded in closed form, for instance by the Davidson--Szarek inequality $q_\epsilon(\nu,p)\ge\bigl(1-\sqrt{p/\nu}-\sqrt{2\log(1/\epsilon)/\nu}\bigr)^2_+$ \citep{DavidsonSzarek2001}, which is loose precisely in the small-sample regime where the correction matters most.

\end{remark}

\begin{remark}[The cost of the correction]\label{rem:inflation} By replacing $\Sigma$ in $\ell_\Q$ with $\Sigma/q$ for $q>0$, the maximiser becomes $q\blam^\star$ and the growth rate $q \ell_\Q^*$, that is, inflating the penalty by $1/q$ multiplies the growth rate by $q$. The factors $1/q_{\epsilon_k}$ are large in the first epochs 
	and they decay towards one along the grid $(t_k)_{k\geq 1}$; see Appendix~\ref{app:additional_simulations}. The budget $\delta$ enters only through $\log(1/\epsilon_k)$ and its choice is nearly free.
\end{remark}

In the next section, we will compare the process $(E_t)_{t\in\N}$ from Theorem~\ref{thm:epoch}, based on the multivariate plug-in betting strategy that optimises the empirical growth rate, at each $t\in\N$, with the averaging approach based on the $p$ individual exponential processes $E_t^{(i)}=\prod_{s\leq t} \exp(\lambda_{i,s}X_{i,s}-\tfrac{1}{2}\lambda_{i,s}^2\hat{\sigma}_{i,s}^2)$, $t\in\N$. For details of the epoch-based averaging approach under the Gaussian assumption, we refer to Appendix~\ref{App:univariate_Gaussian}. Finally, note that the growth-rate comparisons between the multivariate and averaging approaches established in the previous section (Corollary~\ref{thm:lowerAvg} and Proposition~\ref{prop:avggrowth}) directly carry over to the Gaussian setting.

\section{Simulations}\label{sec:sim}
In this section, we compare multivariate betting with the averaging construction and the mixture strategy through simulations.\footnote{Code, stored results and the scripts generating all tables and figures, including the case study, are available at \url{https://github.com/sebastianarnoldcwi/multivariate_betting}.} We report the results in terms of expected stopping times, which are directly connected to the growth rate as illustrated in the previous sections.

\subsection{Simulation settings}

We simulate i.i.d.\ vectors $\bX_1,\bX_2,\dots$ with mean $\bmu$ and correlation matrix $R$. In the bounded case, we let
\begin{equation}\label{eq:boundedDGP}
	\bX_t=\bmu+a\bigl(2\Phi(\bm{Z}_t)-\bm{1}\bigr),\qquad \bm{Z}_t\sim \mathcal{N}(\bzero,R_z),\qquad (R_z)_{ik}=2\sin(\pi R_{ik}/6),
\end{equation}
with $a=0.8$ and $\Phi$ applied coordinatewise. The coordinates of $\bX_t-\bmu$ are then uniform on $(-a,a)$, so that $\Var(X_{i,t})=a^2/3=0.213$, and their correlation matrix is exactly $R$, because two standard Gaussian variables with correlation $\rho$ satisfy $\Corr(\Phi(Z_i),\Phi(Z_k))=\frac6\pi\arcsin(\rho/2)$. For all configurations, $|\mu_i|\le1-a$, such that $\lVert \bX_{t}\rVert_{\infty}\le1$.

In the Gaussian case, we directly simulate $\bX_t\sim \mathcal{N}(\bmu,R)$, with unit variances. The noise standard deviation is $0.46$ in the bounded case and $1$ in the Gaussian case, and the Gaussian means are chosen 1.5 times larger so that the rejection times are of a comparable order. 

Throughout, $\alpha=0.05$, the horizon is $n=500$ rounds in the bounded case and $n=1000$ in the Gaussian case,
and each configuration is repeated $2000$ times, all strategies being run on the same simulated stream within a repetition. We consider two settings for the dimension $p$ and the correlation matrix $R$.
\paragraph{Simulation A ($\boldsymbol{p=3}$):} Here, $R$ is the equicorrelation matrix with a single parameter $\rho\in\{-0.4,0,0.8\}$, where negative correlation makes the coordinates complementary and strong positive correlation makes them redundant in the sense of Section~\ref{sec:correlation}. The configurations considered for $\bmu$ are listed in Tables~\ref{tab:bounded3} and~\ref{tab:gauss3}, respectively. To assess validity, we additionally run the null configuration $\bmu=\bzero$, the boundary case of $\calH$ with the largest type-I error, at $\rho=0$ and $\rho=0.8$, and report the larger of the two type-I errors in the last row of each table.

\paragraph{Simulation B ($\boldsymbol{p=9}$):} Here, $R$ is the correlation matrix
\[
R={\footnotesize\setlength{\arraycolsep}{3.5pt}\begin{pmatrix*}[r]
		1.00&0.66&0.55&-0.68&-0.64&-0.50&0.13&-0.08&0.02\\
		0.66&1.00&0.49&-0.57&-0.58&-0.41&0.18&-0.13&0.02\\
		0.55&0.49&1.00&-0.51&-0.49&-0.38&0.09&-0.05&0.02\\
		-0.68&-0.57&-0.51&1.00&0.59&0.58&0.07&-0.11&-0.01\\
		-0.64&-0.58&-0.49&0.59&1.00&0.43&-0.12&0.08&-0.02\\
		-0.50&-0.41&-0.38&0.58&0.43&1.00&0.11&-0.13&0.00\\
		0.13&0.18&0.09&0.07&-0.12&0.11&1.00&-0.32&0.02\\
		-0.08&-0.13&-0.05&-0.11&0.08&-0.13&-0.32&1.00&-0.02\\
		0.02&0.02&0.02&-0.01&-0.02&0.00&0.02&-0.02&1.00
\end{pmatrix*}}\,,
\]
whose exact construction is given in Appendix~\ref{app:additional_simulations}. Its block structure contains all three types of dependence at once. Coordinates $1$--$3$ are positively correlated and so are coordinates $4$--$6$, so within each block the coordinates are redundant. However, the two blocks are negatively correlated with each other, so across the blocks they are complementary. Coordinates $7$ and $8$ are negatively correlated with each other and only weakly with the first six. Finally, coordinate $9$ is independent of everything for practical purposes, $|R_{9k}|\le0.024$. Table~\ref{tab:means9} lists the mean vectors; validity is assessed on the null $\bmu=\bzero$.
Two pairs of alternatives are controlled experiments: The first pair carries the same two violations, placed either on coordinates $1$ and $4$, in opposite blocks with $R_{14}=-0.68$, or on coordinates $1$ and $2$, in the same block with $R_{12}=+0.66$; any difference between the two is due to the covariance only. The second pair places one violation either on coordinate $1$, which has strongly correlated partners, or on the isolated coordinate $9$, where the joint bet has nothing to pool. The remaining alternatives spread violations with graded size over different blocks.

\begin{table}[t]
	\centering
	\small
	\begin{tabular}{llc}
		\toprule
		configuration & $\bmu$ & violated\\
		\midrule
		null & $(0,0,0,0,0,0,0,0,0)$ & none\\
		\midrule
		two violations, complementary & $(0.15,0,0,0.15,0,0,0,0,0)$ & 1, 4\\
		two violations, redundant & $(0.15,0.15,0,0,0,0,0,0,0)$ & 1, 2\\
		six violations, complementary & $(0.12,0.12,0.12,0.12,0.12,0.12,0,0,0)$ & 1--6\\
		three violations, redundant & $(0.12,0.12,0.12,0,0,0,0,0,0)$ & 1--3\\
		nine graded violations, mixed & $(0.14,0.11,0.08,0.14,0.11,0.08,0.14,0.11,0.08)$ & 1--9\\
		four violations, mixed & $(0.13,0,0,0.13,0,0,0.13,0.13,0)$ & 1, 4, 7, 8\\
		single violation, correlated & $(0.15,0,0,0,0,0,0,0,0)$ & 1\\
		single violation, isolated & $(0,0,0,0,0,0,0,0,0.15)$ & 9\\
		\bottomrule
	\end{tabular}
	\caption{Configurations in dimension $p=9$ for the bounded regime. The alternative configurations for the Gaussian case result from multiplying each mean vector by a factor of roughly $1.5$, and we refer to Table~\ref{tab:means9g} in Appendix~\ref{app:additional_simulations} for the exact numbers.}
	\label{tab:means9}
\end{table}

\subsection{Strategies}

No bet is placed before round $p+4$ in the bounded case, to avoid badly conditioned moment matrices, and before round $t_1=16$ in the Gaussian case, where the epoch construction starts. Each strategy is accompanied by an oracle, Avg-or and MV-or, which applies the same rule with the true moments. Since the data are i.i.d.\ the oracle bets are constant in $t$, and they are placed from the first round. The oracle procedures allow us to separate the effect of the construction itself from the additional effect of estimation.

\paragraph{Bounded case: MV and Avg.}
\emph{MV} is the strategy based on the surrogate plug-in 
\[
\blam_t=\argmax_{\blam\in\Lam}\bigl(\blam^\T\hmu_{t-1}-\tfrac12\blam^\T\hM_{t-1}\blam\bigr),\qquad t\geq p+4\,,
\]
with $\hmu_{t-1}$ and $\hM_{t-1}$ the empirical first and second moments of $\bX_1,\dots,\bX_{t-1}$, a quadratic programme over the polytope $\Lam$, with resulting e-process~\eqref{eq:Ejoint}.

\emph{Avg} applies the one-dimensional case of the same rule to every coordinate, that is $$\lambda_{i,t}=0\vee\hat\mu_{i,t-1}/\hM_{ii,t-1}\wedge1,$$ which is the aGRAPA fraction of \citet{WaudbySmithRamdas2024}, see Remark~\ref{rem:aGRAPA}, and combines the $p$ e-processes $E^{(i)}_t=\prod_{s\le t}(1+\lambda_{i,s}X_{i,s})$ by the symmetric average $\Eavg_t$.

\paragraph{Gaussian case: MV and Avg.}\label{sec:simgauss} Here, \emph{MV} is the process $(E_t)_{t\in\N}$ from Theorem~\ref{thm:epoch} based on the joint bet
\[
\blam_t=\argmax_{\blam\ge\bzero}\bigl(\blam^\T\hmu_{t-1}-\tfrac12\blam^\T\hSig_t\blam\bigr)\,,\qquad t\geq t_1=16\,,
\]
with the epoch-corrected penalty $\hSig_t$ of \eqref{eq:epoch}. We take $t_1=16$, so the epochs start at $t_k=16,32,\dots,512$, six within the horizon, with equal budgets $\epsilon_k=\delta/6$ and $\delta=0.025$. \emph{Avg} bets $\lambda_{i,t}=(\hat\mu_{i,t-1}/\hat\sigma^2_{i,t})_+$ on each coordinate, with the chi-square-corrected variances of Corollary~\ref{cor:epoch_univariate} on the same epochs and with budgets $\epsilon_k=\delta/(6p)$, and combines the exponential e-processes by the symmetric average. By Theorem~\ref{thm:epoch} and Corollary~\ref{cor:epoch_univariate} each corrected strategy carries the guarantee $\alpha+\delta=0.075$. Table~\ref{tab:inflation} in Appendix~\ref{app:additional_simulations} reports the inflation factors $1/q_{\epsilon_k}$: they are large in the first epochs and decay towards one, and they are far larger for the joint bet than for the per-coordinate bets. 
The \emph{naive} strategies MV-nv and Avg-nv apply the same rules with the plain sample covariance without correction; they are run on the nulls only and the results show that they are not valid.

\paragraph{The mixture strategy UP.} In the bounded case, \emph{UP} is the mixture e-process $(\Emix_t)_{t\in\N}$ at~\eqref{eq:mixture} under the uniform prior on $\Lam$, computed as the uniform average over $N$ quasi-random points of $\Lam$, with $N=2^{12}$ for $p=3$ and $N=2^{14}$ for $p=9$. 
In the Gaussian case, \emph{UP-or} is the mixture~\eqref{eq:mixture} with the true $\Sigma$ under the prior with independent exponential coordinates with mean $1/p$, for which the mixture is explicit up to a Gaussian orthant probability.
\emph{UP} uses, like MV, the epochs and inflation factors of Theorem~\ref{thm:epoch}, with the bets scaled by the inflation factor of their epoch, and controls the time-uniform exceedance probability at level $\alpha+\delta$. Appendix~\ref{app:up} gives the exact constructions and the details of the computation.

\subsection{Results}

Tables~\ref{tab:bounded3}--\ref{tab:gauss9} report the type-I error on the nulls and the mean rejection time on the alternatives, the latter over the runs in which Avg, MV and their oracles reject by the horizon; UP is averaged over the runs of this set in which it rejects, and its rejection rate is given in brackets when it is below $0.99$. The rejection rate is one or very close to one in every other cell, the exceptions being noted in the captions.
Figures~\ref{fig:bounded3}--\ref{fig:gauss9} in Appendix~\ref{app:additional_simulations} show the full rejection-time distributions, on which the ordering of the strategies below holds at every quantile.

\begin{table}[t]
	\centering
	\begin{tabular}{lrrrrrr}
		\toprule
		$\bmu$ & $\rho$ & Avg & MV & UP & Avg-or & MV-or\\
		\midrule
		$(0.10,0.10,0.10)$ & $-0.4$ & 97.9 & 51.8 & 44.2 & 84.1 & 34.8\\
		$(0.10,0.10,0.10)$ & $0$ & 112.1 & 76.2 & 58.6 & 91.8 & 50.2\\
		$(0.10,0.10,0.10)$ & $0.8$ & 150.8 & 152.7 & 116.1 & 112.5 & 108.2\\
		$(0.12,0.12,0)$ & $0$ & 102.1 & 77.1 & 68.7 & 81.7 & 48.2\\
		$(0.15,0.10,0.05)$ & $-0.4$ & 78.2 & 47.3 & 42.0 & 65.5 & 32.0\\
		$(0.15,0,0)$ & $0$ & 101.1 & 96.4 & 93.1 & 79.4 & 59.8\\
		\midrule
		$(0,0,0)$ & $0/0.8$ & 0.025 & 0.043 & 0.044 & 0 & 0\\
		\bottomrule
	\end{tabular}
	\caption{Bounded vectors, $p=3$: mean rejection time by $t\le500$ for Avg, MV, UP and the oracles. The rejection rate is one in every cell except the row with $\rho=0.8$, where it lies between $0.979$ and $0.997$. The last row gives the type-I error on the null, the larger of the two values at $\rho=0$ and $\rho=0.8$.}
	\label{tab:bounded3}
\end{table}

\begin{table}[t]
	\centering
	\begin{tabular}{lcrrrrr}
		\toprule
		scenario & $|\calI|$ & Avg & MV & UP & Avg-or & MV-or\\
		\midrule
		two violations, complementary & 2 & 80.5 & 44.2 & 78.5 & 63.9 & 24.7 \\
		two violations, redundant & 4 & 101.4 & 69.4 & 86.0 & 79.5 & 38.5 \\
		six violations, complementary & 6 & 78.7 & 49.8 & 44.0 & 65.5 & 29.1 \\
		three violations, redundant & 5 & 133.5 & 91.9 & 84.2 & 105.2 & 48.9 \\
		nine graded violations, mixed & 5 & 67.3 & 47.5 & 34.1 & 56.6 & 26.5 \\
		four violations, mixed & 4 & 78.2 & 47.9 & 56.7 & 64.7 & 27.3 \\
		single violation, correlated & 3 & 129.2 & 80.4 & 130.6 & 101.8  & 42.9 \\
		single violation, isolated & 3 & 127.1 & 120.1 & 144.3 & 100.7 & 59.6 \\
		\midrule
		null & & 0.017 & 0.045 & 0.037 & 0 & 0\\
		\bottomrule
	\end{tabular}
	\caption{Bounded vectors, $p=9$: mean rejection time by $t\le500$ and type-I error. The number of coordinates that receive a strictly positive oracle bet is $|\calI|$; it equals three rather than one in the isolated single-violation row because $|R_{9k}|\le0.024$ is small but not zero. The rejection rate is at least $0.996$ in every cell.
	}

	\label{tab:bounded9}
\end{table}

\begin{table}[t]
	\centering
	\begin{tabular}{lrrrrrrr}
		\toprule
		$\bmu$ & $\rho$ & Avg & MV & UP & Avg-or & MV-or & UP-or\\
		\midrule
		$(0.15,0.15,0.15)$ & $-0.4$ & 352.5 & 82.5 & 120.4 & 165.0 & 20.1 & 34.8\\
		$(0.15,0.15,0.15)$ & $0$ & 381.1 & 256.7 & 293.9 & 183.0 & 92.0 & 127.4\\
		$(0.15,0.15,0.15)$ & $0.8$ & 442.1 & 469.4 & 578.4 [0.79] & 231.6 & 224.3 & 368.9 [0.94]\\
		$(0.18,0.18,0)$ & $0$ & 337.0 & 261.0 & 336.2 & 160.7 & 95.7 & 156.3\\
		$(0.24,0.15,0.08)$ & $-0.4$ & 256.9 & 77.1 & 113.1 & 118.1 & 18.4 & 32.1\\
		$(0.26,0,0)$ & $0$ & 254.5 & 248.0 & 361.4 & 124.4 & 93.5 & 176.2\\
		\midrule
		$(0,0,0)$ & $0/0.8$ & 0.004 & 0.004 & 0.001 & 0 & 0 & 0.036\\
		$(0,0,0)$, naive plug-in & $0/0.8$ & 0.033 & 0.062 & & & &\\
		\bottomrule
	\end{tabular}
	\caption{Gaussian vectors with unknown covariance, $p=3$: Mean rejection time by $t\le1000$ for the epoch-corrected Avg, MV, UP and the oracles. 
		The rejection rate is at least $0.992$ in every alternative cell except the row with $\rho=0.8$ ($0.963$ for Avg, $0.941$ for MV, above $0.99$ for Avg-or and MV-or, in brackets for UP and UP-or).
		The last two rows give the type-I errors on the null, the larger of the two values at $\rho=0$ and $\rho=0.8$.}
	\label{tab:gauss3}
\end{table}

\begin{table}[t]
	\centering
	\begin{tabular}{lcrrrrrr}
		\toprule
		scenario & $|\calI|$ & Avg & MV & UP & Avg-or & MV-or & UP-or\\
		\midrule
		two violations, complementary & 4 & 292.5 & 123.5 & 251.3 & 130.2 & 21.3 & 69.8\\
		two violations, redundant & 6 & 345.5 & 200.0 & 318.7 & 172.5 & 45.2 & 102.3\\
		six violations, complementary & 7 & 295.4 & 102.5 & 165.1 & 128.1 & 15.7 & 33.4\\
		three violations, redundant & 7 & 411.1 & 236.6 & 317.9 & 205.6 & 52.7 & 97.7\\
		nine graded violations, mixed & 9 & 242.8 & 85.0 & 135.4 & 100.0 & 11.8 & 23.2\\
		four violations, mixed & 5 & 276.8 & 112.1 & 197.0 & 121.2 & 18.4 & 46.6\\
		single violation, correlated & 5 & 359.1 & 221.6 & 403.7 & 185.7 & 48.9 & 145.8\\
		single violation, isolated & 3 & 353.4 & 420.1 & 589.1 [0.93] & 180.7 & 109.2 & 263.1\\
		\midrule
		null & & 0.002 & 0.001 & 0.007 & 0 & 0 & 0.035\\
		null: naive plug-in & & 0.042 & 0.181 & & & &\\
		\bottomrule
	\end{tabular}
	\caption{Gaussian vectors with unknown covariance, $p=9$: mean rejection time by $t\le1000$ and type-I error of the corrected strategies, the oracles and the naive plug-in strategies. The number of coordinates that receive a strictly positive oracle bet is $|\calI|$. In brackets, rejection rates of UP and UP-or below $0.99$. }
	\label{tab:gauss9}
\end{table}

\paragraph{Validity.} On every null configuration, the strategies are valid, as theory predicts: for bounded data, the type-I error of Avg lies between $0.017$ and $0.025$, that of MV between $0.043$ and $0.045$  and that of UP between $0.037$ and $0.044$, all below $\alpha=0.05$. In the Gaussian case, the corrected strategies have a type-I error of at most $0.004$, far below $\alpha$ and further still below the guaranteed level $0.075$, which indicates that the correction is conservative; the oracle mixture UP-or, an exact e-process at level $\alpha$, has a type-I error of at most $0.036$.
The naive joint plug-in without correction, however, is not valid: on the null its type-I error is $0.062$ at $p=3$ and $0.181$ at $p=9$, far above $\alpha$, so the results confirm that the naive plug-in construction is not an e-process.

\paragraph{Bounded vectors: MV vs Avg.} Tables~\ref{tab:bounded3} and~\ref{tab:bounded9} reproduce the picture of Sections~\ref{sec:growth} and~\ref{sec:bounded}. With three negatively correlated violations the joint bet rejects in about half the time of the average, $52$ against $98$ rounds, and $47$ against $78$, respectively; at independence the advantage is a factor $1.5$ arising from the avoided dilution cost; under strong positive correlation the coordinates are redundant, the constrained optimum of Lemma~\ref{prop:kkt} collapses towards a single direction, and the two constructions perform alike, $153$ against $151$, the oracles confirming that the two rates nearly coincide. With a single violation the two data-driven methods almost coincide, $96$ against $101$, while the oracles differ, $60$ against $79$, because the average must cross the higher threshold $b_\alpha$ even when it bets on the same coordinate.
Also in dimension nine, the joint bet is generally faster by factors of $1.4$ to $1.8$, and is never slower than Avg. The two violations of the same magnitude cost the joint bet $44.2$ rounds to reject when placed on negatively correlated coordinates and $69.4$ when placed on positively correlated ones, the oracles $24.7$ against $38.5$, whereas the average improves only from $101.4$ to $80.5$.
The single violation is detected after $80.4$ rounds on the correlated coordinate against $120.1$ on the isolated one, where the average needs about $128$ in both cases. The inactive sets make the mechanism visible: with two redundant violations the oracle bets on four coordinates, recruiting two zero-mean coordinates from the opposite block, and with nine graded violations it drops four violated coordinates as redundant. The stake constraint binds in seven of the eight alternatives; for two complementary violations the orthant optimum would place a total stake of $3.05$, so the bet is scaled back by a factor of three and its surrogate rate falls from $0.204$ to $0.121$.

\paragraph{Gaussian vectors: MV vs Avg.} Without a stake constraint the joint bet places its full growth-optimal position on the positive orthant, and its advantage over the average is larger than in the bounded case: in dimension nine it rejects earlier in seven of the eight alternatives, by factors $1.6$ to $2.9$ (Table~\ref{tab:gauss9}), and in dimension three negatively correlated violations are detected more than four times faster, $82$ against $352$ rounds (Table~\ref{tab:gauss3}). The gap between a corrected strategy and its oracle is now mostly the price of the correction, and the scaling identity of Remark~\ref{rem:inflation} quantifies it: a bet with penalty $\Sigma/q$ grows at the fraction $q$ of the oracle rate, so the corrected joint bet should reject about when $\sum_{s\ge t_1}q_{\epsilon_{k(s)}}\ell^*$ reaches $\log(1/\alpha)$. 
The Wishart-against-chi-square asymmetry of Table~\ref{tab:inflation} shows directly in the rejection times: the joint route is four to seven times slower than its oracle, the per-coordinate route about twice. The cost of the correction can reverse the ordering when there is nothing to pool. For the isolated single violation the joint oracle is faster, $109$ against $181$, purely by the dilution effect, but after the correction the average wins, $353$ against $420$; the same happens in dimension three under strong positive correlation. In summary, neither construction dominates the other in the Gaussian case.

\paragraph{The mixture strategy.} In dimension three the mixture is faster than the surrogate plug-in in every bounded configuration, by $3$ to $24$ percent. The warm-up of the plug-in accounts for only a few of these rounds, the remainder is the difference between following noisy moment estimates and averaging over the posterior. In dimension nine the comparison depends on the sparsity of the alternative: for dense alternatives UP stays faster, $34$ against $48$ rounds with nine graded violations, whereas for sparse ones it is slower, by the factor $1.8$ for two complementary violations and $1.6$ for the single correlated violation, where it is as slow as the average. 
In the Gaussian case the mixture is slower than the plug-in throughout: with known covariance it is $1.4$ to $1.9$ times slower than MV-or for $p=3$ and $1.9$ to $3.3$ times slower for $p=9$.
With the epoch correction the mixture is $1.1$ to $1.5$ times slower than MV for $p=3$ and $1.3$ to $2$ times slower for $p=9$. 
Computationally the mixture is affordable at these dimensions, a few hundred microseconds per round against about fifty for the quadratic programme (Table~\ref{tab:timing} in Appendix~\ref{app:additional_simulations}).

The Gaussian results depend strongly on the scale of the prior. A first round of the same simulations used the standard exponential prior, with a mean stake of one per coordinate and $p$ in total, while the total optimal stake lies between $0.17$ and $3.1$. Consequently, the mixture initially assigns substantial prior mass to bets several times larger than the optimum. Its rejection times were up to three times those of Tables~\ref{tab:gauss3} and~\ref{tab:gauss9}, and for the isolated single violation in dimension nine the rejection rate by the horizon was only $0.07$ for UP and $0.59$ for UP-or, against $0.93$ and $0.998$ now; only the negatively correlated configurations in dimension three, whose optimal stakes are close to one per coordinate, were unaffected. The uniform prior on $\Lam$ is spared this choice, because the budget fixes the scale, and replacing it by the Dirichlet$(\tfrac12)$ prior changes the bounded rejection times by at most $16$ percent.

\section{Case study: the Oregon Health Insurance Experiment}\label{sec:casestudy}

In 2008, the state of Oregon could extend Medicaid coverage to about ten thousand additional low-income adults and allocated the places by lottery among roughly ninety thousand people on a waiting list \citep{Finkelstein2012}. 
Since many selected individuals never completed the application or were found ineligible, only about $43\%$ of the selected respondents were actually covered at some point in the following year, compared with $13\%$ of the non-selected respondents. The lottery was followed by a mail survey twelve months later asking about (a) health care utilisation, (b) financial strain due to medical costs, and (c) health outcomes. Previous analyses \citep{Finkelstein2012,Baicker2013,Taubman2014} examined the effect of being selected in the lottery, that is, the effect of the \emph{offer} of coverage, and found clear effects on (a) and (b) and modest effects on (c). The public-use data \citep{OHIEdata} contain the lottery outcome and the survey answers of the study participants.

\subsection{The data}
We restrict to survey respondents who were the only member of their household on the waiting list ($16{,}702$ individuals, $46.5\%$ selected), ensuring that the selection probability is the same across the sample (randomisation was conducted at the household level), and consider $p=8$ endpoints, listed in Table~\ref{tab:ohie_endpoints}: any outpatient visit in the last six months; any out-of-pocket medical expense; having borrowed money or skipped bills to pay medical costs; the two-item depression score PHQ-2; the number of days out of the last thirty with poor mental health; self-rated health being fair or poor; a three-level happiness item; and any emergency-department visit. 
Every endpoint is oriented such that larger values indicate that the selected respondent does better (more visits, fewer expenses, better health), and every endpoint has a known range: the binary indicators take values in $\{0,1\}$, the PHQ-2 score in $\{0,\dots,6\}$, the day count in $\{0,\dots,30\}$, and the happiness item in $\{1,2,3\}$. The first endpoint is oriented such that more visits indicate a better outcome: Since both groups are equally sick in expectation by randomisation, differences in visit rates reflect access to care, consistent with the interpretation in the published analyses. 
In contrast, emergency department visits are oriented in the opposite direction, as fewer such visits are generally considered preferable.

For $Y_i^{B}$ and $Y_i^{A}$ denoting the outcome of endpoint $i$ for a selected and a non-selected respondent, respectively, hypothesis $\calH_i$ states that the mean of $Y_i^{B}$ does not exceed the mean of $Y_i^{A}$ (selection does not improve endpoint $i$), and $\calH=\bigcap_i\calH_i$ states that selection improves none of the eight. 
We order the respondents by return date, pair the $t$-th selected with the $t$-th non-selected respondent, and set $X_{i,t}=(Y^{B}_{i,t}-Y^{A}_{i,t})/c_i$, for $c_i$ the range of endpoint $i$, such that $\bX_t\in[-1,1]^p$. Restricting attention to respondents who answered all eight items gives $6{,}609$ pairs. 
Since we apply our sequential methodology retrospectively, after data collection, we additionally examine the variability of the results over random pairings in Appendix~\ref{app:casestudy}, finding qualitatively similar results.

\subsection{Methods}
MV and Avg are the plug-in strategies of Section~\ref{sec:sim}, the surrogate plug-in for the joint bet and the aGRAPA fraction for every coordinate, with no bet before round $p+4=12$. UP is the mixture of Section~\ref{sec:sim}, the uniform average of the e-processes of $N=2^{14}$ constant bets. 
To prevent a strategy from betting its entire available wealth in a single round, we introduce a cap $\omega<1$, as in Appendix~\ref{app:regret}. Specifically, we restrict all three strategies to $\Lam_\omega=\omega\Lam$, ensuring that every factor $1+\blam_t^\T\bX_t$ is at least $1-\omega$: the joint bet maximises the surrogate over $\Lam_\omega$, the aGRAPA fractions are capped at $\omega$, and the mixture's prior is uniform on $\Lam_\omega$.
We take $\omega=0.7$ in the main text and report $\omega\in\{0.5,0.6,0.8,0.9\}$ in Appendix~\ref{app:casestudy}; the choice matters for how the two multivariate strategies compare with each other, not for how either compares with the average. We take $\alpha=0.05$ as in Section~\ref{sec:sim}.

\begin{figure}[t]
	\centering
	\includegraphics[width=0.85\textwidth]{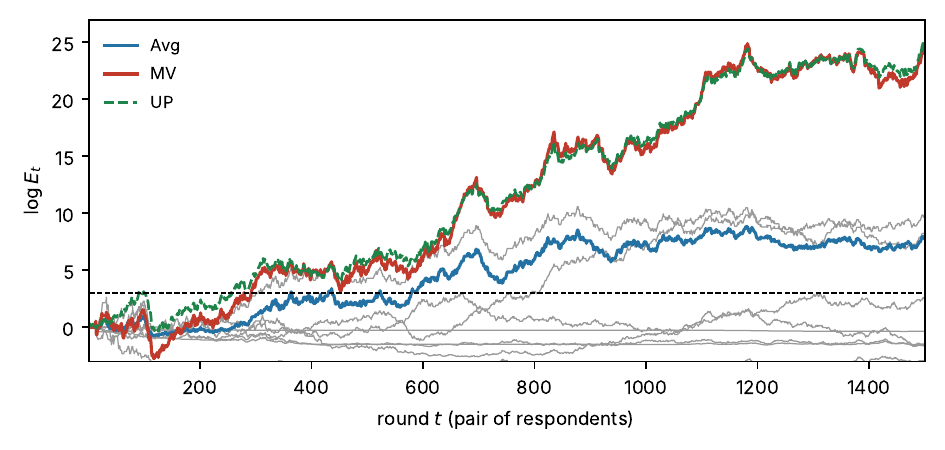}
	\caption{Log e-processes for MV (red), Avg (blue), the mixture UP (green), and the eight single endpoints (grey). The dashed horizontal line is at $\log(1/\alpha)$ for $\alpha=0.05$.}\label{fig:ohie}
\end{figure}

\subsection{Results}
Figure~\ref{fig:ohie} shows the log e-processes over the first $1{,}500$ pairs. Ultimately, both multivariate strategies perform similarly and clearly outperform Avg, achieving final log-wealths of $148$ for MV and $143$ for UP, compared with only $38$ for Avg.

Table~\ref{tab:ohie_bets} reports the bets the strategies hold after the last pair. The first column is the stake of MV, the surrogate maximiser over $\Lam_\omega$ at the final moment estimates. The second, MV-exact, is the maximiser over $\Lam_\omega$ of the empirical log-growth instead of the quadratic surrogate. The third is the bet the mixture effectively plays by~\eqref{eq:mixture_telescope} after having seen all the data. MV and MV-exact are indistinguishable: coordinate by coordinate the two differ by at most $0.005$, both exhaust the budget, both select the same active set, and both attain an empirical growth rate of $0.0245$ per pair. Thus, the quadratic expansion is accurate and nothing is lost by solving a quadratic programme in place of the actual concave problem since the signals are small (Lemma~\ref{lem:surrogategap}). The bet of the mixture has the same shape, with the four largest stakes on the same four coordinates, but is a smoothed version of the other two: its total stake is $0.63$ instead of $0.7$, and it retains small positive stakes on the three coordinates that MV and MV-exact set to zero. The cost is a growth rate of $0.0233$ against $0.0245$. The last row of the table is the growth rate that each final bet, held constant from the first pair on, would have achieved over the whole sequence. 
The best constant bet in hindsight (MV-exact) would have accumulated a log-wealth of $162$, compared with the realised $148$ and $143$ for MV and UP, respectively. The resulting regrets of $14$ and $19$ reflect the price of learning the optimal bet and are well below the theoretical regret bound of $p\log(T+1)\approx 70$ for the continuous mixture strategy.

The allocation itself is explained by the estimated effects and correlations of Tables~\ref{tab:ohie_endpoints} and~\ref{tab:ohie_corr}, in light of the theoretical results of Section~\ref{sec:growth}. The pair (visit, expense) receives almost two thirds of the budget because both endpoints carry the strongest signals ($d=0.15$) and are negatively correlated ($\rho=-0.42$). The negative correlation is intuitive: more visits generate more medical bills, so increased utilisation and reduced expenses are negatively associated when both endpoints are oriented in favour of the treatment. On this pair alone the exact growth rate is $0.0186$, $2.9$ times the better of the two single-coordinate rates ($0.0045$ for visits, $0.0065$ for expenses) and $1.7$ times their sum, the super-additive regime of Proposition~\ref{prop:additive} under negative correlation; compare also Remark~\ref{rem:plausible}. Borrowing and happiness, with $d=0.14$ each, share the remaining third, happiness taking the larger part because it is nearly uncorrelated with the staked coordinates whereas borrowing is redundant with expenses ($\rho=0.41$). The four health endpoints are redundant among themselves ($\rho\in[0.42,0.75]$) and, with the exception of happiness, carry relatively weak signals. So the joint bet leaves two of them without a stake and gives self-rated health only $0.03$, whereas all four cost the average its dilution term. The emergency-department endpoint has an essentially zero mean and is only mildly complementary to visits ($\rho=-0.16$), too little to earn a hedging stake. Altogether the joint bet grows at $3.8$ times the rate of the best single coordinate. In summary, the two effects predicted in Section~\ref{sec:growth} are both present: a super-additive gain from the complementary pair and a dilution cost for the average from the weak, redundant block.

\begin{table}[t]
	\centering\small\setlength{\tabcolsep}{7pt}
	\begin{tabular}{lccc}
		\toprule
		endpoint & MV & MV-exact & UP\\
		\midrule
		any outpatient visit            & $0.235$ & $0.234$ & $0.203$\\
		any out-of-pocket expense       & $0.204$ & $0.204$ & $0.174$\\
		borrowed money or skipped bills & $0.088$ & $0.085$ & $0.085$\\
		PHQ-2 depression score          & $0$     & $0$     & $0.011$\\
		poor mental-health days         & $0$     & $0$     & $0.008$\\
		self-rated health fair or poor  & $0.031$ & $0.030$ & $0.025$\\
		happiness                       & $0.142$ & $0.147$ & $0.106$\\
		any emergency-department visit  & $0$     & $0$     & $0.023$\\
		\midrule
		total stake $\sum_i\lambda_i$   & $0.700$ & $0.700$ & $0.634$\\
		empirical growth rate & $0.0245$ & $0.0245$ & $0.0233$\\
		\bottomrule
	\end{tabular}
	\caption{Final bets after $T=6{,}609$ pairs ($\omega=0.7$): MV, the surrogate maximiser at the final moment estimates; MV-exact, the maximiser of the empirical log-growth $\frac1T\sum_{t\le T}\log(1+\blam^\T\bX_t)$ over $\Lam_\omega$; and UP, the wealth-weighted average of the $N=2^{14}$ constant bets of the mixture. The last row is the empirical log-growth of each bet over the sequence.}\label{tab:ohie_bets}
\end{table}

\begin{table}[t]
	\centering\footnotesize\setlength{\tabcolsep}{3pt}
	\begin{tabular}{lcccccc}
		\toprule
		endpoint & orient. & range & not sel. & selected & diff. & $d$\\
		\midrule
		any outpatient visit (6 months) & $\uparrow$ & $\{0,1\}$ & $0.589$ & $0.660$ & $+0.071$ & $0.15$\\
		any out-of-pocket medical expense & $\downarrow$ & $\{0,1\}$ & $0.564$ & $0.488$ & $+0.076$ & $0.15$\\
		borrowed money or skipped bills & $\downarrow$ & $\{0,1\}$ & $0.385$ & $0.318$ & $+0.066$ & $0.14$\\
		PHQ-2 depression score & $\downarrow$ & $\{0,\dots,6\}$ & $2.246$ & $2.129$ & $+0.118$ & $0.06$\\
		poor mental-health days (of 30) & $\downarrow$ & $\{0,\dots,30\}$ & $12.19$ & $11.46$ & $+0.73$ & $0.06$\\
		self-rated health fair or poor & $\downarrow$ & $\{0,1\}$ & $0.472$ & $0.426$ & $+0.046$ & $0.09$\\
		happiness (1 very, 3 not too) & $\downarrow$ & $\{1,2,3\}$ & $2.335$ & $2.246$ & $+0.089$ & $0.14$\\
		any emergency-department visit & $\downarrow$ & $\{0,1\}$ & $0.274$ & $0.277$ & $-0.003$ & $-0.01$\\
		\bottomrule
	\end{tabular}
	\caption{The eight endpoints of the case study: 
		``orient.'' gives the direction in which the selected arm is said to do better; ``diff.'' is the oriented difference of the arm means and $d$ the difference divided by the pooled standard deviation.
	}\label{tab:ohie_endpoints}
\end{table}

\begin{table}[t]
	\centering\small\setlength{\tabcolsep}{5pt}
	\begin{tabular}{lrrrrrrrr}
		\toprule
		& visit & expense & borrow & PHQ-2 & bad days & fair/poor & unhappy & ED visit\\
		\midrule
		visit     & $1$ & $-0.42$ & $-0.23$ & $-0.06$ & $-0.07$ & $-0.04$ & $0.02$ & $-0.16$\\
		expense   & & $1$ & $0.41$ & $0.06$ & $0.07$ & $0.05$ & $0.04$ & $0.12$\\
		borrow    & & & $1$ & $0.16$ & $0.17$ & $0.14$ & $0.15$ & $0.15$\\
		PHQ-2     & & & & $1$ & $0.75$ & $0.46$ & $0.56$ & $0.18$\\
		bad days  & & & & & $1$ & $0.42$ & $0.53$ & $0.17$\\
		fair/poor & & & & & & $1$ & $0.48$ & $0.15$\\
		unhappy   & & & & & & & $1$ & $0.11$\\
		ED visit  & & & & & & & & $1$\\
		\bottomrule
	\end{tabular}
	\caption{Estimated correlation matrix of the paired differences $\bX_t$ over the $6{,}609$ pairs.}\label{tab:ohie_corr}
\end{table}

The rejection times tell a more nuanced story, because at $\alpha=0.05$ the threshold $\log(1/\alpha)$ is reached while the strategies are still learning. On the ordered pairing, Avg rejects at pair $363$, MV at $279$ and UP at $90$, where UP's early crossing appears fortunate, as the process drops well below the threshold immediately afterwards. For smaller values of $\alpha$, the rejection times for Avg, MV and UP are $628$, $307$ and $296$ ($\alpha=0.01$), $814$, $606$ and $520$ ($\alpha=10^{-3}$), and $1{,}731$, $674$ and $674$ ($\alpha=10^{-5}$). Over $100$ random pairings of the same respondents (Appendix~\ref{app:casestudy}) the median rejection rounds at $\alpha=0.05$ are $528$ for Avg, $224$ for MV and $167$ for UP; MV rejects before Avg in $94$ percent of the pairings and UP before MV in $65$ percent. 
Thus, while the two multivariate approaches achieve comparable final growth rates, the mixture consistently achieves earlier rejection at conventional significance levels, with the difference becoming more pronounced as the cap $\omega$ increases:
over the random pairings it rejects first in $61$ percent of the cases at $\omega=0.5$ and in $75$ percent at $\omega=0.9$.

The potentially slower learning of MV compared with UP is most probably due to noisy initial estimates of the means and covariance. In the ordered sequence, for example, MV allocates a stake of $0.34$ to self-rated health at round $50$, despite this endpoint carrying almost no signal. Moreover, a stretch of unfavourable pairs between rounds $100$ and $140$, during which all three processes lose wealth, leaves MV's moment estimates depressed for another hundred rounds. In contrast, UP seems to recover more quickly once the signal returns. Delaying the first bet of the plug-in does not remove this cost: 
with warm-up periods of $50$, $150$, and $200$ rounds, rejection occurs at rounds $300$, $266$, and $296$, respectively, compared with $279$ under the default $p+4=12$.

In summary, both multivariate strategies achieve comparable growth rates, but at this dimension and time horizon, the mixture approach learns more efficiently. In contrast, the MV plug-in provides an explicit interpretation of the optimal stake allocation, revealing which coordinates should be bet on and why the complementary pair receives most of the stake.

\section{Discussion}\label{sec:discussion}

Our analysis is restricted to nonnegative supermartingales whose increments are parametrised by a multivariate betting vector. A natural extension of the Gaussian setting would be to consider sub-exponential random vectors, for which sub-exponentiality of the entire vector is equivalent to sub-exponentiality of each coordinate, without any restrictions on their dependence structure. Within the settings considered here, our main contribution lies in understanding how multivariate betting can exploit this dependence structure to accumulate evidence more efficiently than treating each coordinate separately.

The comparison of multivariate betting with the average approach splits into a dilution term and a covariance term, the ratio of the joint rate to the best single-coordinate rate. 
One main difference between them is the number of parameters they have to learn: whereas the averaging construction estimates a mean and a variance per coordinate, $2p$ parameters, the joint bet estimates in addition the $p(p-1)/2$ covariances, $p(p+3)/2$ parameters in all. 
Although the plug-in strategies implemented here are not minimax, the Bayesian regret rate of $\frac d2\log t+O(1)$ for a $d$-dimensional parameter \citep{ClarkeB94,CoverOrdentlich1996} suggests that, for any $p\geq2$, multivariate betting may incur a larger learning cost than averaging.
Consequently, despite being asymptotically inferior in terms of growth rate, averaging could in principle outperform the joint bet at practically relevant sample sizes, as observed in a few Gaussian configurations. 
This optimality-complexity trade-off has a counterpart in finance where the mean-variance portfolio is often beaten by naive $1/p$ diversification unless the sample is long \citep{DeMiguelGarlappiUppal2009,TuZhou2011}, and suggests intermediate strategies, for instance interpolating between the joint bet and the averaging construction with a data-driven weight, or betting jointly only on a small set of coordinates selected online. A detailed analysis of such strategies is a promising direction for future work.

Although $\calH$ is stated for conditional means, it covers one-sided hypotheses about any functional that admits a strict identification function \citep{FisslerZiegel2016}; see, e.g., \citet{casgrain2024sequential} who exploit this observation to construct powerful sequential tests for elicitable and identifiable functionals. Conservativeness of quantile forecasts at several levels, comparative backtests \citep{NoldeZiegel2017}, as well as the e-backtests of \citet{WangWangZiegel2025} are all of this form.  
The methods of this paper apply to such hypotheses as soon as the transformed coordinates are bounded below.

The method of mixtures is the natural competitor of the suggested plug-in approach. It needs neither a surrogate nor moment estimates, and its regret is logarithmic for every data sequence. In a nutshell, the mixtures are competitive, but can be sensitive to the choice of the prior. While the mixture identifies the growth-optimal bet only implicitly through posterior concentration, the quadratic programme of Section~\ref{sec:growth} provides an explicit characterisation, revealing which coordinates are bet on and how correlations influence the optimal allocation of stakes across them.
We leave it to future work to study how to combine the two approaches, for instance by centring the mixture prior at the plug-in bet after a warm-up period or restricting it to the supported coordinates of the plug-in bet.

\section*{Acknowledgements}
We used ChatGPT Pro 5.6 Sol and Claude Fable 5.1 for language editing, improving the presentation and structure of the manuscript, and assisting with mathematical arguments. All mathematical results, derivations, and final formulations were checked and validated by the authors.
\bibliographystyle{plainnat}
\bibliography{refs}

\appendix
\newpage
\section{Regret and attainment of the lower bounds for bounded vectors}\label{app:regret}
All proofs of this appendix are collected in Appendix~\ref{app:proof_regret}.

Throughout this appendix, let $(\bX_t)_{t\ge1}$ be i.i.d.\ under $\Q\notin\calH$ with $\|\bX_t\|_\infty\le1$, $\ell$ and $\ell^*$ as in \eqref{eq:ell}, and $\ellbar(\blam)=\blam^\T\bmu-\tfrac12\blam^\T M\blam$ be the quadratic surrogate. A bet $\blam\in\Lam$ with total stake $\sum_i\lambda_i=1$ can lose the entire wealth in one round, $1+\blam^\T\bX=0$, and the log-increment is then unbounded below. For some $\omega\in(0,1)$, we therefore restrict the bets to the scaled polytope
\begin{equation*}
	\Lam_\omega=\{\blam\ge\bzero:\ \textstyle\sum_i\lambda_i\le\omega\}=\omega\Lam\,,
\end{equation*}
on which $1+\blam^\T\bX\ge1-\omega>0$ for every realisation. The restriction keeps a fraction $1-\omega$ of the wealth out of play in every round; Lemma~\ref{lem:kapparate} shows that this costs at most the factor $\omega$ in the growth rate, and nothing when the optimal total stake is at most $\omega$. Let
\[
\ell^*_\omega:=\max_{\blam\in\Lam_\omega}\ell(\blam)\,,\qquad \lamstar_\omega:=\argmax_{\Lam_\omega}\ell\,,\qquad \barlam_\omega:=\argmax_{\Lam_\omega}\ellbar \,,
\]
and let $E_t=\prod_{s\le t}(1+\blam_s^\T\bX_s)$ be the e-process of a predictable strategy $(\blam_t)\subseteq\Lam_\omega$ with rejection time $\tau_\alpha=\inf\{t:E_t\ge1/\alpha\}$. 
On $\Lam_\omega$ every log-increment lies in $[\log(1-\omega),\log(1+\omega)]$, and $\ell$ is Lipschitz on $\Lam_\omega$ by the mean value theorem, so the maximum $\ell^*_\omega$ is attained; the restriction can be dropped at the price of moment conditions on $\log(1+\lamstar{}^\T\bX)$, see \citet[Section~5]{WaudbySmithSandovalJordan2025}.

\begin{lemma}\label{lem:kapparate}
	It holds that $\omega\,\ell^*\le\ell^*_\omega\le\ell^*$, and $\ell^*_\omega=\ell^*$ whenever $\lamstar\in\Lam_\omega$.
\end{lemma}

In the Kelly regime of Section~\ref{sec:growth} the stake constraint is slack at the optimum, so $\lamstar\in\Lam_\omega$ for some $\omega<1$ and the restriction is void; in the stake-limited regime $\lamstar$ lies on the budget face and the restriction costs a factor between $\omega$ and one.

\begin{definition}[Regret]\label{def:regret}
	The \emph{regret} of the strategy $(\blam_t)\subseteq\Lam$ at time $t$ is
	\[
	r_t=\sup_{\blam\in\Lam_\omega}\sum_{s\le t}\log(1+\blam^\T\bX_s)-\log E_t .
	\]
	The strategy has \emph{sublinear regret under $\Q$} if $r_t/t\to0$ $\Q$-almost surely, and $\bar r_t$ is a \emph{deterministic regret bound} if $r_t\le\bar r_t$ for every data sequence.
\end{definition}

The link between regret, growth rate and rejection time rests on a uniform law of large numbers for the family $\{\log(1+\blam^\T\bx):\blam\in\Lam_\omega\}$, which is Lipschitz in $\blam$ because the factors are bounded away from zero, and on an elementary first-passage argument.

\begin{lemma}[Uniform law of large numbers]\label{lem:ulln2}
	$\sup_{\blam\in\Lam_\omega}\bigl|t^{-1}\sum_{s\le t}\log(1+\blam^\T\bX_s)-\ell(\blam)\bigr|\to0$ $\Q$-almost surely. In particular $\sup_{\Lam_\omega} t^{-1}\sum_{s\le t}\log(1+\blam^\T\bX_s)\to\ell^*_\omega$.
\end{lemma}
This is a standard uniform law of large numbers for a class of functions that is Lipschitz in its parameter over a compact set, see, e.g., \citet[Theorem~19.4 and Example~19.7]{vanderVaart1998}.

\begin{lemma}[From growth rate to rejection time]\label{lem:growth2tau}
	Let $(E_t)_{t\in\N}$ be an e-process with $\Q(E_t>0\, \forall t\geq 1)=1$ and $t^{-1}\log E_t\to\ell_0\in(0,\infty)$ $\Q$-almost surely. Then $\tau_\alpha/\log(1/\alpha)\to1/\ell_0$ $\Q$-almost surely as $\alpha\downarrow0$.
\end{lemma}

\begin{proposition}[Sublinear regret attains the lower bound]\label{prop:regret2tau}
	Every predictable strategy in $\Lam_\omega$ with sublinear regret under $\Q\notin\calH$ satisfies
	\[
	\frac1t\log E_t\longrightarrow\ell^*_\omega\quad\text{and}\quad\frac{\tau_\alpha}{\log(1/\alpha)}\longrightarrow\frac1{\ell^*_\omega}\le\frac{1}{\omega\,\ell^*}\ \text{ as }\alpha\downarrow0\,,\qquad\Q\text{-almost surely}.
	\]
	If moreover the strategy admits a deterministic regret bound $\bar r_t=o(t)$, then also 
	\begin{equation*}
		\frac{\E_\Q[\tau_\alpha]}{\log(1/\alpha)}\to\frac{1}{\ell^*_\omega}\,,\quad\text{ as }\alpha\downarrow0\,.
	\end{equation*} 
\end{proposition}

A strategy with sublinear regret, with the deterministic regret bound $p\log(t+1)$, is the mixture strategy of Appendix~\ref{app:up}. The plug-in strategies behave as follows.

\begin{proposition}[The plug-in strategies]\label{prop:plugin}
	For $t\geq 2$, let $\hmu_{t-1}$ and $\hM_{t-1}$ be the empirical mean and second-moment matrix of $\bX_1,\dots,\bX_{t-1}$, and let both strategies below start from an arbitrary bet in $\Lam_\omega$.
	\begin{enumerate}[label=(\roman*),leftmargin=*]
		\item The \emph{surrogate plug-in} $\blam_t=\argmax_{\blam\in\Lam_\omega}\{\blam^\T\hmu_{t-1}-\tfrac12\blam^\T\hM_{t-1}\blam\}$ satisfies $\blam_t\to\barlam_\omega$, $t^{-1}\log E_t\to\ell(\barlam_\omega)$ and $r_t/t\to\ell^*_\omega-\ell(\barlam_\omega)\ge0$, $\Q$-almost surely. It has sublinear regret if and only if $\barlam_\omega=\blam^*_{\omega}$.
		\item The \emph{exact plug-in}, which bets any maximiser of $\sum_{s<t}\log(1+\blam^\T\bX_s)$ over $\Lam_\omega$, has sublinear regret $\Q$-almost surely.
	\end{enumerate}
\end{proposition}

Finally, the loss of the surrogate plug-in is controlled by the third-order remainder of the logarithm.

\begin{lemma}[The surrogate gap]\label{lem:surrogategap}
	For every $\blam\in\Lam_\omega$,
	\[
	|\ell(\blam)-\ellbar(\blam)|\le\frac{\E_\Q|\blam^\T\bX|^3}{3(1-\omega)^3}\le\frac{\omega\,\blam^\T M\blam}{3(1-\omega)^3}\,.
	\]
\end{lemma}

\section{The mixture strategy}\label{app:up}

The method of mixtures replaces the estimation of a bet by an average over all constant bets. This appendix collects its construction, its validity and the way it is computed in the simulations of Section~\ref{sec:sim}, for bounded and for Gaussian vectors. The proofs are in Appendix~\ref{app:proof_up}.

\subsection{Bounded vectors}

\begin{proposition}[The mixture strategy]\label{prop:mixture}
	Let $\nu$ be a probability distribution on $\Lam$ with $\nu(\sum_{i=1}^p\lambda_i<1)>0$, and let
	\begin{equation*}
		\Emix_t=\int_\Lam\prod_{s\le t}(1+\blam^\T\bX_s)\,\nu(\dd\blam)\,,\qquad t\in\N\,.
	\end{equation*}
	Then $(\Emix_t)_{t\in\N}$ is the e-process \eqref{eq:Ejoint} of the predictable strategy
	\begin{equation*}
		\barlam^{\mix}_t=\frac{\int\blam\prod_{s<t}(1+\blam^\T\bX_s)\,\nu(\dd\blam)}{\int\prod_{s<t}(1+\blam^\T\bX_s)\,\nu(\dd\blam)}\in\Lam\,,
	\end{equation*}
	the mean of the posterior of $\nu$ given the wealth of each constant bet. If $\nu$ is the uniform distribution on $\Lam$, then $r_t\le p\log(t+1)$ for every data sequence and every $t\ge1$.
\end{proposition}

The mixture with the uniform prior is the strategy UP of Section~\ref{sec:sim}; by its regret bound and Proposition~\ref{prop:regret2tau} it attains the lower bound of Lemma~\ref{thm:lowerMV}. The integral has no closed form and the exact algorithm of \citet{Cover1991} is exponential in $t$, so UP is computed with $\nu$ replaced by the uniform distribution $\nu_N$ on a fixed set $\Lam_N=\{\blam_1,\dots,\blam_N\}\subseteq\Lam$,
\begin{equation}\label{eq:finitemix}
	\Emix_{N,t}=\frac1N\sum_{j=1}^N\prod_{s\le t}(1+\blam_j^\T\bX_s)\,,\qquad t\in\N\,,
\end{equation}
which by the proposition, applied to $\nu_N$, is again the e-process of a predictable strategy in $\Lam$: validity is exact for every $N$, and \eqref{eq:finitemix} converges to $\Emix_t$ as $N\to\infty$ when $\Lam_N$ is uniformly distributed in $\Lam$. Its wealth is at least $N^{-1}\max_j\prod_{s\le t}(1+\blam_j^\T\bX_s)$, so its regret exceeds that of the best point of $\Lam_N$ by at most $\log N$. In the simulations, $\Lam_N$ consists of scrambled Sobol points in $[0,1]^p$ mapped to $\Lam$ by their ordered spacings, with $N=2^{12}$ for $p=3$ and $N=2^{14}$ for $p=9$; in the configurations of Section~\ref{sec:sim}, the mean rejection time does not change beyond Monte Carlo error from $N=2^{10}$ on for $p=3$ and from $N=2^{12}$ on for $p=9$, and the mean log-wealth at the horizon agrees to two decimals from $N=2^{14}$ on. The cost of a round is one update of the $N$ wealths, $O(Np)$ operations; the mixture wealth is their average, and by the proposition no further computation of the posterior mean is needed. The number of points, on the other hand, has to grow with the horizon and the dimension: for large $t$ the integrand concentrates on a region of relative volume of order $t^{-p/2}$ around the best constant bet, so a fixed uniform point set needs $N\gtrsim t^{p/2}$ points to resolve it, exponentially many in $p$. At the rejection times of Section~\ref{sec:sim} the integrand is still flat over $\Lam$, which is why $N=2^{12}$ to $2^{14}$ suffices there.
The Dirichlet$(\tfrac12,\dots,\tfrac12)$ prior on $(1-\sum_i\lambda_i,\lambda_1,\dots,\lambda_p)$ of \citet{CoverOrdentlich1996}, which attains the minimax regret $\tfrac p2\log t+O(1)$ and favours the faces of $\Lam$, is implemented in the same way and reported in Section~\ref{sec:sim}.

\subsection{Gaussian vectors}

For Gaussian vectors with known covariance, the mixture of the exponential e-processes \eqref{eq:expfactor} with constant bets under a probability distribution $\pi$ on $\R^p_{\ge0}$,
\begin{equation}\label{eq:gaussmix}
	\Emix_t=\int\prod_{s\le t}\exp\bigl(\blam^\T\bX_s-\tfrac12\blam^\T\Sigma\blam\bigr)\,\pi(\dd\blam)\,,\qquad t\in\N\,,
\end{equation}
is a test supermartingale for $\calH$, being a mixture of test supermartingales. Unlike in the bounded case, it is not the e-process of a single predictable bet.
We take $\pi$ with independent exponential coordinates, $\lambda_i\sim\mathrm{Exp}(\gamma_i)$ for a rate vector $\bm\gamma\in\R^p_{>0}$, that is
\[
\pi(\dd\blam)=\Bigl(\prod_{i=1}^p\gamma_i\Bigr)e^{-\bm\gamma^\T\blam}\,\dd\blam\quad\text{on }\R^p_{\ge0}\,,
\]
with mean vector $(1/\gamma_1,\dots,1/\gamma_p)^\T$. Completing the square in the exponent gives, with $\bm b_t=\sum_{s\le t}\bX_s-\bm\gamma$ and $A_t=t\Sigma$,
\begin{equation}\label{eq:gaussmixclosed}
	\Emix_t=\Bigl(\prod_{i=1}^p\gamma_i\Bigr)\exp\bigl(\tfrac12\bm b_t^\T A_t^{-1}\bm b_t\bigr)\,(2\pi)^{p/2}\det(A_t)^{-1/2}\,\Prob(\bm Y_t\ge\bzero)\,,\quad \bm Y_t\sim \mathcal{N}(A_t^{-1}\bm b_t,A_t^{-1})\,,
\end{equation}
so the mixture is explicit up to the orthant probability of a $p$-dimensional Gaussian vector, and the posterior of $\blam$ is the law of $\bm Y_t$ conditioned on $\bm Y_t\ge\bzero$.
The orthant probability has no closed form either, but the separation-of-variables algorithm of \citet{Genz1992} computes it to any practical accuracy at a cost of $O(p^2n)$ operations for $n$ quasi-random points.

The prior enters in two ways. Its mean $(1/\gamma_1,\dots,1/\gamma_p)^\T$ is the bet of the posterior mean before the first observation, and its density at the optimum is the constant term of the regret: for an interior optimum the Laplace approximation gives $r_t=\frac p2\log\frac t{2\pi}+\frac12\log\det\Sigma-\log\pi(\hat\blam_t)+o(1)$, with $\hat\blam_t$ the best constant bet in hindsight. 
The term $\frac12\log\det\Sigma$ is the Fisher information of the Gaussian location family, which does not depend on $\blam$. For the exponential prior, the contribution $-\log\pi(\blam^*)=\bm\gamma^\T\blam^*-\sum_{i=1}^p\log\gamma_i$ at the optimal bet $\blam^*$ is, as a function of the rates, is smallest at $\gamma_i=1/\lambda^*_i$. 
The optimal bet is unknown, but its scale is set by $\Sigma$: rescaling the $i$-th coordinate by a factor $c$ divides $\lambda^*_i$ by $c$ and multiplies $\sigma_i=\Sigma_{ii}^{1/2}$ by $c$. The mixture is invariant under such a change of units exactly when the prior is transported along, which for exponential coordinates means $\gamma_i\mapsto c\gamma_i$; the rule $\gamma_i=p\,\sigma_i$, a mean stake of $1/p$ in standard-deviation units per coordinate, has this property.
In the configurations of Section~\ref{sec:sim} the variances are one, so $\bm\gamma=p\boldone$, and $\boldone^\T\blam^*$ lies between $0.17$ and $3.1$.

With unknown covariance, a mixture over constant bets with the epoch-corrected penalty $\hSig_s$ of \eqref{eq:epoch} is valid at level $\alpha+\delta$ by the proof of Theorem~\ref{thm:epoch}, but useless, because the inflation factors $1/q_{\epsilon_k}$ of Table~\ref{tab:inflation}, up to $100$ in the first epoch, wipe out every component with a non-negligible stake. Since the inflated penalty scales the plug-in bet by $q_{\epsilon_k}$ (Remark~\ref{rem:inflation}), the remedy is to mix over bets that scale in the same way.

\begin{proposition}[The scaled mixture under the epoch correction]\label{prop:mixture_epoch}
	In the setting of Theorem~\ref{thm:epoch}, let $k(s)$ denote the epoch of round $s$ and $q_k=q_{\epsilon_k}(t_k-2,p)$, let $\pi$ be a probability distribution on $\R^p_{\ge0}$, and let
	\begin{equation*}
		\Emix_t=\int\prod_{s=t_1}^{t}\exp\bigl(q_{k(s)}\blam^\T\bX_s-\tfrac12q_{k(s)}^2\blam^\T\hSig_s\blam\bigr)\,\pi(\dd\blam)\,,\qquad t\in\N\,,
	\end{equation*}
	with the empty product equal to one. Then, for any $\alpha\in(0,1)$,
	\begin{equation*}
		\Prob(\exists\,t\ge1:\Emix_t\ge1/\alpha)\le\alpha+\delta\,.
	\end{equation*}

	For $\pi$ with independent exponential coordinates with rate vector $\bm\gamma$, \eqref{eq:gaussmixclosed} holds with $\bm b_t=\sum_{s=t_1}^tq_{k(s)}\bX_s-\bm\gamma$ and $A_t=\sum_{s=t_1}^tq_{k(s)}S_{t_{k(s)}-1}$.

\end{proposition}

The proof only uses that every component is a strategy covered by Theorem~\ref{thm:epoch}, so $\pi$ may depend on the observations before $t_1$. In particular, when $\Sigma$ is unknown the rates can be set from the warm-up sample, $\gamma_i=p\,s_{i,t_1-1}$ with $s_{i,t_1-1}$ the sample standard deviation of $X_{i,1},\dots,X_{i,t_1-1}$.

\paragraph{Implementation in Section~\ref{sec:sim}.} Both strategies use $\bm\gamma=p\boldone$. UP-or is \eqref{eq:gaussmix} with the true $\Sigma$, evaluated through \eqref{eq:gaussmixclosed} from the first round on.
UP is the scaled mixture of Proposition~\ref{prop:mixture_epoch} with the epochs $t_k=16\cdot2^{k-1}$, the budgets $\epsilon_k=\delta/6$, $\delta=0.025$, and the Monte Carlo quantiles $q_k$ of MV (Table~\ref{tab:inflation}); the sample covariance $S_{t_k-1}$ of $\bX_1,\dots,\bX_{t_k-1}$ is frozen within epoch $k$, and $\bm b_t$ and $A_t$ are updated by $q_k\bX_t$ and $q_kS_{t_k-1}$ at every round $t\ge t_1$. In both cases, $\log\Emix_t$ is computed at every round from \eqref{eq:gaussmixclosed}, with the orthant probability evaluated by the algorithm of \citet{Genz1992} with $256$ scrambled Sobol points, which agrees with the implementation in SciPy to three to four significant digits in $p=9$.

\section{Univariate Gaussian epoch construction}\label{App:univariate_Gaussian}

The following corollary summarises the epoch-based averaging approach for the Gaussian case. It is the one-dimensional version of Theorem~\ref{thm:epoch}, applied to each coordinate, in which the Wishart pivot \eqref{eq:Wishart_pivot} reduces to $s^2_{i,t-1}/\sigma_i^2\eqd\chi^2_{t-2}/(t-2)$.

\begin{corollary}[Corrected averaging construction]\label{cor:epoch_univariate}
	Let $\Prob$ be such that $(\bX_t)_{t\in\N}$ is i.i.d.\ $\mathcal{N}(\bmu,\Sigma)$ with $\bmu\le\bzero$ and $\Sigma\succ0$. Let $\sigma_i^2=\Sigma_{ii}$ and $s^2_{i,t}$ be the sample variance of $(X_{i,s})_{s=1}^t$, $i\in[p], t\in\N$. For $\delta\in (0,1)$, epoch times $(t_k)_{k\geq 1}$ as in~\eqref{eq:epoch} with $t_1\geq 3$, and nonnegative budgets $(\epsilon_k)_{k\ge1}$ with $\sum_{k\ge1}\epsilon_k\le\delta/p$, let
	\[
	\hat\sigma^2_{i,t}=\frac{s^2_{i,t_k-1}}{q^{(1)}_{\epsilon_k}(t_k-2)}\,,\quad\text{for }t\in[t_k,t_{k+1})\,,\ k\ge1\,,
	\]
	where $q^{(1)}_\epsilon(\nu)$ is the lower $\epsilon$-quantile of $\chi^2_\nu/\nu$, with $\chi^2_\nu$ a chi-squared distribution with $\nu$ degrees of freedom. For $i\in[p]$, let $E_t^{(i)}=\prod_{s\le t}\exp(\lambda_{i,s}X_{i,s}-\tfrac12\lambda_{i,s}^2\hat\sigma^2_{i,s})$, for $(\lambda_{i,t})_{t\in\N} \subseteq \R_{\geq 0}$ predictable with $\lambda_{i,t}=0$ for $t<t_1$. Then, the averaging process $(\Eavg_t)_{t\in\N}$ at~\eqref{eq:Eavg} satisfies, for any $\alpha\in(0,1),$
	\begin{equation*}
		\Prob(\exists t\ge1:\Eavg_t\ge1/\alpha)\le\alpha+\delta\,.
	\end{equation*}
\end{corollary}

\section{Additional material on the simulations}\label{app:additional_simulations}

\subsection{Rejection time figures}
\begin{figure}[p]
	\centering
	\includegraphics[width=\textwidth]{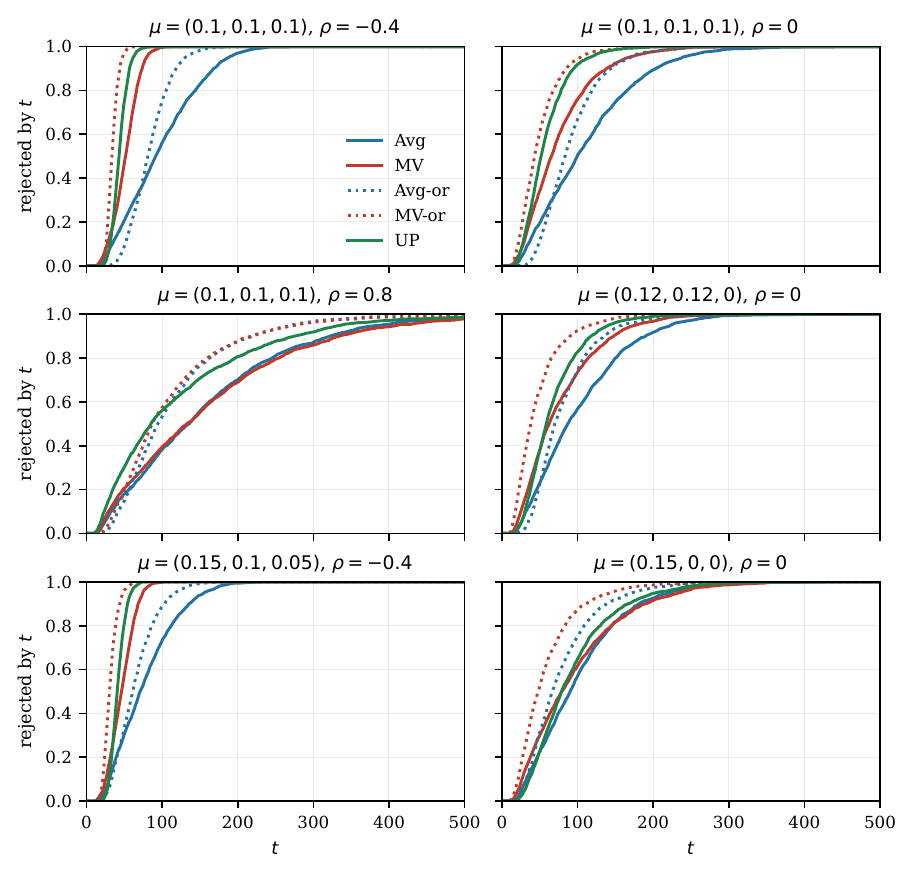}
	\caption{Bounded vectors, $p=3$: fraction of runs rejected by round $t$ for the six alternatives of Table~\ref{tab:bounded3} ($\alpha=0.05$, $2000$ runs per panel). Solid: Avg, MV and UP; dotted: the oracles.}
	\label{fig:bounded3}
\end{figure}

\begin{figure}[p]
	\centering
	\includegraphics[width=\textwidth]{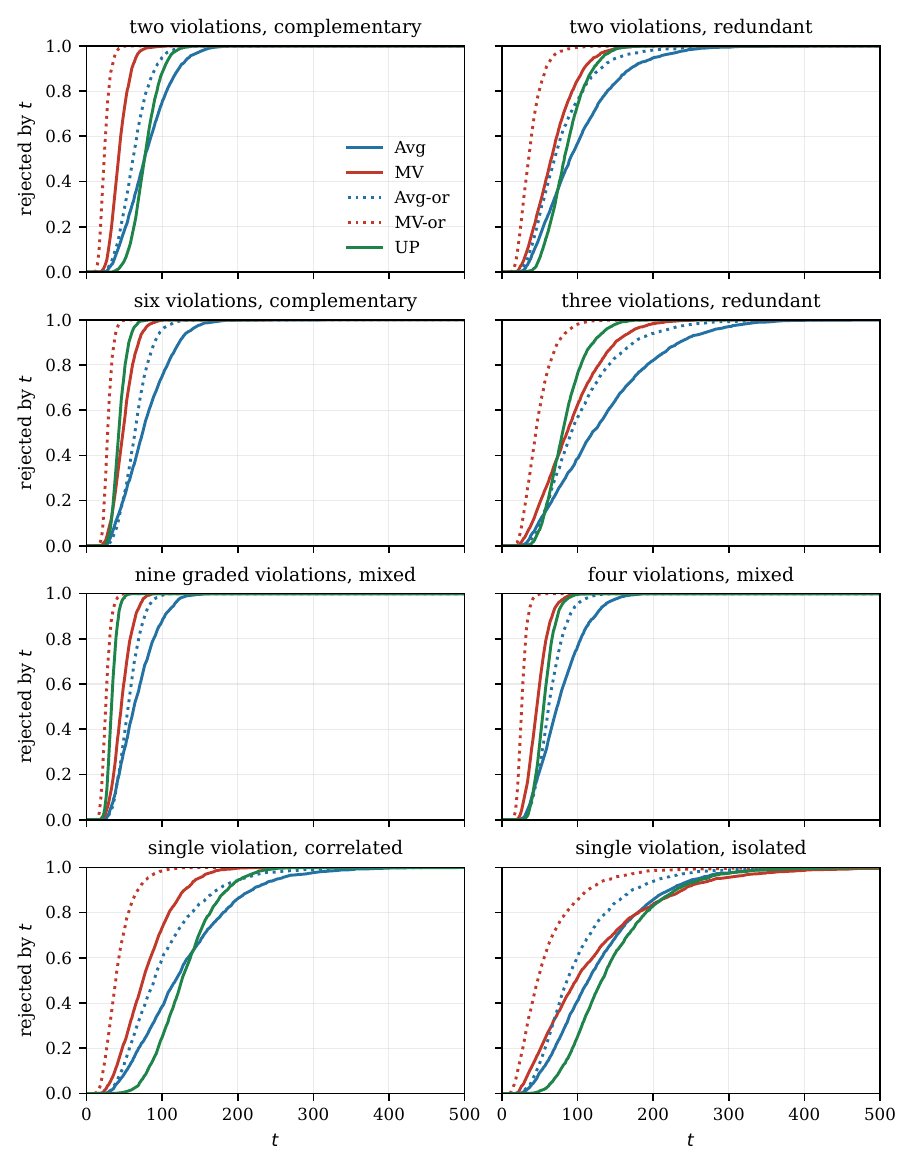}
	\caption{Bounded vectors, $p=9$: fraction of runs rejected by round $t$ for the eight alternatives of Table~\ref{tab:bounded9} ($\alpha=0.05$, $2000$ runs per panel). Solid: Avg, MV and UP; dotted: the oracles. The top row is the first controlled pair and the bottom row the second.}
	\label{fig:bounded9}
\end{figure}

\begin{figure}[p]
	\centering
	\includegraphics[width=\textwidth]{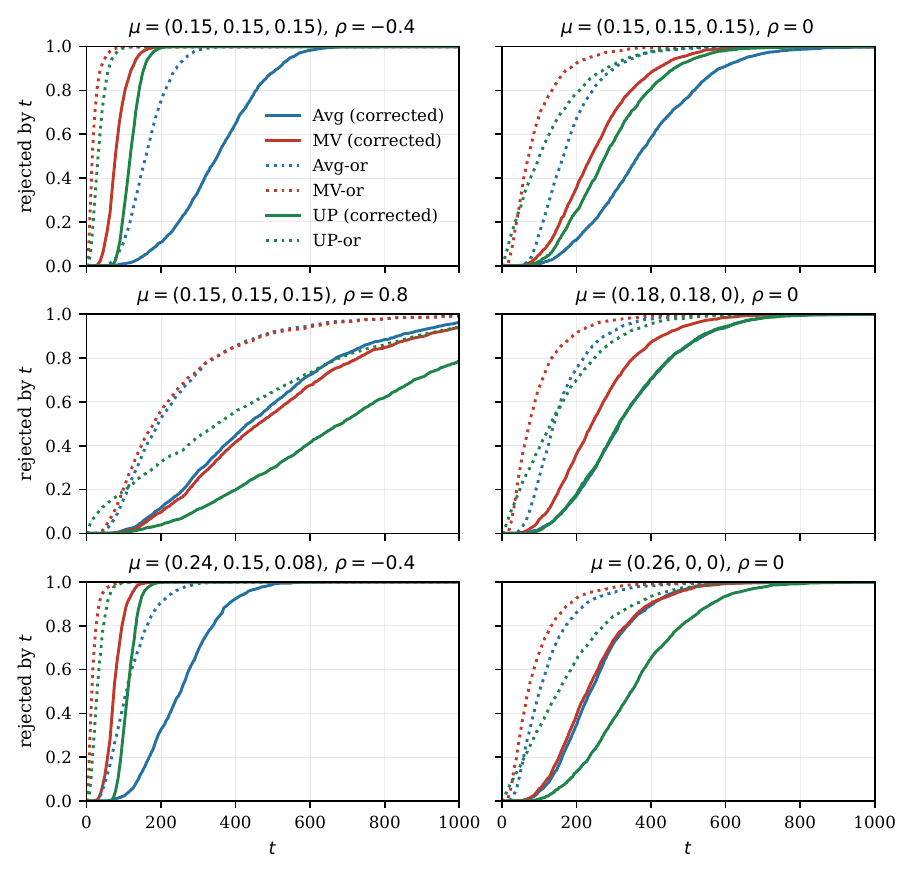}
	\caption{Gaussian vectors with unknown covariance, $p=3$: fraction of runs rejected by round $t$ for the six alternatives of Table~\ref{tab:gauss3} ($\alpha=0.05$, $2000$ runs per panel). Solid: epoch-corrected strategies (Avg, MV, UP); dotted: oracles with the true covariance.}
	\label{fig:gauss3}
\end{figure}

\begin{figure}[p]
	\centering
	\includegraphics[width=\textwidth]{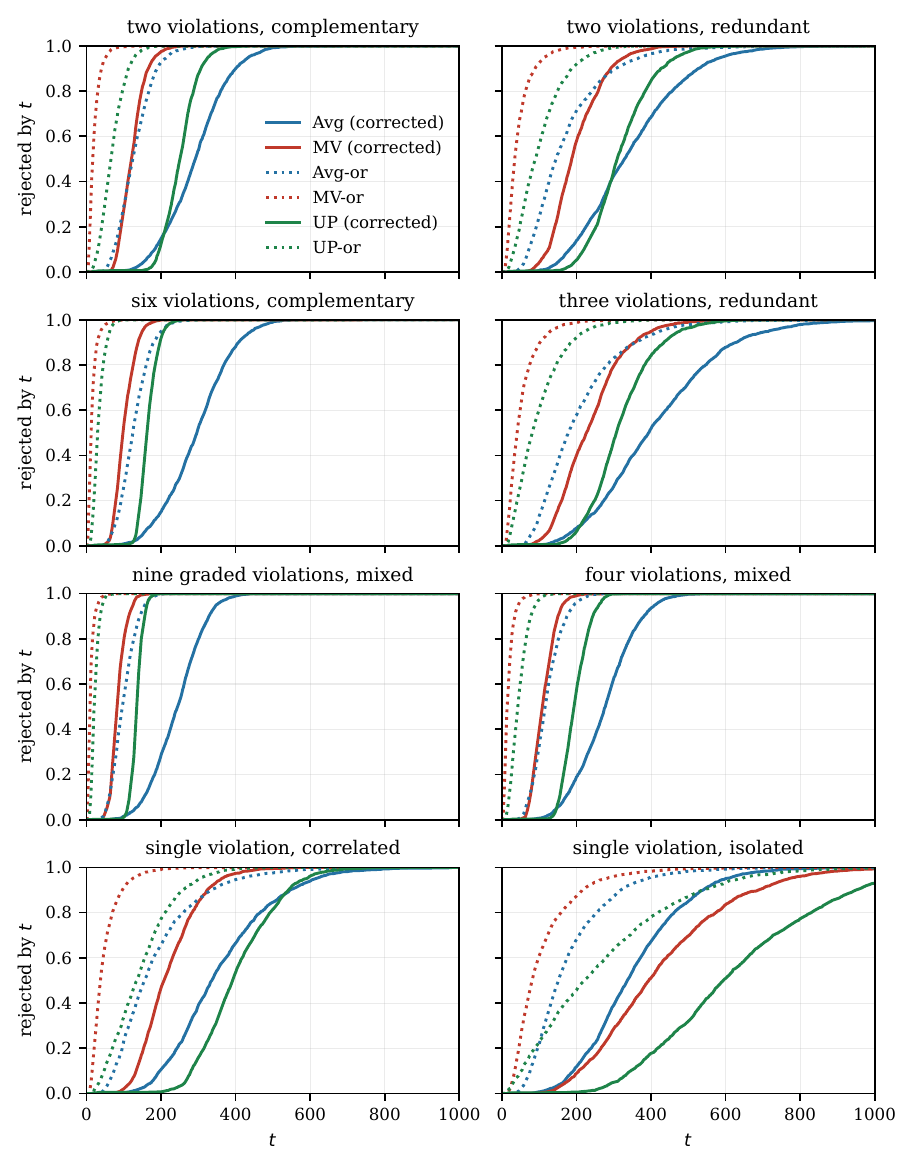}
	\caption{Gaussian vectors with unknown covariance, $p=9$: fraction of runs rejected by round $t$ for the eight alternatives of Table~\ref{tab:gauss9} ($\alpha=0.05$, $2000$ runs per panel). Solid: epoch-corrected strategies (Avg, MV, UP); dotted: oracles with the true covariance.}
	\label{fig:gauss9}
\end{figure}

Figures~\ref{fig:bounded3}--\ref{fig:gauss9} show, for every alternative of Section~\ref{sec:sim}, the fraction of runs in which each strategy has rejected by round $t$, that is, the empirical distribution function of the rejection time; runs that have not rejected by the horizon are counted as not rejected. Solid lines are the data-driven strategies, including UP, and dotted lines their oracles. 

\subsection{Construction of the correlation matrix for $p=9$}

The correlation matrix of the $p=9$ design is $R=\frac6\pi\arcsin(R_z/2)$ entrywise, with unit diagonal, where $R_z=BB^\T+\diag(1-\|B_{i\cdot}\|^2)$ is the two-factor correlation matrix with loadings
\[
B^\T={\small\begin{pmatrix*}[r]0.85&0.75&0.65&-0.85&-0.75&-0.65&0.05&0.00&0.02\\0.15&0.25&0.10&0.20&-0.15&0.25&0.60&-0.55&0.04\end{pmatrix*}} .
\]
Thus $R_z$ is the copula correlation of \eqref{eq:boundedDGP}, $R_z=2\sin(\pi R/6)$, and $R$ is the correlation matrix of $2\Phi(\bm{Z})-\bm{1}$ for $\bm{Z}\sim N(\bzero,R_z)$; the two-factor form guarantees that $R_z$ is positive definite (its smallest eigenvalue is $0.26$). 
The Gaussian design uses the same $R$ as covariance matrix.

\subsection{Gaussian configurations }
Table~\ref{tab:means9g} reports the exact Gaussian mean configurations for Simulation B with $p=9$. These are obtained by scaling up the corresponding mean vectors from the bounded setting (Table~\ref{tab:means9}) by a factor of approximately $1.5$ to account for the greater variability in the Gaussian setting.

\begin{table}[h]
	\centering
	\small
	\begin{tabular}{llc}
		\toprule
		configuration & $\bmu$ & violated\\
		\midrule
		null & $(0,0,0,0,0,0,0,0,0)$ & none\\
		\midrule
		two violations, complementary & $(0.22,0,0,0.22,0,0,0,0,0)$ & 1, 4\\
		two violations, redundant & $(0.22,0.22,0,0,0,0,0,0,0)$ & 1, 2\\
		six violations, complementary & $(0.18,0.18,0.18,0.18,0.18,0.18,0,0,0)$ & 1--6\\
		three violations, redundant & $(0.18,0.18,0.18,0,0,0,0,0,0)$ & 1--3\\
		nine graded violations, mixed & $(0.22,0.17,0.12,0.22,0.17,0.12,0.22,0.17,0.12)$ & 1--9\\
		four violations, mixed & $(0.20,0,0,0.20,0,0,0.20,0.20,0)$ & 1, 4, 7, 8\\
		single violation, correlated & $(0.24,0,0,0,0,0,0,0,0)$ & 1\\
		single violation, isolated & $(0,0,0,0,0,0,0,0,0.24)$ & 9\\
		\bottomrule
	\end{tabular}
	\caption{Mean vectors for Simulation B in the Gaussian case.}
	\label{tab:means9g}
\end{table}

\subsection{Epoch inflation factors}
Table~\ref{tab:inflation} reports the epoch inflation factors for both simulations in the Gaussian setting. 
\begin{table}[t]
	\centering
	\begin{tabular}{llrrrrrr}
		\toprule
		& $t_k$ & 16 & 32 & 64 & 128 & 256 & 512\\
		\midrule
		\multirow{2}{*}{joint, $1/q_{\epsilon_k}$} & $p=3$ & 7.4 & 3.3 & 2.2 & 1.7 & 1.4 & 1.3\\
		& $p=9$ & 99.7 & 8.2 & 3.5 & 2.2 & 1.7 & 1.4\\
		\midrule
		\multirow{2}{*}{per coordinate, $1/q^{(1)}_{\epsilon_k}$} & $p=3$ & 4.3 & 2.5 & 1.8 & 1.5 & 1.3 & 1.2\\
		& $p=9$ & 5.3 & 2.8 & 2.0 & 1.6 & 1.4 & 1.2\\
		\bottomrule
	\end{tabular}
	\caption{Inflation factors of the epoch construction with $\delta=0.025$ and six epochs. The joint factors are Monte Carlo estimates from $2\cdot10^5$ draws of $\lammin(W_p(I,t_k-2)/(t_k-2))$; the per-coordinate factors are chi-square quantiles.}
	\label{tab:inflation}
\end{table}

\subsection{Run times}
Table~\ref{tab:timing} reports the cost of computing the bet of one round on a single data stream (median over $500$ rounds, one core, NumPy): for MV the update of the moment estimates and the solution of the quadratic programme, for UP the update of the $N$ mixture weights and of the posterior mean in the bounded case, and the closed form with the orthant probability of \citet{Genz1992}, evaluated with $256$ quasi-random points, in the Gaussian case. 

\begin{table}[t]
	\centering
	\begin{tabular}{lrrr}
		\toprule
		& MV & Avg & UP\\
		\midrule
		bounded, $p=3$ & 48 & 7 & 18\\
		bounded, $p=9$ & 56 & 7 & 153\\
		Gaussian, $p=3$ & 49 & 7 & 212\\
		Gaussian, $p=9$ & 51 & 7 & 474\\
		\bottomrule
	\end{tabular}
	\caption{Microseconds per round for computing the bet on a single data stream; UP with $N=2^{12}$ ($p=3$) and $N=2^{14}$ ($p=9$) points in the bounded case and with $256$ points in the orthant probability in the Gaussian case.}
	\label{tab:timing}
\end{table}

\section{Additional material on the case study}\label{app:casestudy}

The public-use files of the Oregon Health Insurance Experiment \citep{OHIEdata} contain, for the $74{,}922$ persons on the waiting list, the lottery outcome, the household identifier and size, and the answers to the twelve-month mail survey ($23{,}777$ respondents). We keep respondents whose household on the list consisted of themselves only (\texttt{numhh\_list}~$=1$; $16{,}702$ respondents, $7{,}766$ selected). Within this group, the selection probability of the lottery is constant, and persons are not linked through their household. The analysis ignores the survey weights used in \citet{Finkelstein2012}. Table~\ref{tab:ohie_endpoints} lists the endpoints with their variable names in the public-use files, their orientation, their range and the arm means; Table~\ref{tab:ohie_corr} gives the correlation matrix of the paired differences of Section~\ref{sec:casestudy}.

\subsection{Sensitivity to Random Pairing}
The pairing in return order is arbitrary at the level of which selected respondent meets which non-selected one. We repeated the analysis for $100$ random pairings, drawing the pairs uniformly without replacement from the two arms and running the three strategies over the first $2{,}000$ pairs, for every cap of Table~\ref{tab:ohie_kappa}. At $\omega=0.7$ the rejection round of Avg has median $528$ (interquartile range $290$--$782$), that of MV median $224$ ($103$--$405$) and that of UP median $167$ ($101$--$272$); all three reject within the horizon in every pairing; MV rejects before Avg in $94\%$ of the pairings, UP before Avg in $96\%$ and UP before MV in $65\%$ (MV before UP in $33\%$).

\subsection{Sensitivity to the cap $\omega$}
\begin{figure}[t]
	\centering
	\includegraphics[width=0.85\textwidth]{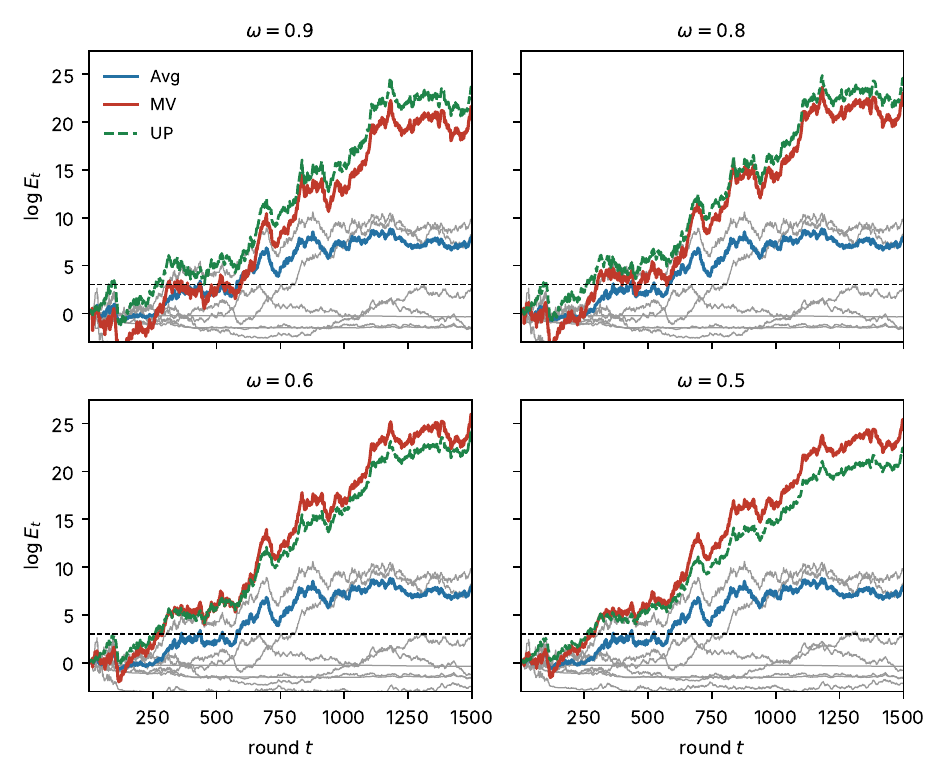}
	\caption{As Figure~\ref{fig:ohie}, for $\omega=0.9$, $0.8$, $0.6$ and $0.5$.}\label{fig:ohie_kappas}
\end{figure}

Table~\ref{tab:ohie_kappa} and Figure~\ref{fig:ohie_kappas} report the three strategies for $\omega\in\{0.5,0.6,0.7,0.8,0.9\}$. The average is unaffected, since its betting fractions never exceed $0.23$. For the joint bet a tighter cap damps the noisy early stakes and shortens the rejection round at $\alpha=0.05$ ($312$ at $\omega=0.9$ down to $266$ at $0.6$), while its growth rate is flat from $\omega=0.6$ upwards and drops only at $\omega=0.5$, where the cap binds the learned bet itself (final log-wealth $136$ against $145$--$148$). For the mixture a looser cap puts more prior mass on large bets: its early excursion crosses $\log(1/\alpha)$ for $\omega\ge0.7$ and not below, and its final wealth rises from $126$ at $\omega=0.5$ to $146$ at $\omega\ge0.8$. Hence on the full sequence the plug-in has the higher growth rate for $\omega\le0.7$ and the two coincide for $\omega\ge0.8$; over the random pairings, at the shorter horizon of $2{,}000$, the median log-wealth of the two is within two for every $\omega$, with the plug-in ahead for $\omega\le0.6$ and the mixture ahead for $\omega\ge0.7$. At $\alpha=0.05$, by contrast, the mixture reaches the threshold first in the majority of random pairings for every $\omega$, and the majority grows with the cap, from $61$ percent at $\omega=0.5$ to $75$ percent at $\omega=0.9$: a looser cap favours the mixture, which bets large early, and penalises the plug-in, whose early bets are noisy. Without any cap, the joint bet is ruined at round $14$, its second betting round, by a pair with $X_{i,t}=-1$ on both staked coordinates while its total stake was one; the mixture cannot be ruined, since a point of the prior losing its wealth only drops out of the average.

\begin{table}[t]
	\centering\footnotesize\setlength{\tabcolsep}{4pt}
	\begin{tabular}{lccccccccc}
		\toprule
		& \multicolumn{3}{c}{ordered pairing, $\alpha=0.05$} & \multicolumn{3}{c}{ordered pairing, $\alpha=10^{-3}$} & \multicolumn{3}{c}{final log-wealth}\\
		$\omega$ & Avg & MV & UP & Avg & MV & UP & Avg & MV & UP\\
		\midrule
		$0.5$ & $363$ & $272$ & $261$ & $814$ & $514$ & $604$ & $38$ & $136$ & $126$\\
		$0.6$ & $363$ & $266$ & $257$ & $814$ & $514$ & $597$ & $38$ & $146$ & $137$\\
		$0.7$ & $363$ & $279$ & $90$ & $814$ & $606$ & $520$ & $38$ & $148$ & $143$\\
		$0.8$ & $363$ & $300$ & $90$ & $814$ & $633$ & $604$ & $38$ & $146$ & $147$\\
		$0.9$ & $363$ & $312$ & $78$ & $814$ & $661$ & $627$ & $38$ & $145$ & $146$\\
		\bottomrule
	\end{tabular}\\[6pt]
	\begin{tabular}{lccccccccc}
		\toprule
		& \multicolumn{3}{c}{random pairings, $\alpha=0.05$} & \multicolumn{3}{c}{fraction of pairings} & \multicolumn{3}{c}{log-wealth at $2{,}000$}\\
		$\omega$ & Avg & MV & UP & MV $<$ Avg & UP $<$ Avg & UP $<$ MV & Avg & MV & UP\\
		\midrule
		$0.5$ & $528$ & $244$ & $194$ & $0.95$ & $0.96$ & $0.61$ & $10.2$ & $36.8$ & $34.7$\\
		$0.6$ & $524$ & $228$ & $170$ & $0.94$ & $0.96$ & $0.63$ & $10.1$ & $38.5$ & $37.7$\\
		$0.7$ & $528$ & $224$ & $167$ & $0.94$ & $0.96$ & $0.65$ & $10.1$ & $38.6$ & $39.2$\\
		$0.8$ & $534$ & $231$ & $158$ & $0.93$ & $0.95$ & $0.69$ & $10.1$ & $37.3$ & $39.5$\\
		$0.9$ & $534$ & $244$ & $159$ & $0.91$ & $0.97$ & $0.75$ & $10.1$ & $36.3$ & $38.7$\\
		\bottomrule
	\end{tabular}
	\caption{Sensitivity to the cap $\omega$, all three strategies restricted to $\Lam_\omega$. Upper part: the ordered pairing over all $6{,}609$ pairs (rejection rounds at two levels, and the final log-wealth). Lower part: the same $100$ random pairings for every $\omega$, run over the first $2{,}000$ pairs: median rejection round at $\alpha=0.05$, fraction of pairings in which one strategy rejects strictly before another, and median log-wealth at the horizon.}\label{tab:ohie_kappa}
\end{table}

\section{Proofs of Section~\ref{sec:setup}}

\subsection{Proof of Lemma~\ref{prop:factor}}\label{app:factor}

Suppose first that $\lambda_i=w_i\tilde\lambda_i$ with $\bw\in\Delta$ and $\tilde\lambda_i\in[0,1]$. Then $\lambda_i\ge0$ for every $i$ and
\[
\sum_{i=1}^p\lambda_i=\sum_{i=1}^p w_i\tilde\lambda_i\le\sum_{i=1}^p w_i=1\,,
\]
so $\blam\in\Lam$. Conversely, let $\blam\in\Lam$ and put $s=\sum_i\lambda_i\in[0,1]$. Define $w_i=\lambda_i+(1-s)/p$. Then $w_i\ge0$ and $\sum_iw_i=s+(1-s)=1$, so $\bw\in\Delta$. Set $\tilde\lambda_i=\lambda_i/w_i$ if $w_i>0$ and $\tilde\lambda_i=0$ if $w_i=0$. If $w_i=0$, then $\lambda_i\le w_i=0$ forces $\lambda_i=0$, so $w_i\tilde\lambda_i=0=\lambda_i$. If $w_i>0$, then $w_i\tilde\lambda_i=\lambda_i$ by construction and $\tilde\lambda_i=\lambda_i/w_i\le1$ because $w_i\ge\lambda_i$. In both cases $\blam$ has the required form. The identification of \eqref{eq:incrementmerge} with \eqref{eq:Ejoint} follows by expanding the sum, as in the display preceding \eqref{eq:incrementmerge}.

\section{Proofs of Section~\ref{sec:growth}}

\subsection{Proof of Lemma~\ref{prop:kkt}}\label{app:kkt}
The objective $\phi(\blam)=\blam^\T\bmu-\tfrac12\blam^\T Q\blam$ is strictly concave because $Q\succ0$, hence coercive, and $K_{\bc}$ is nonempty, closed and convex, so the maximiser exists and is unique. All constraints defining $K_{\bc}$ are affine, so the linearity constraint qualification holds and the KKT conditions are necessary as well as sufficient. There exist multipliers $\bnu\ge\bzero$ for the nonnegativity constraints and $\theta\ge0$ for the stake constraint with
\[
\bmu-Q\barlam+\bnu-\theta\bc=\bzero,\qquad \nu_i\bar\lambda_i=0,\qquad \theta(\bc^\T\barlam-1)=0 .
\]
On $\calI$ complementary slackness gives $\bnu_\calI=\bzero$. Since $\barlam_\calA=\bzero$ we have $(Q\barlam)_\calI=Q_{\calI\calI}\barlam_\calI$, so the $\calI$-block of the stationarity condition reads $Q_{\calI\calI}\barlam_\calI=\bmu_\calI-\theta\bc_\calI$. The block $Q_{\calI\calI}$ is a principal submatrix of a positive definite matrix and therefore invertible, which gives the first display of the statement; primal feasibility requires the solution to be nonnegative. The $\calA$-block gives $\bnu_\calA=Q_{\calA\calI}\barlam_\calI-\bmu_\calA+\theta\bc_\calA\ge\bzero$, which is the stated dual feasibility condition.

For the rate, write $\bm u=\bmu_\calI-\theta\bc_\calI$ and $A=(Q_{\calI\calI})^{-1}$, so that $\barlam_\calI=A\bm u$. Using $\barlam_\calA=\bzero$,
\[
\phi^*=\bm u^\T A\bmu_\calI-\tfrac12\bm u^\T AQ_{\calI\calI}A\bm u=\bm u^\T A(\bmu_\calI-\tfrac12\bm u)=\tfrac12\bm u^\T A(\bmu_\calI+\theta\bc_\calI),
\]
the last step because $\bmu_\calI-\tfrac12\bm u=\tfrac12(\bmu_\calI+\theta\bc_\calI)$. Expanding and using the symmetry of $A$, which makes the two cross terms $\theta\bmu_\calI^\T A\bc_\calI$ and $\theta\bc_\calI^\T A\bmu_\calI$ cancel, gives $\phi^*=\tfrac12(\bmu_\calI^\T A\bmu_\calI-\theta^2\bc_\calI^\T A\bc_\calI)$. If the stake constraint is slack, which for $\bc=\bzero$ is always the case, then $\theta=0$ by complementary slackness and the second term vanishes. If it is active then $\bc^\T\barlam=\bc_\calI^\T A\bm u=1$, that is $\bc_\calI^\T A\bmu_\calI-\theta\bc_\calI^\T A\bc_\calI=1$, and solving for $\theta$ gives the last display.

\subsection{Proof of Lemma~\ref{lem:binds}}
(i) If $\sum_i\lambda^\circ_i\le1$, then $\blam^\circ\in\Lam$ maximises $\phi$ over the larger set $\{\blam\ge\bzero\}$, hence over $\Lam$. If $\sum_i\lambda^\circ_i>1$ and we had $\sum_i\bar\lambda_i<1$, then $\barlam$ would be a local, hence by concavity global, maximiser of $\phi$ over the orthant, so $\barlam=\blam^\circ\notin\Lam$, a contradiction; and $\theta=0$ would make $\barlam$ satisfy the KKT conditions of the orthant problem, again forcing $\barlam=\blam^\circ$.

(ii) The orthant optimum satisfies $(Q\blam^\circ)_i=\mu_i$ for $i\in\calI^\circ=\{i:\lambda^\circ_i>0\}$ and $(Q\blam^\circ)_i\ge\mu_i$ for $i\notin\calI^\circ$. For $i\in\calI^\circ$, $\mu_i=Q_{ii}\lambda^\circ_i+\sum_{k\ne i}Q_{ik}\lambda^\circ_k$, and the sum is nonnegative when $Q_{ik}\ge0$, giving $\lambda^\circ_i\le\mu_i/Q_{ii}=\kappa_i$, and nonpositive when $Q_{ik}\le0$, giving $\lambda^\circ_i\ge\kappa_i$. For $i\notin\calI^\circ$, $\lambda^\circ_i=0\le\kappa_i$ in the first case, while in the second case $\mu_i\le\sum_{k}Q_{ik}\lambda^\circ_k\le0$ gives $\kappa_i=0=\lambda^\circ_i$.

(iii) Whether or not $j\in\calI^\circ$, $\mu_j\le\sum_kQ_{jk}\lambda^\circ_k\le Q_{jj}\sum_k\lambda^\circ_k$, so $\sum_k\lambda^\circ_k\ge\mu_j/Q_{jj}=\kappa_j$; the rest is (i).

\subsection{Proof of Proposition~\ref{prop:stakelimited}}

(i) For every $\blam\in\Lam$, $\blam^\T\bmu\le\mu_1\sum_i\lambda_i\le\mu_1$ and $\blam^\T Q\blam\ge0$, so $\phi\le\mu_1$ on $\Lam$. The single-coordinate bets $w\be_i$, $w\in[0,1]$, are elements of $\Lam$, so $s^*\le\max_{\Lam}\phi$. Finally $s^*\ge\phi(\be_1)=\mu_1-\tfrac12Q_{11}=\mu_1(1-1/(2\kappa_1))$, since $\be_1$ is an admissible single-coordinate bet; here $\kappa_1\ge1$ is used only to make this lower bound positive, and no claim is made about which coordinate attains $s^*$, which depends on the $Q_{ii}$ and not on the means alone. Dividing the outer inequalities gives the ratio.

(ii) $\phi$ is concave and $\Lam$ is a polytope, so the KKT conditions at $\be_1$ are necessary and sufficient for optimality. Write $\bm g=\nabla\phi(\be_1)=\bmu-Q\be_1$, so $g_i=\mu_i-Q_{i1}$. With multipliers $\bnu\ge\bzero$ for the sign constraints and $\theta\ge0$ for the budget, which is active at $\be_1$, stationarity reads $\bm g+\bnu-\theta\boldone=\bzero$ with $\nu_1=0$ (since the first coordinate of $\be_1$ is positive). The first coordinate gives $\theta=g_1=\mu_1-Q_{11}$, which is nonnegative if and only if $\kappa_1\ge1$; the others give $\nu_i=\theta-g_i\ge0$, that is $g_i\le g_1$, which is the stated condition.

\subsection{Proof of Proposition~\ref{prop:additive}}
(i) For $\blam\ge\bzero$, $\blam^\T Q\blam-\blam^\T D\blam=\sum_{i\ne k}\lambda_i\lambda_kQ_{ik}\ge0$, so $\phi\le\phi_D$ pointwise on $K=\R^p_{\ge0}$ and the maxima are ordered. For the diagonal functional the coordinates decouple, $\phi_D(\blam)=\sum_i(\lambda_i\mu_i-\tfrac12\lambda_i^2Q_{ii})$, so the maximum over the orthant is the sum of the coordinatewise maxima,
\[
\max_{\blam\ge\bzero}\phi_D(\blam)=\sum_{i=1}^p\ \max_{\lambda_i\ge0}\bigl(\lambda_i\mu_i-\tfrac12\lambda_i^2Q_{ii}\bigr)=\sum_{i:\,\mu_i>0}\frac{\mu_i^2}{2Q_{ii}},
\]
each maximum being attained at $\lambda_i=\mu_i/Q_{ii}$ for $\mu_i>0$ and at $\lambda_i=0$ otherwise. (ii) is the same computation with the sign reversed.

\section{Proofs of Section~\ref{sec:bounded}}

\subsection{Proof of Lemma~\ref{thm:lowerMV}}

Abbreviate $\ell=\ell_\Q$. If $\E_\Q[\tau_\alpha]=\infty$ there is nothing to prove, so assume $\E_\Q[\tau_\alpha]<\infty$ and write $\tau=\tau_\alpha$. Recall that $\ell^*=\ell(\lamstar)\in[0,\log2]$ is finite, so that $\Q(1+\lamstar{}^\T\bX>0)=1$ and $\log(1+\lamstar{}^\T\bX)$ is integrable.

Fix $\blam\in\Lam$ and for $u\in[0,1]$ set $\blam_u=(1-u)\lamstar+u\blam$, which lies in $\Lam$ by convexity. For $u\in[0,1)$,
\[
1+\blam_u^\T\bX=(1-u)(1+\lamstar{}^\T\bX)+u(1+\blam^\T\bX)\ge(1-u)(1+\lamstar{}^\T\bX)\,,
\]
since $1+\blam^\T\bX\ge0$ on $\Lam$, so $\log(1+\blam_u^\T\bX)\ge\log(1-u)+\log(1+\lamstar{}^\T\bX)$, whose right-hand side is integrable, while the positive part of $\log(1+\blam_u^\T\bX)$ is bounded by $\log2$. Hence $\ell(\blam_u)$ is finite for every $u\in[0,1)$. For $u\in(0,1)$ put
\[
g_u=\frac1u\Bigl[\log(1+\blam_u^\T\bX)-\log(1+\lamstar{}^\T\bX)\Bigr].
\]
The map $u\mapsto\log(1+\blam_u^\T\bX)$ is concave, being the logarithm of a nonnegative affine function of $u$. For a concave function the difference quotient from a fixed point is nonincreasing, so $g_u$ is nonincreasing in $u$ and increases, as $u\downarrow0$, to the directional derivative
\[
g_{0+}=\frac{(\blam-\lamstar)^\T\bX}{1+\lamstar{}^\T\bX}=\frac{1+\blam^\T\bX}{1+\lamstar{}^\T\bX}-1 .
\]
Fix $u_0\in(0,1)$. Then $g_{u_0}$ is integrable, the family $(g_u-g_{u_0})_{u\in(0,u_0]}$ is nonnegative and increases as $u\downarrow0$ to $g_{0+}-g_{u_0}$, so monotone convergence gives $\E_\Q[g_u]\to\E_\Q[g_{0+}]$. Since $\E_\Q[g_u]=u^{-1}[\ell(\blam_u)-\ell(\lamstar)]\le0$ for every $u\in(0,u_0]$ by the optimality of $\lamstar$, we obtain $\E_\Q[g_{0+}]\le0$, which is the num\'eraire inequality~\eqref{eq:numeraire}.

Let $N_t=\prod_{s\le t}(1+\lamstar{}^\T\bX_s)$, which is strictly positive almost surely, and set $R_t=E_t/N_t$ with $R_0=1$. The bet $\blam_s$ is $\calF_{s-1}$-measurable with values in $\Lam$ and $\bX_s$ is independent of $\calF_{s-1}$ with the law of $\bX$, so applying \eqref{eq:numeraire} conditionally gives $\E_\Q[R_s/R_{s-1}\mid\calF_{s-1}]\le1$. Hence $R$ is a nonnegative supermartingale.

Since $\E_\Q[\tau]<\infty$ we have $\tau<\infty$ almost surely. Optional stopping applied along $\tau\wedge n$ gives $\E_\Q[R_{\tau\wedge n}]\le1$ for every $n$, and Fatou's lemma yields $\E_\Q[R_\tau]\le1$. By Jensen's inequality for the concave logarithm, $\E_\Q[\log R_\tau]\le\log\E_\Q[R_\tau]\le0$.

Let $Z_s=\log(1+\lamstar{}^\T\bX_s)$, an i.i.d.\ sequence of integrable random variables with mean $\ell^*$. As $\tau$ is a stopping time with $\E_\Q[\tau]<\infty$ and $\bX_s$ is independent of $\calF_{s-1}$, Wald's identity gives $\E_\Q[\log N_\tau]=\E_\Q[\sum_{s\le\tau}Z_s]=\ell^*\E_\Q[\tau]$, and applied to $|Z_s|$ it shows that $\log N_\tau$ is integrable.

Write $\log E_\tau=\log R_\tau+\log N_\tau$, where the second term is integrable. By the steps above, $\E_\Q[\log E_\tau]\le\E_\Q[\log N_\tau]=\ell^*\E_\Q[\tau]$. On $\{\tau<\infty\}$ we have $E_\tau\ge1/\alpha$ pointwise, so $\log(1/\alpha)\le\E_\Q[\log E_\tau]$, which together with the previous display yields the claim.

\subsection{Proof of Corollary~\ref{thm:lowerAvg}}
The proof follows directly by applying the univariate version of Lemma~\ref{thm:lowerMV}, with the threshold $e^{b_\alpha}$ in place of $1/\alpha$, to $\Eavg_t=\tfrac1p(E^{(j^*)}_t+p-1).$

\subsection{Proof of Proposition~\ref{prop:avggrowth}}

Fix a coordinate $i$, let $\lambda^*_i$ be a maximiser of $\ell_i$ over $[0,1]$ and let $N^{(i)}_t=\prod_{s\le t}(1+\lambda^*_iX_{i,s})$. Exactly as in the proof of Lemma~\ref{thm:lowerMV}, the num\'eraire inequality applied conditionally shows that $R^{(i)}_t=E^{(i)}_t/N^{(i)}_t$ is a nonnegative supermartingale with $R^{(i)}_0=1$. By the supermartingale convergence theorem $R^{(i)}_t$ converges almost surely to a finite limit, so along almost every path the sequence $R^{(i)}_t$ is bounded and hence $\limsup_tt^{-1}\log R^{(i)}_t\le0$. The log-increments of $N^{(i)}_t$ are i.i.d.\ and integrable with mean $\ell^*_i$, so the strong law gives $t^{-1}\log N^{(i)}_t\to\ell^*_i$ almost surely, and therefore $\limsup_tt^{-1}\log E^{(i)}_t\le\ell^*_i$ $\Q$-a.s., with the convention $\log0=-\infty$, so that the inequality is trivially true on the event that $E^{(i)}_t$ vanishes.

Since $\Eavg_t=\frac1p\sum_iE^{(i)}_t\le\max_iE^{(i)}_t$, we have $t^{-1}\log\Eavg_t\le\max_it^{-1}\log E^{(i)}_t$. Finally, since the limit superior commutes with finite maxima, $\limsup_tt^{-1}\log\Eavg_t\le\max_i\ell^*_i=\ell^*_{\max}$, which is the first assertion.

The same argument applies to $(E_t)_{t\in\N}$ with the multivariate num\'eraire $N_t=\prod_{s\le t}(1+\lamstar{}^\T\bX_s)$: as in the proof of Lemma~\ref{thm:lowerMV}, $R_t=E_t/N_t$ is a nonnegative supermartingale, hence almost surely bounded, so $\limsup_tt^{-1}\log R_t\le0$, and $t^{-1}\log N_t\to\ell^*_\Q$ almost surely by the strong law, since the log-increments of $N_t$ are i.i.d.\ and integrable with mean $\ell^*_\Q$. Hence $\limsup_tt^{-1}\log E_t\le\ell^*_\Q$ $\Q$-a.s.

Let $j$ attain $\ell^*_{\max}$ and put $\blam=\lambda^*_j\be_j$. Then $\blam\ge\bzero$ and $\sum_i\lambda_i=\lambda^*_j\le1$, so $\blam\in\Lam$ and therefore $\ell^*_{\max}=\ell_\Q(\blam)\le\sup_{\Lam}\ell_\Q=\ell^*_\Q$. Conversely, suppose that the supremum is attained at some $\lamstar=\lambda\be_j$ supported on the single coordinate $j$. Feasibility gives $\lambda\in[0,1]$, so $\ell^*_\Q=\ell_j(\lambda)\le\ell^*_j\le\ell^*_{\max}$, and the two rates agree.

\section{Proofs of Section~\ref{sec:gauss}}

\subsection{Proof of Lemma~\ref{thm:lowerG}}\label{app:lowerG}
If $\E_\Q[\tau_\alpha]=\infty$ there is nothing to prove, so assume $\E_\Q[\tau_\alpha]<\infty$ and write $\tau=\tau_\alpha$. Since $\Sigma\succ0$ the map $\ell$ is strictly concave and coercive, so it attains its maximum over the closed convex set $\{\blam\ge\bzero\}$ at a unique point $\lamstar$.

Firstly note that
\begin{equation}\label{eq:A6}
	(\ba-\lamstar)^\T(\bmu-\Sigma\lamstar)\le0\qquad\text{for every }\ba\ge\bzero .
\end{equation}
The constraints are affine, so the KKT conditions are necessary: there is $\bnu\ge\bzero$ with $\bmu-\Sigma\lamstar+\bnu=\bzero$ and $\nu_i\lambda^*_i=0$ for every $i$. Hence $\bmu-\Sigma\lamstar=-\bnu\le\bzero$ and $\lamstar{}^\T(\bmu-\Sigma\lamstar)=-\lamstar{}^\T\bnu=0$, so the left-hand side of \eqref{eq:A6} equals $-\ba^\T\bnu\le0$.

Next, let
\[
N_t=\prod_{s\le t}\exp\bigl(\lamstar{}^\T\bX_s-\tfrac12\lamstar{}^\T\Sigma\lamstar\bigr),\qquad R_t=\frac{E_t}{N_t},\qquad R_0=1 .
\]
Both are strictly positive. Since $\blam_s$ is predictable and $\bX_s$ is independent of $\calF_{s-1}$ with law $\mathcal{N}(\bmu,\Sigma)$, for every $s$,
\[
\E_\Q\Bigl[\frac{R_s}{R_{s-1}}\Bigm|\calF_{s-1}\Bigr]=\exp\bigl((\blam_s-\lamstar)^\T(\bmu-\Sigma\lamstar)\bigr)\le1,
\]
where the exponent is obtained by expanding $(\blam_s-\lamstar)^\T\bmu+\tfrac12(\blam_s-\lamstar)^\T\Sigma(\blam_s-\lamstar)-\tfrac12\blam_s^\T\Sigma\blam_s+\tfrac12\lamstar{}^\T\Sigma\lamstar$ and cancelling, and the inequality is \eqref{eq:A6} applied at $\ba=\blam_s\ge\bzero$. The conditional expectation is finite for every realisation of $\blam_s$, since a Gaussian moment generating function is finite everywhere. Taking expectations gives $\E_\Q[R_s]\le1$ for every $s$, and $R$ is a nonnegative supermartingale.

The remaining steps are as in the proof of Lemma~\ref{thm:lowerMV}.

\subsection{Proof of Theorem~\ref{thm:epoch}}
Write $\nu_k=t_k-2$.

For each $k$, the matrix $S_{t_k-1}$ is the sample covariance of the $t_k-1$ i.i.d.\ vectors $\bX_1,\dots,\bX_{t_k-1}$, each $N(\bmu,\Sigma)$, so $\nu_kS_{t_k-1}\sim W_p(\Sigma,\nu_k)$. Since $\nu_k\ge\nu_1=t_1-2\ge p$, this Wishart matrix is almost surely nonsingular. As $\Sigma\succ0$, symmetric whitening gives $\Sigma^{-1/2}S_{t_k-1}\Sigma^{-1/2}\eqd W_p(I,\nu_k)/\nu_k$, whose law does not depend on $\Sigma$. Define
\[
\calD_k=\bigl\{\lammin(\Sigma^{-1/2}S_{t_k-1}\Sigma^{-1/2})\ge q_{\epsilon_k}(\nu_k,p)\bigr\},\qquad\calD=\bigcap_{k\ge1}\calD_k .
\]
By the definition of $q_{\epsilon_k}$ as the lower $\epsilon_k$-quantile of that pivot, $\Prob(\calD_k^c)\le\epsilon_k$, and a union bound gives $\Prob(\calD^c)\le\sum_{k\ge1}\epsilon_k\le\delta$.

On $\calD_k$ we have $\Sigma^{-1/2}S_{t_k-1}\Sigma^{-1/2}\succeq q_{\epsilon_k}I$, and congruence by $\Sigma^{1/2}$ gives $S_{t_k-1}\succeq q_{\epsilon_k}\Sigma$, that is $\hSig_t=S_{t_k-1}/q_{\epsilon_k}\succeq\Sigma$. Because the estimate is frozen throughout the epoch, this single inequality holds simultaneously for every $t\in[t_k,t_{k+1})$. Hence on $\calD$ we have $\hSig_t\succeq\Sigma$ for every $t\ge t_1$.

Define $\widetilde E_t=\prod_{s\le t}\exp(\blam_s^\T\bX_s-\tfrac12\blam_s^\T\Sigma\blam_s)$. Since $\blam_s$ is $\calF_{s-1}$-measurable and $\bX_s\sim N(\bmu,\Sigma)$ is independent of $\calF_{s-1}$, the Gaussian moment generating function gives $\E_\Prob[\exp(\blam_s^\T\bX_s-\tfrac12\blam_s^\T\Sigma\blam_s)\mid\calF_{s-1}]=\exp(\blam_s^\T\bmu)\le1$, since $\bmu\le\bzero$ and $\blam_s\ge\bzero$. Hence $\widetilde E$ is a nonnegative test supermartingale started at one, and Ville's inequality gives $\Prob(\exists t\ge1:\widetilde E_t\ge1/\alpha)\le\alpha$.

On $\calD$ and for every $s\ge t_1$ we have $\blam_s^\T\hSig_s\blam_s\ge\blam_s^\T\Sigma\blam_s$, so each factor of $E_t$ is at most the corresponding factor of $\widetilde E_t$. For $s<t_1$ both factors equal one because $\blam_s=\bzero$. All factors are strictly positive, so the inequality is preserved under multiplication and $E_t\le\widetilde E_t$ for every $t$ on $\calD$.
In summary,
\[
\Prob(\exists t\ge1:E_t\ge1/\alpha)\le\Prob(\{\exists t\ge1:E_t\ge1/\alpha\}\cap\calD)+\Prob(\calD^c)\le\Prob(\exists t\ge1:\widetilde E_t\ge1/\alpha)+\delta\le\alpha+\delta .
\]

\section{Proofs of Appendix~\ref{app:regret}}\label{app:proof_regret}

\subsection{Proof of Lemma~\ref{lem:kapparate}}
The upper bound holds because $\Lam_\omega\subseteq\Lam$, and the equality case is immediate. For the lower bound, $\omega\lamstar\in\Lam_\omega$, and concavity of $\ell$ together with $\ell(\bzero)=0$ gives $\ell^*_\omega\ge\ell(\omega\lamstar)=\ell(\omega\lamstar+(1-\omega)\bzero)\ge\omega\ell(\lamstar)+(1-\omega)\ell(\bzero)=\omega\ell^*$.

\subsection{Proof of Lemma~\ref{lem:growth2tau}}\label{app:growth2tau}
Fix a path on which $E_t>0$ for all $t$ and $t^{-1}\log E_t\to\ell_0$, and fix $\varepsilon\in(0,\ell_0)$. There is a finite $T$ with $t(\ell_0-\varepsilon)\le\log E_t\le t(\ell_0+\varepsilon)$ for all $t\ge T$. The supremum $\sup_{t\le T}E_t$ is finite, being a maximum of finitely many finite terms, so for all sufficiently small $\alpha$ the threshold $1/\alpha$ exceeds it and $\tau_\alpha>T$. For such $\alpha$ the crossing condition gives $\log(1/\alpha)\le\log E_{\tau_\alpha}\le\tau_\alpha(\ell_0+\varepsilon)$, that is $\tau_\alpha/\log(1/\alpha)\ge1/(\ell_0+\varepsilon)$. Conversely, put $t(\alpha)=\lceil\log(1/\alpha)/(\ell_0-\varepsilon)\rceil$, which exceeds $T$ for all sufficiently small $\alpha$; then $\log E_{t(\alpha)}\ge t(\alpha)(\ell_0-\varepsilon)\ge\log(1/\alpha)$, so $\tau_\alpha\le t(\alpha)$ and $\limsup_{\alpha\downarrow0}\tau_\alpha/\log(1/\alpha)\le1/(\ell_0-\varepsilon)$. Letting $\varepsilon\downarrow0$ along a sequence and intersecting the corresponding almost sure events gives the claim.

\subsection{Proof of Proposition~\ref{prop:regret2tau}}
By definition of the regret, $t^{-1}\log E_t=\sup_{\Lam_\omega}t^{-1}\sum_{s\le t}\log(1+\blam^\T\bX_s)-r_t/t$, and Lemma~\ref{lem:ulln2} together with $r_t/t\to0$ gives $t^{-1}\log E_t\to\ell^*_\omega$; here $\ell^*_\omega\ge\omega\ell^*>0$ by Lemma~\ref{lem:kapparate}, since $\Q\notin\calH$, and $E_t>0$ because every factor is at least $1-\omega$. Lemma~\ref{lem:growth2tau} yields the almost-sure statement for $\tau_\alpha$, and the inequality is Lemma~\ref{lem:kapparate}. The statement in expectation is \citet[Theorem~5.3]{WaudbySmithSandovalJordan2025}.

\subsection{Proof of Proposition~\ref{prop:plugin}}\label{app:plugin}

Let $g(\blam,\bx)=\log(1+\blam^\T\bx)$ and $F_t(\blam)=t^{-1}\sum_{s\le t}g(\blam,\bX_s)$, so that $r_t=t\sup_{\Lam_\omega}F_t-\log E_t$, and let $\varepsilon_t=\sup_{\blam\in\Lam_\omega}|F_t(\blam)-\ell(\blam)|$, which tends to zero $\Q$-almost surely by Lemma~\ref{lem:ulln2}. For $\blam\in\Lam_\omega$ and $\|\bx\|_\infty\le1$ we have $|\blam^\T\bx|\le\sum_i\lambda_i\le\omega$, so $1-\omega\le1+\blam^\T\bx\le1+\omega$ and $\log(1-\omega)\le g(\blam,\bx)\le\log(1+\omega)$. Moreover, for $\blam,\blam'\in\Lam_\omega$ the mean value theorem applied to the logarithm on $[1-\omega,1+\omega]$ gives
\[
|g(\blam,\bx)-g(\blam',\bx)|\le\frac{\|\bx\|_2}{1-\omega}\,\|\blam-\blam'\|\le L\|\blam-\blam'\|\,,\qquad L=\sqrt p/(1-\omega)\,,
\]
since $\|\bx\|_2\le\sqrt p$; taking expectations shows that $\ell$ is Lipschitz on $\Lam_\omega$ with the same constant.

Let $(\blam_t)_{t\in\N}$ be predictable with values in $\Lam_\omega$. Since $\blam_t$ is predictable and $\bX_t$ is independent of $\calF_{t-1}$, it holds that $\E_\Q[g(\blam_t,\bX_t)\mid\calF_{t-1}]=\ell(\blam_t)$, so $\eta_t=g(\blam_t,\bX_t)-\ell(\blam_t)$ are martingale differences bounded by $\log(1+\omega)-\log(1-\omega)$. The martingale $\sum_{s\le t}\eta_s/s$ has orthogonal increments and is bounded in $L^2$, hence converges almost surely, and Kronecker's lemma gives $t^{-1}\sum_{s\le t}\eta_s\to0$ almost surely. Therefore
\begin{equation}\label{eq:realised}
	\frac1t\log E_t=\frac1t\sum_{s\le t}\ell(\blam_s)+o(1)\qquad\Q\text{-a.s.},
\end{equation}
where $\log E_t$ is finite because every factor is at least $1-\omega$.

\emph{Part (i):} By the strong law of large numbers,
$\hmu_{t-1}\to\bmu$ and $\hM_{t-1}\to M$ almost surely.
Let $\blam_t$ be any maximiser of the empirical surrogate over
$\Lam_\omega$, and let $\barlam_\omega$ denote the unique
maximiser at the true moments, whose uniqueness follows from
$M\succ0$. Write $d_t=\blam_t-\barlam_\omega$.
Since both objectives are concave and $\Lam_\omega$ is convex,
the first-order optimality conditions give
\[
(\bmu-M\barlam_\omega)^\T d_t\le0,
\qquad
(\hmu_{t-1}-\hM_{t-1}\blam_t)^\T d_t\ge0.
\]
Combining these inequalities and writing $\hM_{t-1}\blam'-M\blam=M(\blam'-\blam)+(\hM_{t-1}-M)\blam'$ yields
\[
d_t^\T M d_t
\le d_t^\T\bigl(
(\hmu_{t-1}-\bmu)
-(\hM_{t-1}-M)\blam_t
\bigr).
\]
By $M\succ0$, Cauchy--Schwarz, and $\|\blam_t\|\le1$,
\[
\lammin(M)\|d_t\|^2
\le
\bigl(\|\hmu_{t-1}-\bmu\|
+\|\hM_{t-1}-M\|\bigr)\|d_t\|,
\]
where the matrix norm is the operator norm. Thus,
\[
\|\blam_t-\barlam_\omega\|
\le
\frac{\|\hmu_{t-1}-\bmu\|
	+\|\hM_{t-1}-M\|}{\lammin(M)}
\longrightarrow0
\qquad\Q\text{-a.s.}
\]

Since $\ell$ is Lipschitz on $\Lam_\omega$, $\ell(\blam_t)\to\ell(\barlam_\omega)$ and the Ces\`aro averages converge to the same limit. With \eqref{eq:realised}, $t^{-1}\log E_t\to\ell(\barlam_\omega)$ almost surely, and with Lemma~\ref{lem:ulln2},
\[
\frac{r_t}{t}=\sup_{\blam\in\Lam_\omega}F_t(\blam)-\frac1t\log E_t\longrightarrow\ell^*_\omega-\ell(\barlam_\omega)\qquad\Q\text{-a.s.}
\]
By strict concavity, the limit is zero if and only if $\barlam_\omega=\blam^*_\omega$, which proves part (i). 

\emph{Part (ii):} Let $\blam_t$ maximise $F_{t-1}$ over $\Lam_\omega$ for $t\ge2$. By Lemma~\ref{lem:ulln2},
\[
\ell(\blam_t)\ge F_{t-1}(\blam_t)-\varepsilon_{t-1}=\sup_{\blam\in\Lam_\omega}F_{t-1}(\blam)-\varepsilon_{t-1}\ge F_{t-1}(\lamstar_\omega)-\varepsilon_{t-1}\ge\ell^*_\omega-2\varepsilon_{t-1},
\]
and $\ell(\blam_t)\le\ell^*_\omega$, so $\ell(\blam_t)\to\ell^*_\omega$ almost surely. The Ces\`aro averages converge to the same limit, so \eqref{eq:realised} gives $t^{-1}\log E_t\to\ell^*_\omega$ and Lemma~\ref{lem:ulln2} gives $r_t/t\to0$ almost surely, which proves part (ii).

\subsection{Proof of Lemma~\ref{lem:surrogategap}}
Taylor's theorem with Lagrange remainder gives $\log(1+x)=x-\tfrac12x^2+\tfrac13x^3/(1+\xi)^3$ for some $\xi$ between $0$ and $x$; for $|x|\le\omega$ the remainder is at most $|x|^3/(3(1-\omega)^3)$ in absolute value. Taking expectations with $x=\blam^\T\bX$ gives the first inequality, and $|\blam^\T\bX|^3\le\omega(\blam^\T\bX)^2$ the second.

\section{Proofs of Appendix~\ref{app:up}}\label{app:proof_up}

\subsection{Proof of Proposition~\ref{prop:mixture}}\label{app:mixture}
Write $W_t(\blam)=\prod_{s\le t}(1+\blam^\T\bX_s)$, so that $\Emix_t=\int_\Lam W_t\,\dd\nu$ with $W_0\equiv1$. Then, for any $t\in\N$, 
\begin{align*}
	(1+(\barlam^\mix_t)^\T\bX_t)&=1+\frac{\int_\Lambda \blam^\T \bX_t W_{t-1}(\blam) \nu(\dd \blam)}{\int_\Lambda  W_{t-1}(\blam) \nu(\dd \blam)}=\frac{\int_\Lambda (1+\blam^\T \bX_t) W_{t-1}(\blam) \nu(\dd \blam)}{\int_\Lambda  W_{t-1}(\blam) \nu(\dd \blam)}=\frac{\Emix_t}{\Emix_{t-1}}\,,%
\end{align*}
such that $\prod_{s\leq t}(1+(\barlam^\mix_s)^\T\bX_s)=\Emix_t$. 

For the uniform distribution $\nu$ on $\Lam$, the given regret bound is classical: with the cash position $1-\sum_i\lambda_i$ as a $(p+1)$-st asset, $\Lam$ is the portfolio simplex of \citet{Cover1991}, and \citet{CoverOrdentlich1996} show that the wealth of the universal portfolio is at least $(t+1)^{-p}$ times the wealth of the best constant bet in hindsight for every data sequence, that is $r_t\le p\log(t+1)$. 

\subsection{Proof of Proposition~\ref{prop:mixture_epoch}}
Let $\calD$ be the event of the proof of Theorem~\ref{thm:epoch} on which $\hSig_s\succeq\Sigma$ for every $s\ge t_1$; it satisfies $\Prob(\calD^c)\le\delta$. For fixed $\blam\ge\bzero$ write $E^{(\blam)}_t$ for the integrand of $\Emix_t$ and
\[
\widetilde E^{(\blam)}_t=\prod_{s=t_1}^{t}\exp\bigl(q_{k(s)}\blam^\T\bX_s-\tfrac12q_{k(s)}^2\blam^\T\Sigma\blam\bigr)
\]
for its oracle counterpart. $(\widetilde E^{(\blam)})_{t\in\N}$ is a nonnegative test supermartingale, and on $\calD$ every factor of $E^{(\blam)}_t$ is at most the corresponding factor of $\widetilde E^{(\blam)}_t$, so $\Emix_t\le\widetilde{E}_t^{\textrm{mix}}:=\int\widetilde E^{(\blam)}_t\,\pi(\dd\blam)$ on $\calD$ for every $t$. Moreover, $(\widetilde{E}_t^{\textrm{mix}})_{t\in\N}$ is a nonnegative supermartingale with $\widetilde{E}_0^{\textrm{mix}}=1$. Ville's inequality gives $\Prob(\exists\,t\ge1:\widetilde{E}_t^{\textrm{mix}}\ge1/\alpha)\le\alpha$, and therefore
\[
\Prob(\exists\,t\ge1:\Emix_t\ge1/\alpha)\le\Prob(\{\exists\,t\ge1:\Emix_t\ge1/\alpha\}\cap\calD)+\Prob(\calD^c)\le\alpha+\delta\,.
\]

By \eqref{eq:epoch}, $q_{k(s)}^2\blam^\T\hSig_s\blam=q_{k(s)}\blam^\T S_{t_{k(s)}-1}\blam$, so the integrand of $\Emix_t$ times the prior density $(\prod_{i=1}^p\gamma_i)e^{-\bm\gamma^\T\blam}$ equals $(\prod_{i=1}^p\gamma_i)\exp(\blam^\T\bm b_t-\tfrac12\blam^\T A_t\blam)$ with $\bm b_t$ and $A_t$ as stated, where $A_t\succ0$ because $S_{t_k-1}$ is almost surely positive definite for $t_k-2\ge p$. Completing the square,
\[
\blam^\T\bm b_t-\tfrac12\blam^\T A_t\blam=\tfrac12\bm b_t^\T A_t^{-1}\bm b_t-\tfrac12(\blam-A_t^{-1}\bm b_t)^\T A_t(\blam-A_t^{-1}\bm b_t)\,,
\]
and integrating over $\R^p_{\ge0}$ gives \eqref{eq:gaussmixclosed}, since $(2\pi)^{p/2}\det(A_t)^{-1/2}\Prob(\bm Y_t\ge\bzero)$ is the integral of the second exponential over the orthant. 

\end{document}